\ifdefined\pdftrailerid\pdftrailerid{}\fi
\documentclass[11pt,a4paper]{article}
\usepackage[margin=27mm]{geometry}
\usepackage[T1]{fontenc}
\usepackage{lmodern,amsmath,amssymb,amsthm,mathtools,booktabs,array,longtable,microtype}
\usepackage[noadjust,nosort]{cite}
\usepackage{hyperref}
\usepackage{bookmark}
\newcommand{\proofstep}[1]{\par\smallskip\noindent\textit{#1.}\enspace\ignorespaces}
\usepackage{fancyhdr}
\fancypagestyle{body}{\fancyhf{}
 \fancyfoot[C]{\thepage}
 }
\hypersetup{pdfauthor={Yutaka Yoshida},colorlinks=true,linkcolor=black,citecolor=blue,urlcolor=blue,pdftitle={B-twisted boundary VOAs for 3d N=4 non-abelian gauge theories: foundations}}
\numberwithin{equation}{section}

\newtheorem{theorem}{Theorem}[section]
\newtheorem*{lemma*}{Lemma}\newtheorem*{proposition*}{Proposition}
\newtheorem{lemma}[theorem]{Lemma}
\newtheorem{proposition}[theorem]{Proposition}
\theoremstyle{definition}\newtheorem{definition}[theorem]{Definition}
\newtheorem{conjecture}[theorem]{Conjecture}
\theoremstyle{remark}\newtheorem{remark}[theorem]{Remark}
\newcommand{\C}{\mathbb C}\newcommand{\Z}{\mathbb Z}\newcommand{\g}{\mathfrak g}\newcommand{\n}{\mathfrak n}\newcommand{\Tr}{\operatorname{Tr}}\newcommand{\Res}{\operatorname{Res}}\newcommand{\ad}{\operatorname{ad}}\newcommand{\wt}{\operatorname{wt}}\newcommand{\ch}{\operatorname{ch}}\newcommand{\gr}{\operatorname{gr}}\newcommand{\Ff}{\mathrm{Ff}}\newcommand{\SF}{\mathrm{SF}}\newcommand{\Sb}{\mathrm{Sb}}\newcommand{\vac}{\mathbf1}\newcommand{\norm}[1]{{:}#1{:}}
\theoremstyle{plain}\newtheorem{corollary}[theorem]{Corollary}

\newcommand{\Hom}{\operatorname{Hom}}\newcommand{\Sym}{\operatorname{Sym}}
\newcommand{\End}{\operatorname{End}}

\usepackage{xcolor}
\definecolor{ink}{HTML}{163E57}
\hypersetup{linkcolor=ink,citecolor=ink,urlcolor=ink,bookmarksnumbered=true,bookmarksdepth=3,bookmarksopen=true,bookmarksopenlevel=3,pdfpagemode=UseOutlines}
\makeatletter
\newcommand{\topic}[1]{\@startsection{paragraph}{4}{\z@}%
 {-2.0ex plus -.5ex minus -.2ex}{.75ex plus .15ex}{\normalfont\normalsize\bfseries}*{#1}}
\makeatother
\allowdisplaybreaks[2]
\title{\color{ink}B-twisted boundary VOAs for 3d \(\mathcal N=4\) non-abelian gauge theories: foundations}
\author{Yutaka Yoshida}\date{}
\newcommand{\s}{\mathfrak s}
\newcommand{\h}{\mathfrak h}
\newcommand{\ucon}{\mathfrak u}

\newcommand{\hts}{\operatorname{ht}}

\newcommand{\HH}{\mathcal H}

\newcommand{\step}[1]{\par\smallskip\noindent\textit{#1.}\enspace}
\newcommand{\wtc}[1]{\mathrm{wt}(#1)}

\newcommand{\Q}{\mathcal Q}
\newcommand{\OO}{\mathcal O}

\newcommand{\one}{\mathbf1}

\newcommand{\id}{\mathrm{id}}
\theoremstyle{definition}\newtheorem{example}[theorem]{Example}
\begin{document}
\pdfbookmark[0]{B-twisted boundary VOAs for 3d N=4 non-abelian gauge theories: foundations}{paper}
\thispagestyle{plain}
\vspace*{4mm}
\begin{center}
{\LARGE\bfseries\color{ink}B-twisted boundary VOAs for 3d \(\mathcal N=4\)\\[3pt]non-abelian gauge theories: foundations\par}
\end{center}
\begin{center}\large Yutaka Yoshida\par\smallskip\small Department of Current Legal Studies, Faculty of Law, Meiji Gakuin University,\\ 1-2-37 Shirokanedai, Minato-ku, Tokyo 108-8636, Japan\par\smallskip Institute for Mathematical Informatics, Meiji Gakuin University,\\ 1518 Kamikurata-cho, Totsuka-ku, Yokohama, Kanagawa 244-8539, Japan\end{center}
\begin{abstract}
We develop a framework for constructing B-twisted boundary vertex superalgebras for 3d \(\mathcal N=4\) non-abelian gauge theories with principal Nahm pole boundary conditions. For each magnetic charge, we use spectral flow to construct a magnetically charged module and take its BRST cohomology. We prove that the BRST cohomology vanishes for non-dominant magnetic charges and is nonzero in a single ghost degree for each dominant magnetic charge. The state space is the direct sum of these cohomology spaces, with the appropriate parity shifts. We prove that the output magnetic charge of any nonzero intertwining operator between these sectors is less than or equal to the sum of the input charges in the dominance order. For non-abelian groups, simplicity of the VOA requires a strict decrease in some OPE channel, analogous to the monopole bubbling effect. We use a bootstrap approach based on three-point conformal blocks and consistency constraints on OPE coefficients from four-point functions to give sufficient conditions for mutual locality and the reconstruction of the vertex superalgebra. We illustrate the construction for \(SU(2)\) SQCD, including the isomorphism with the A-twisted boundary vertex superalgebra of the mirror theory and the identification of the associated variety with the Coulomb branch.
\end{abstract}

\clearpage
\section*{Notation}
\phantomsection\addcontentsline{toc}{section}{Notation}
\thispagestyle{plain}
The following list collects the main notation used in the construction. The references indicate where the objects and conventions are introduced.

\begingroup
\small
\setlength{\tabcolsep}{3pt}
\renewcommand{\arraystretch}{1.13}
\noindent\begin{tabular}{@{}p{.25\textwidth}p{.53\textwidth}p{.16\textwidth}@{}}
\toprule
\textbf{Symbol} & \textbf{Meaning} & \textbf{Reference}\\
\midrule
\multicolumn{3}{@{}l}{\textit{Gauge theory data}}\\[1pt]
$G,\g$ & Complexified gauge group and its Lie algebra & Sec.~\ref{a:sec:input}\\
$T,\h$ & Maximal torus and Cartan subalgebra & Sec.~\ref{a:sec:input}\\
$M,\Omega$ & Matter representation and its symplectic form & Sec.~\ref{a:sec:input}\\
$\phi(z)$ & Boundary field of the complex vector multiplet scalar & \eqref{eq:v23:framework:013}\\
$\Lambda,\Lambda_+$ & Magnetic charge lattice and dominant charges & Def.~\ref{def:magnetic-charges}\\
$m,n,p$ & Magnetic charges & Def.~\ref{def:magnetic-charges}\\
$G^\vee,V_m$ & Langlands dual group and its irreducible representation of highest weight $m$ & Thm.~\ref{thm:magnetic-oper-support}\\
$J_m(z),J_m[n]$ & Cartan current associated with $m$ and its modes & \eqref{eq:magnetic-cartan-current}\\
$\mu$ & Principal improvement element & Sec.~\ref{a:sec:naive-brst}\\
\midrule
\multicolumn{3}{@{}l}{\textit{Vertex superalgebras and magnetic modules}}\\[1pt]
$\s$ & Boundary Lie superalgebra & Def.~\ref{def:boundary-lie}\\
$V^B(\s)$ & Universal affine vertex superalgebra & Def.~\ref{def:aff}\\
$\mathcal V_m$ & Perturbative magnetic module & Def.~\ref{def:spectral-flow}\\
$C_m$ & Magnetic BRST complex & Def.~\ref{def:magnetic-brst}\\
$Q_{\mathrm B}^{(m)}$ & BRST differential on $C_m$ & Def.~\ref{def:magnetic-brst}\\
$\HH_m$ & Magnetic BRST cohomology module & Def.~\ref{def:reduced-sector}\\
$\HH_0$ & Neutral vertex superalgebra (zero magnetic charge sector) & Def.~\ref{def:b-twisted-boundary}\\
$\mathcal M_\lambda$ & Sector module of the neutral algebra $W$ & Def.~\ref{def:local-extension}\\
$\vac_m$ & Shifted vacuum vector in $C_m$ & Def.~\ref{def:filled-vector}\\
$\mathbb V_B(G,M)$ & BRST cohomology state space for the boundary vertex superalgebra & \eqref{eq:v27:boundary-space}\\
$V_B^{\mathrm{pert}}(G,M)$ & Perturbative B-twisted boundary vertex superalgebra & \eqref{eq:v28:additive-space}\\
$V_B(G,M)$ & B-twisted boundary vertex superalgebra & Def.~\ref{def:b-twisted-boundary}\\
$J^{\mathrm{pert}}$ & Positive-width ideal of $V_B^{\mathrm{pert}}$ & \eqref{eq:v28:additive-ideal}\\
\midrule
\multicolumn{3}{@{}l}{\textit{Vertex products and correlation functions}}\\[1pt]
$\mathsf{Y}^{\mathrm{pert}},\mathsf{Y}$ & Perturbative and chosen full state-field correspondences & {\raggedright Sec.~\ref{a:sec:prod}; Def.~\ref{def:b-twisted-boundary}\par}\\
$[\vac_m]$ & Shifted vacuum class in $\HH_m$ & \eqref{a:eq:main}\\
$\mathcal I_W\binom{\mathcal U_3}{\mathcal U_1\ \mathcal U_2}$ & Space of intertwining operators with inputs $\mathcal U_1,\mathcal U_2$ and output $\mathcal U_3$ & Def.~\ref{def:app:intertwining}\\
$I_{m,n}^{p}$ & Intertwining operator in the channel $(m,n;p)$ & \eqref{eq:magnetic-selection:intertwiner}\\
$\mathcal U_i$ & Module label for the $i$-th state insertion & Secs.~\ref{sec:threepoint-ward}, \ref{b:sec:sew}\\
$\OO_i$ & States inserted in correlation functions & Secs.~\ref{sec:threepoint-ward}, \ref{sec:fourpoint}\\
$\mathcal U^{(h)},\mathcal U^\vee$ & Weight-$h$ subspace and restricted dual of $\mathcal U$ & Def.~\ref{def:app:dual}\\
$\OO_i^\vee$ & States in restricted dual modules & Def.~\ref{def:app:blocks}\\
$\Q_S$ & Three-point coinvariant space & Def.~\ref{def:app:blocks}\\
$\Q_S^\vee$ & Space of three-point conformal blocks & \eqref{eq:app:block-dual}\\
\bottomrule
\end{tabular}
\endgroup

\clearpage
\pdfbookmark[0]{Contents}{contents}
\begingroup
\makeatletter
\renewcommand*\@pnumwidth{2.2em}
\renewcommand*\l@section[2]{\addvspace{.28em}\@dottedtocline{1}{.4em}{1.65em}{\bfseries #1}{\bfseries #2}}
\renewcommand*\l@subsection[2]{\@dottedtocline{2}{2.05em}{2.4em}{#1}{#2}}
\makeatother
\tableofcontents
\endgroup
\linespread{1.12}\selectfont

\pagestyle{body}
\bookmarksetup{startatroot}\section{Introduction and summary}

Protected sectors of supersymmetric quantum field theories often exhibit rich mathematical structures. A prominent example is the AGT correspondence \cite{AGT}, which relates Nekrasov partition functions of four-dimensional (4d) $\mathcal N=2$ theories of class $\mathcal S$~\cite{GaiottoDualities} to conformal blocks of two-dimensional (2d) conformal field theories (CFTs). Another example is the Schur sector of a 4d $\mathcal N=2$ superconformal field theory (SCFT). The operator product expansions (OPEs) in this sector define a 2d vertex operator algebra (VOA)\footnote{The vertex algebras associated with supersymmetric quantum field theories may be vertex superalgebras. In the title of this paper, \textquotedblleft VOAs\textquotedblright\ also includes vertex operator superalgebras.} \cite{BLLPRvR}. The Schur sector contains the Higgs branch chiral ring operators.

This construction of VOAs relies on 4d superconformal symmetry. In the BRST formulation of conformal gauging, the nilpotency of the gauge BRST charge corresponds to the vanishing of the beta function of the 4d gauge coupling. In particular, this condition cannot be satisfied for a $U(1)$ gauge group coupled to charged hypermultiplets.

A related construction gives boundary VOAs in topologically twisted 3d $\mathcal N=4$ gauge theories, including theories whose bulk is not superconformal \cite{CG,CCG}. In the A-twist, suitable boundary fermions can cancel the gauge anomaly and make the gauge BRST charge nilpotent. This allows the construction to include $U(1)$ gauge factors. The A-twisted BRST construction of \cite{CG} has been studied for abelian gauge theories~\cite{YoshidaFermionic,BCDN,BeemFerrari,AFM}. A bosonic construction for abelian theories uses boundary Heisenberg algebras~\cite{KuwabaraHypertoric,NishinakaSasaki,SasakiBosonic}. A-twisted boundary VOAs have also been studied for non-abelian gauge theories~\cite{AKM,CSYZ,CSYZChiralization}.

For non-abelian gauge theories, \cite{CG} described the B-twisted current algebra generated by the elementary fields at a Dirichlet boundary. The construction of the boundary VOA for Nahm pole boundary conditions, including monopole operators, was left open. The same work conjectured that the B-twisted boundary VOA of a theory is isomorphic to the A-twisted boundary VOA of its mirror dual.\footnote{We follow the A- and B-twist conventions of \cite{BCDN}. These twists are called the H- and C-twists, respectively, in \cite{CG}.} In view of 3d mirror symmetry~\cite{IS,HW,dBHOO}, the A- and B-twisted boundary VOAs may be regarded as chiralizations of the Higgs and Coulomb branch chiral rings, respectively. An essential feature of the B-twisted construction is that it must incorporate non-perturbative contributions from boundary monopole operators.

The B-twisted boundary VOA without monopole operators is described by an affine Lie superalgebra \cite{CG}. In the holomorphic twist, boundary monopole insertions labeled by cocharacters give spectral-flow modules \cite{CDG}; see also \cite{GarnerPaquette,ADL}. For the abelian mirror pairs of \cite{BCDN}, the magnetic sectors are spectral-flow images of the perturbative sector (see also \cite{CCG}). The full B-twisted boundary VOA is their simple-current extension and is isomorphic to the A-twisted boundary VOA of the specified mirror theory \cite{BCDN}.

For non-abelian gauge theories with principal Nahm pole boundary conditions, it remains an open problem to construct the B-twisted boundary vertex superalgebra including boundary monopoles for general gauge data. We determine the magnetic sectors by BRST reduction and give sufficient conditions for their OPEs to define a simple boundary vertex superalgebra.

The main results of this paper are summarized as follows. Let \(G\) be a connected complex reductive group, \(M\) a finite-dimensional rational symplectic representation of \(G\), and \(\Lambda_+\) the set of dominant cocharacters. In the gauge theory, \(G\) is the complexification of the gauge group, \(M\) is the hypermultiplet matter representation, and the elements of \(\Lambda_+\) label the dominant magnetic charges. For each magnetic charge \(m\), we apply spectral flow to the affine vacuum module and impose the principal Drinfeld--Sokolov (DS) constraints in the BRST complex \((C_m,Q_{\mathrm B}^{(m)})\). The state space of the B-twisted boundary vertex superalgebra is
\begin{equation}\label{eq:v27:intro-boundary-space}
 \mathbb V_B(G,M)
 =\bigoplus_{m\in\Lambda_+}\Pi^{\epsilon(m)}\mathcal H_m,
 \qquad
 \mathcal H_m=H^\bullet(C_m,Q_{\mathrm B}^{(m)}),
 \qquad \epsilon(m)=k(m,m)\bmod 2,
\end{equation}
where \(k\) is the affine level form corresponding to the effective gauge Chern--Simons level and \(\Pi\) reverses parity. We refer to the zero-magnetic-charge sector \(\mathcal H_0\) as the neutral algebra. We seek to extend \(\mathcal H_0\) by including the sectors of nonzero magnetic charge, thereby constructing a simple B-twisted boundary vertex superalgebra on \(\mathbb V_B(G,M)\) (Definition~\ref{def:b-twisted-boundary}).

We prove that \(\mathcal H_m=0\) for non-dominant \(m\). For dominant \(m\), \(\mathcal H_m\) is nonzero only in ghost degree \(4\rho(m)\), where \(\rho\) is the half-sum of the positive roots. The vacuum shifted by spectral flow gives a nonzero cohomology class (Theorem~\ref{a:thm:main}). We compute the character of each dominant sector and determine when the full direct sum has conformal weights bounded below and finite-dimensional weight spaces (Corollary~\ref{a:cor:graded-character} and Proposition~\ref{a:prop:growth}).

For a non-abelian group \(G\), we consider two different OPE structures on the same state space \(\mathbb V_B(G,M)\). The first one gives the perturbative boundary vertex superalgebra \(V_B^{\mathrm{pert}}(G,M)\). For the second, we seek OPEs that define a simple B-twisted boundary vertex superalgebra \(V_B(G,M)\). It is \(V_B(G,M)\) that we expect to be isomorphic to the A-twisted boundary vertex superalgebra of the mirror dual theory. We prove a tensor product selection rule: a nonzero OPE channel with input charges \(m,n\) and output charge \(p\) requires the irreducible representation \(V_p\) of the Langlands dual group \(G^\vee\) to occur in \(V_m\otimes V_n\), where the magnetic charges are the highest weights (Theorem~\ref{thm:magnetic-oper-support}). We conjecture that the two vertex superalgebras are related by the dominance filtration \(F\):
\begin{equation}\label{eq:intro:dominance-graded}
 \operatorname{gr}_F V_B(G,M)\cong V_B^{\mathrm{pert}}(G,M).
\end{equation}
Section~\ref{sec:conjectures} states the conjectures on the leading products and the associated variety.

The OPEs of \(V_B^{\mathrm{pert}}(G,M)\) obey additive magnetic charge conservation: the OPE of states in the sectors of magnetic charges \(m_1\) and \(m_2\) takes values in the sector of charge \(m_1+m_2\). We show that this product is nonzero for every pair of dominant charges. For a non-abelian gauge group, \(V_B^{\mathrm{pert}}(G,M)\) has a nonzero proper ideal and hence is not a simple vertex superalgebra. By Theorem~\ref{thm:magnetic-oper-support} and Proposition~\ref{prop:width}, any simple B-twisted boundary vertex superalgebra \(V_B(G,M)\) on the same sectors must therefore contain a nonzero OPE channel with input magnetic charges \(m_1,m_2\) and output magnetic charge \(m_3\) satisfying
\begin{equation}\label{eq:v23:intro:001}
 m_3\prec m_1+m_2.
\end{equation}
Here \(\prec\) is strict dominance order. We call such a channel a \emph{monopole screening channel}. The decrease in magnetic charge in this order is analogous to monopole bubbling for 't~Hooft line operators in four dimensions~\cite{KW,GOP,IOT} and for monopole operators in three dimensions~\cite{BFN,BFNQuiver,BDG,DFPY,OY,ACR}.

Rather than computing the OPE coefficients of monopole screening channels directly from the gauge theory, we develop a bootstrap framework based on consistency constraints on the OPE coefficients derived from four-point conformal blocks. We use three-point Ward identities to construct intertwining operators and four-point functions to constrain their coefficients and establish mutual locality. The general strategy for constructing the OPEs is summarized in Section~\ref{sec:ope-strategy}. Under the assumptions of Theorem~\ref{b:thm:ward}, it suffices to impose the Ward identities for a generating set of the neutral algebra \(\mathcal H_0\). In Section~\ref{sec:fourpoint}, we show that if the two radial OPE expansions come from a common rational function with poles only at \(0,1,\infty\), and the pole order at the collision is uniformly bounded, the corresponding fields are mutually local. We then give sufficient conditions for these fields to generate a simple vertex superalgebra.

In the companion paper~\cite{SQCD}, we construct B-twisted boundary vertex superalgebras for \(SU(2)\) SQCD with \(N_f\geq3\) fundamental hypermultiplets. We summarize the results in Section~\ref{sec:applications}.

For \(SU(2)\) SQCD with \(N_f=4\), we show that the B-twisted boundary vertex superalgebra is isomorphic to the A-twisted boundary vertex superalgebra of the mirror dual theory, up to a free fermion factor.

We conjecture that the associated variety of the B-twisted boundary vertex superalgebra is isomorphic to the Coulomb branch moduli space of the corresponding gauge theory. We verify this conjecture for \(SU(2)\) SQCD in Section~\ref{sec:su2-associated}.

\section{Vertex superalgebra without monopole operators}\label{sec:conv}\label{part:one}
We describe the affine vertex superalgebra \(V^B(\mathfrak s)\) generated by the elementary boundary fields of the vector multiplet and hypermultiplets in a 3d \(\mathcal N=4\) gauge theory. We then consider the BRST complex for its principal Drinfeld--Sokolov reduction. We emphasize that the sector considered here does not include contributions from boundary monopole operators. In Section~\ref{sec:reduction}, we use spectral flow to construct the magnetic sectors and compute their BRST cohomology. In particular, we prove that the cohomology vanishes unless the magnetic charge is dominant.

We use the definitions and conventions of vertex superalgebras summarized in Appendix~\ref{app:va}.

\subsection{Elementary fields and current algebra}\label{a:sec:main}\label{a:sec:input}
We first describe the affine current algebra of the B-twisted boundary theory following \cite{CG}.
Let \(G\) be a connected complex reductive algebraic group, \(T\) a maximal torus, \(\h\coloneqq \operatorname{Lie}T\), and \(\g\coloneqq \operatorname{Lie}G\). Let $M$ be a finite-dimensional rational $G$-module equipped with a $G$-invariant symplectic form
\begin{equation}\label{eq:v23:framework:002}
 \Omega\colon M\times M\longrightarrow\C.
\end{equation}
We allow $M=0$. In a 3d $\mathcal N=4$ gauge theory, $G$ is the complexification of the gauge group, and $M$ is the hypermultiplet matter representation. In a familiar class of 3d $\mathcal N=4$ gauge theories, the hypermultiplet matter representation is of cotangent type, namely,
\begin{equation}\label{eq:framework:d05}
 M=R\oplus R^*,\qquad
 \Omega((v,\lambda),(w,\eta))\coloneqq \eta(v)-\lambda(w),
\end{equation}
where $R$ is a finite-dimensional rational $G$-module. We use the symplectic form and the infinitesimal action in the construction below, without requiring $M$ to be of cotangent type.

\begin{definition}[Boundary Lie superalgebra]\label{def:boundary-lie}
Let $\s$ be the superspace with even and odd parts
\begin{equation}\label{eq:v23:framework:003}
 \s_{\bar 0}\coloneqq\g\oplus\g^*,\qquad
 \s_{\bar 1}\coloneqq\Pi M,
\end{equation}
Here $\Pi$ denotes parity reversal as defined in \eqref{eq:v40:parity-reversal}. We write elements of the three summands as
\begin{equation}\label{eq:boundary-summand-notation}
 X\in\g,\qquad \xi\in\g^*,\qquad \psi\in\Pi M.
\end{equation}

On $\Pi M$ we use the infinitesimal action of $\g$ and the form $\Omega$ on the underlying vector space $M$. We define a symmetric bilinear map $\nu$ by
\begin{equation}\label{eq:v23:framework:005}
 \nu\colon\Pi M\times\Pi M\longrightarrow\g^*,\qquad
 \nu(\psi_1,\psi_2)(X)\coloneqq\Omega(X\psi_1,\psi_2).
\end{equation}
Here $\psi_1,\psi_2\in\Pi M$ and $X\in\g$.
The coadjoint action of $\g$ on $\g^*$ is given by
\begin{equation}\label{eq:v23:framework:006}
 (\ad_X^*\xi)(Y)\coloneqq-\xi([X,Y]).
\end{equation}
We equip $\s$ with the superbracket
\begin{equation}\label{a:eq:s}
\begin{aligned}
 [X,Y]_{\s}&\coloneqq [X,Y]_{\g},&
 [X,\xi]&\coloneqq\ad_X^*\xi,\\
 [X,\psi_1]&\coloneqq X\psi_1,&
 \{\psi_1,\psi_2\}&\coloneqq\nu(\psi_1,\psi_2),\\
 [\xi,\psi_1]&\coloneqq 0.
\end{aligned}
\end{equation}
All other brackets are zero or determined by super skew-symmetry. In particular, the even part is $\g\ltimes\g^*$.

Define the symmetric bilinear form $k\colon\g\times\g\to\C$ by
\begin{equation}\label{eq:v23:framework:007}
 \kappa_\g(X,Y)\coloneqq\Tr_\g(\ad X\ad Y),\qquad
 k(X,Y)\coloneqq\tfrac12\Tr_M(XY)-\kappa_\g(X,Y).
\end{equation}
Here $\Tr_M(XY)$ denotes the trace of the composition of the infinitesimal actions of $X$ and $Y$ on $M$. Define an even supersymmetric bilinear form $B\colon\s\times\s\to\C$ by
\begin{equation}\label{a:eq:form}
\begin{aligned}
 B(X,Y)&\coloneqq k(X,Y),\\
 B(X,\xi)&\coloneqq\xi(X),\\
 B(\psi_1,\psi_2)&\coloneqq\Omega(\psi_1,\psi_2).
\end{aligned}
\end{equation}
For elements $A,D\in\s$ of definite parity, we require
\begin{equation}\label{eq:v23:framework:008}
 B(A,D)=(-1)^{|A||D|}B(D,A).
\end{equation}
All pairings not specified by the displayed formulas and this identity vanish. The pairing for identifying $\g^*$ with $\g$ below is a separate choice.
\end{definition}

For the Sugawara construction, we define the bilinear form
\begin{equation}\label{eq:v23:framework:009}
 B_{\rm eff}\coloneqq B+\tfrac12\kappa_\s,
\end{equation}
where $\kappa_\s$ is the Killing form of $\s$ defined by
\begin{equation}\label{eq:v23:framework:010}
 \kappa_\s(A,D)\coloneqq\operatorname{STr}_\s(\ad_A\ad_D).
\end{equation}
Here $\operatorname{STr}_\s$ denotes the supertrace, defined for an even endomorphism $L$ of $\s$ by
\begin{equation}\label{eq:v23:framework:011}
 \operatorname{STr}_\s(L)\coloneqq
 \Tr_{\s_{\bar 0}}(L|_{\s_{\bar 0}})-\Tr_{\s_{\bar 1}}(L|_{\s_{\bar 1}}).
\end{equation}
For an odd endomorphism $L$, we set $\operatorname{STr}_\s(L)=0$, and extend linearly to all endomorphisms.

The super Jacobi identity and the invariance of \(B\) follow directly from Definition~\ref{def:boundary-lie}. The form \(B\) is nondegenerate. For \(X,Y\in\g\), we have
\begin{equation}\label{eq:framework:killing-form}
 \kappa_\s(X,Y)=2\kappa_\g(X,Y)-\Tr_M(XY)=-2k(X,Y),
\end{equation}
and the remaining components of \(\kappa_\s\) vanish. Hence \(B_{\rm eff}\) is nondegenerate even when \(k\) is degenerate. We also have \(\operatorname{STr}_\s(\ad_A)=0\) for all \(A\in\s\).

\begin{definition}[Affine Lie superalgebra]\label{def:affine-lie}
Associated with $(\s,B)$ in Definition~\ref{def:boundary-lie}, we define the affine Lie superalgebra
\begin{equation}\label{eq:v23:framework:012}
 \widehat{\s}\coloneqq
 (\s\otimes\C[t,t^{-1}])\oplus\C K,
\end{equation}
where $K$ is central. For $A,D\in\s$, write $A[i]\coloneqq A\otimes t^i$. The superbracket, written in the notation of \eqref{eq:app:supercommutator}, is given by
\begin{equation}\label{eq:framework:d09}
 [A[i],D[j]\}\coloneqq[A,D][i+j]+i\delta_{i+j,0}B(A,D)K.
\end{equation}
The corresponding affine current is denoted by
\begin{equation}\label{eq:v23:framework:018}
 A(z)\coloneqq\sum_{n\in\Z}A[n]z^{-n-1}.
\end{equation}
\end{definition}

Let $\phi(z)$ be the adjoint-valued boundary field associated with the complex scalar of the vector multiplet. For $X\in\g$, $\xi\in\g^*$, and $\psi\in\Pi M$, the corresponding affine currents are
\begin{equation}\label{eq:v23:framework:013}
\begin{aligned}
 X(z)&=\sum_{n\in\Z}X[n]z^{-n-1},\\
 \xi(\phi(z))&=\sum_{n\in\Z}\xi(\phi[n])z^{-n-1},\\
 \psi(z)&=\sum_{n\in\Z}\psi[n]z^{-n-1}.
\end{aligned}
\end{equation}
Here $X[n]=X\otimes t^n$, $\xi(\phi[n])\coloneqq\xi\otimes t^n$, and $\psi[n]=\psi\otimes t^n$. The currents $X(z)$ originate from the gauge field of the vector multiplet, and the odd currents $\psi(z)$ originate from the hypermultiplet fermions. For example, let $R$ be a finite-dimensional representation of $G$ and $\varphi_R\colon\mathfrak g\to\operatorname{End}(R)$ its infinitesimal action. Choosing
\begin{equation}\label{eq:trace-functional}
 \xi(X)=\Tr_R\bigl(\varphi_R(X)\bigr),\qquad X\in\mathfrak g,
\end{equation}
we obtain
\begin{equation}\label{eq:trace-current}
 \xi(\phi(z))=\Tr_R\phi(z),
\end{equation}
where the trace is taken in the representation $R$.

\begin{definition}[Universal affine vertex superalgebra]\label{def:aff}
The universal affine vertex superalgebra associated with $(\s,B)$ at level one has underlying vacuum module
\begin{equation}\label{eq:v23:framework:014}
 V^B(\s)\coloneqq
 U(\widehat{\s})\otimes_{U(\s[t]\oplus\C K)}\C\vac_{\rm aff},
\end{equation}
where $U$ denotes the universal enveloping algebra and $\C\vac_{\rm aff}$ is the one-dimensional module on which
\begin{equation}\label{eq:v23:framework:015}
 A[n]\vac_{\rm aff}=0\quad(A\in\s,\ n\geq0),\qquad K\vac_{\rm aff}=\vac_{\rm aff}.
\end{equation}
We use the same notation $\vac_{\rm aff}$ for the vacuum vector in the induced module. The state-field correspondence $\mathsf{Y}_{\rm aff}$ is determined on the generating states by
\begin{equation}\label{eq:affine-state-field-generators}
 \mathsf{Y}_{\rm aff}(A[-1]\vac_{\rm aff},z)=A(z),
 \qquad A\in\s,
\end{equation}
where $A(z)$ is the affine current defined in \eqref{eq:v23:framework:018}.
\end{definition}

Thus \eqref{eq:framework:d09} acts with $K=1$ on $V^B(\s)$. By the Poincar\'e--Birkhoff--Witt (PBW) theorem, ordered monomials of negative modes
\begin{equation}\label{eq:v23:framework:016}
 A_1[-n_1]\cdots A_r[-n_r]\vac_{\rm aff},\qquad n_i\geq1,
\end{equation}
with the $A_i$ drawn from a fixed basis of $\s$ consisting of elements of definite parity, form a basis of $V^B(\s)$ (including the empty monomial), with each odd basis mode occurring at most once in each monomial.

\topic{OPE}
Choose
\begin{equation}\label{eq:cotangent-ope-inputs}
 X_1,X_2\in\g,\qquad \xi,\eta\in\g^*.
\end{equation}
At level one, the affine commutation relations \eqref{eq:framework:d09} give
\begin{equation}\label{eq:cotangent-even-opes}
\begin{aligned}
 X_1(z)X_2(w)
 &\sim \frac{k(X_1,X_2)}{(z-w)^2}+\frac{[X_1,X_2](w)}{z-w},\\
 X_1(z)\xi(\phi(w))
 &\sim \frac{\xi(X_1)}{(z-w)^2}
       +\frac{(\ad_{X_1}^*\xi)(\phi(w))}{z-w},\\
 \xi(\phi(z))\eta(\phi(w))&\sim 0.
\end{aligned}
\end{equation}
If $M=R\oplus R^*$ as in \eqref{eq:framework:d05}, choose $\psi\in\Pi R$ and $\psi^*\in\Pi R^*$. Write $\psi(z)$ and $\psi^*(z)$ for the corresponding odd currents. The gauge current acts through the representations $R$ and $R^*$ as follows.
\begin{equation}\label{eq:cotangent-gauge-odd-opes}
\begin{aligned}
 X_1(z)\psi(w)&\sim\frac{(X_1\psi)(w)}{z-w},\\
 X_1(z)\psi^*(w)&\sim\frac{(X_1\psi^*)(w)}{z-w}.
\end{aligned}
\end{equation}
The OPE between odd currents from the two summands is
\begin{equation}\label{eq:cotangent-odd-ope}
 \psi(z)\psi^*(w)\sim
 \frac{\psi^*(\psi)}{(z-w)^2}
 +\frac{\nu(\psi,\psi^*)(\phi(w))}{z-w},
 \qquad \nu(\psi,\psi^*)(X_1)=\psi^*(X_1\psi).
\end{equation}
Here $\psi^*(\psi)$ is the natural pairing of $R^*$ with $R$. The OPEs of $\xi(\phi(z))$ with either odd current are regular, as are the OPEs between two odd currents from the same summand.

In this example, the form $k$ is
\begin{equation}\label{eq:v23:framework:017}
 k(X_1,X_2)=\Tr_R\bigl(\varphi_R(X_1)\varphi_R(X_2)\bigr)-\kappa_\g(X_1,X_2),
\end{equation}
where $\Tr_R$ denotes the ordinary trace on $R$. The form \(k\) agrees with the effective gauge Chern--Simons level that enters the monopole sum in the half-index with Dirichlet boundary conditions \cite{DGP}.

\topic{Sugawara stress tensor}
We now return to the case of general symplectic matter. Since \(B_{\rm eff}\) is nondegenerate even when \(k\) is degenerate, we can construct the Sugawara stress tensor without assuming that \(M\) is of cotangent type.

For $A\in\s$, we use the affine current in \eqref{eq:v23:framework:018}.
Let $\{A_i\}$ be a basis of $\s$ consisting of elements of definite parity and $\{A^i\}$ its dual basis with respect to $B_{\rm eff}$, satisfying
\begin{equation}\label{eq:v23:framework:019}
 B_{\rm eff}(A_i,A^j)=\delta_i^j.
\end{equation}
Choose dual bases $\{X_a\}$ of $\g$ and $\{\xi^a\}$ of $\g^*$, so that $\xi^a(X_b)=\delta^a_b$. Choose a symplectic basis $\{\psi_r,\widetilde\psi_r\}$ of $\Pi M$ with $\Omega(\psi_r,\widetilde\psi_s)=\delta_{rs}$. In terms of the affine currents in \eqref{eq:v23:framework:013}, the Sugawara stress tensor is
\begin{equation}\label{eq:framework:d12}
\begin{aligned}
 T_{\rm aff}(z)&\coloneqq\frac12\sum_i(-1)^{|A_i|}\norm{A_i(z)A^i(z)}\\
 &=\frac12\sum_a\bigl(\norm{X_a(z)\,\xi^a(\phi(z))}
                 +\norm{\xi^a(\phi(z))\,X_a(z)}\bigr)\\
 &\quad-\frac12\sum_r\bigl(\norm{\psi_r(z)\,\widetilde\psi_r(z)}
                 -\norm{\widetilde\psi_r(z)\,\psi_r(z)}\bigr).
\end{aligned}
\end{equation}
The sum over $a$ is the vector multiplet contribution, and the sum over $r$ is the hypermultiplet contribution.

The central charge is
\begin{equation}\label{eq:v23:framework:020}
\begin{aligned}
 c_{\rm aff}&=\operatorname{STr}_\s(B_{\rm eff}^{-1}B)\\
 &=2\dim\g-\dim M,
\end{aligned}
\end{equation}
where the last equality follows from the explicit forms of $B$ and $B_{\rm eff}$.

The affine currents are primary fields of conformal weight one with respect to $T_{\rm aff}$:
\begin{equation}\label{eq:v23:framework:021}
 T_{\rm aff}(z)A(w)\sim\frac{A(w)}{(z-w)^2}+\frac{\partial_w A(w)}{z-w}.
\end{equation}
In this OPE, the central term and the iterated superbracket contribute through $B_{\rm eff}^{-1}B$ and $B_{\rm eff}^{-1}\kappa_\s/2$, respectively. Their sum is the identity. Invariance cancels the quadratic terms, and the supertrace of each adjoint action vanishes. A second contraction gives the stated central charge.

\subsection{Naive BRST reduction}\label{a:sec:naive-brst}
We first consider the BRST reduction of the affine vertex superalgebra. We refer to this as the naive reduction, since it does not incorporate the contributions of boundary monopole operators.
Choose a set of positive roots $\Delta_+$ of $(G,T)$. Put $\rho\coloneqq \frac12\sum_{\alpha>0}\alpha$ and $\mu\coloneqq\rho^\vee$, where $\rho^\vee$ is half the sum of the positive coroots, with zero central part. We first define the BRST differential for the affine vertex superalgebra $V^B(\s)$, allowing a general constraint Lie algebra and a Lie algebra character $\chi$ satisfying the following conditions.

\begin{definition}[BRST complex in the zero magnetic charge sector]\label{def:abs}
Let $\n\subset\g$ be a subalgebra and $\mathfrak p\subset\g^*$ an $\n$-submodule. Put $\mathfrak u\coloneqq \n\ltimes\mathfrak p$ and let $\chi:\ucon\to\C$ be a linear functional. Assume that $\mathfrak u$ admits a basis $\{X_a\}$ satisfying
\begin{equation}\label{eq:v23:framework:022}
 [\mu,X_a]=-h_a X_a,\qquad h_a\in\Z_{>0},
\end{equation}
and write
\begin{equation}\label{eq:framework:constraint-grading}
 [X_a,X_b]=f_{ab}{}^c X_c.
\end{equation}
Require also
\begin{equation}\label{eq:framework:isotropy}
 B(\mathfrak u,\mathfrak u)=B(\mu,\mathfrak u)=0,\qquad
 \chi([\mathfrak u,\mathfrak u])=0,\qquad \chi_a\coloneqq \chi(X_a),\quad \chi_a=0\quad(h_a\ne1).
\end{equation}
In particular, both $\mathfrak u$ and its subalgebra $\mathfrak n$ are nilpotent. Let $\mathcal F_{bc}(\mathfrak u)$ be the vacuum ghost vertex superalgebra generated by odd fields $(b_a,c^a)$ with conformal weights $(1-h_a,h_a)$, satisfying the OPEs
\begin{equation}\label{eq:v23:framework:023}
\begin{aligned}
 b_a(z)c^b(w)&\sim\frac{\delta_a^b}{z-w},\\
 b_a(z)b_b(w)&\sim0,\\
 c^a(z)c^b(w)&\sim0.
\end{aligned}
\end{equation}
We define the ghost-number grading by
\begin{equation}\label{eq:v39:ghost-number}
 \deg_{\rm gh}b_a\coloneqq-1,\qquad
 \deg_{\rm gh}c^a\coloneqq1.
\end{equation}
The affine currents and both vacuum vectors have ghost number zero. Ghost numbers are extended additively to mode monomials.
We define the BRST complex by
\begin{equation}\label{eq:v23:framework:024}
 C_0\coloneqq V^B(\s)\otimes\mathcal F_{bc}(\mathfrak u),
\end{equation}
No additional zero-mode conditions are imposed. Its differential is
\begin{equation}\label{eq:framework:d16}
 Q_{\mathrm B}^{(0)}\coloneqq \operatorname{Res}_{z=0}\left(\norm{c^a(X_a-\chi_a)}-\tfrac12 f_{ab}{}^c\norm{c^ac^bb_c}\right)(z).
\end{equation}
\end{definition}
The BRST differential in \eqref{eq:framework:d16} is defined by the standard charged ghost construction~\cite{KRW}. The BRST reduction associated with a principal Nahm pole was recently discussed in \cite{Okazaki}. Define the total stress tensor by
\begin{equation}\label{eq:v23:framework:025}
 T^{\rm tot}(z)\coloneqq T_{\rm aff}(z)-\partial_z\mu(z)+T_{bc}(z),
\end{equation}
Here the ghost stress tensor is
\begin{equation}\label{eq:ghost-stress-tensor}
 T_{bc}(z)\coloneqq\sum_a\left(
 h_a\norm{(\partial b_a)c^a}(z)
 -(1-h_a)\norm{b_a\partial c^a}(z)
 \right).
\end{equation}
We denote the Virasoro modes of $T^{\rm tot}$ by $L_n^{\rm tot}$.
A straightforward OPE calculation gives
\begin{equation}\label{eq:v23:framework:026}
 (Q_{\mathrm B}^{(0)})^2=0,\qquad [Q_{\mathrm B}^{(0)},L_n^{\rm tot}]=0\quad(n\in\Z)
\end{equation}
on $C_0$. Indeed, $f_{ab}{}^c\ne0$ implies $h_c=h_a+h_b$. Since all $h_a$ are positive, we have
\begin{equation}\label{eq:framework:d17}
 f_{ab}{}^b=0,\qquad f_{ac}{}^df_{bd}{}^c=0
\end{equation}
even before summing over the repeated indices. For the square of $Q_{\mathrm B}^{(0)}$, the linear--linear and linear--cubic contractions cancel by the bracket and character identities, the remaining single contractions vanish by the Jacobi identity, and the double contractions vanish by isotropy and \eqref{eq:framework:d17}. With respect to $T^{\rm tot}$, every term in the BRST current has weight one; the possible third poles vanish by $B(\mu,\mathfrak u)=0$ and the first identity in \eqref{eq:framework:d17}. Thus the BRST current is primary of weight one and its residue commutes with the Virasoro modes.

\begin{definition}[Principal DS reduction]\label{def:principal-ds}
Let
\begin{equation}\label{a:eq:annihilator}
\begin{aligned}
 \n&\coloneqq\bigoplus_{\alpha\in\Delta_+}\g_{-\alpha},\\
 \mathfrak p&\coloneqq\operatorname{Ann}_{\g^*}(\h\oplus\n).
\end{aligned}
\end{equation}
For a positive root $\alpha=\sum_i n_i\alpha_i$, where the $\alpha_i$ are the simple roots, its height is given by
\begin{equation}\label{eq:v23:framework:027}
 h_\alpha\coloneqq\alpha(\mu)=\sum_i n_i.
\end{equation}
Choose nonzero root vectors $f_i\in\g_{\alpha_i}$ and set
\begin{equation}\label{eq:v23:framework:028}
 f\coloneqq\sum_i f_i.
\end{equation}
We define the character $\chi$ on $\ucon=\n\ltimes\mathfrak p$ by
\begin{equation}\label{a:eq:character}
 \chi(X)\coloneqq0,\qquad\chi(\xi)\coloneqq\xi(f),\qquad X\in\n,\ \xi\in\mathfrak p.
\end{equation}
The \emph{principal DS reduction} considered in this paper is the BRST reduction associated with these data in Definition~\ref{def:abs}.
\end{definition}

Since $\mathfrak p$ is stable under the coadjoint action of $\n$ and $[\n,f]\subseteq\h\oplus\n$, we have $\chi([\ucon,\ucon])=0$.

Both families of constraints associated with a negative root $-\alpha$ have height $h_\alpha$. Moreover,
\begin{equation}\label{eq:v23:framework:030}
 B(\ucon,\ucon)=B(\mu,\ucon)=0,
\end{equation}
and $\chi$ is supported in height one. Hence the conditions of Definition~\ref{def:abs} are satisfied.

\topic{Central charge}
Let \(c_B\) be the central charge of the conformal vector induced by \(T^{\mathrm{tot}}\) on the BRST cohomology of \(C_0\). For the principal DS reduction,
\begin{equation}\label{eq:framework:boundary-central-charge}
\begin{aligned}
 c_B
 &=c_{\mathrm{aff}}-12k(\mu,\mu)
   -4\sum_{\alpha\in\Delta_+}(6h_\alpha^2-6h_\alpha+1)\\
 &=2\dim\g-\dim M-12k(\mu,\mu)
   -4\sum_{\alpha\in\Delta_+}(6h_\alpha^2-6h_\alpha+1),
\end{aligned}
\end{equation}
where \(h_\alpha\) is given by \eqref{eq:v23:framework:027} and the second equality uses \eqref{eq:v23:framework:020}.
The improvement term \(-\partial_z\mu(z)\) shifts the central charge by \(-12k(\mu,\mu)\), since
\begin{equation}\label{eq:framework:improvement-ope}
 \partial_z\mu(z)\,\partial_w\mu(w)
 \sim -\frac{6k(\mu,\mu)}{(z-w)^4}.
\end{equation}
A fermionic \(bc\) pair of weights \((1-h_\alpha,h_\alpha)\) contributes \(-2(6h_\alpha^2-6h_\alpha+1)\) \cite{KRW}. For each positive root \(\alpha\), there is one such pair for each of the two families of constraints.

The ghost modes satisfy
\begin{equation}\label{eq:framework:d21}
 \{b_{a,(i)},c^b_{(j)}\}=\delta_a^b\delta_{i+j,-1},
\end{equation}
and the ghost vacuum is specified by
\begin{equation}\label{eq:v23:framework:031}
 b_{a,(n)}\vac_{\rm gh}=c^a_{(n)}\vac_{\rm gh}=0,\qquad n\geq0.
\end{equation}
The BRST differential $Q_{\mathrm B}^{(0)}$ is given by \eqref{eq:framework:d16} with the above choice of $\ucon$ and $\chi$. We determine the cohomology $H^\bullet(C_0,Q_{\mathrm B}^{(0)})$ together with that of the sectors with nontrivial magnetic charges in Section~\ref{sec:reduction}.

\section{Spectral flow and magnetic BRST cohomology}\label{sec:reduction}
In this section, we use spectral flow and BRST reduction to construct the state spaces associated with magnetic charges. We define the state space of the B-twisted boundary vertex superalgebra as the direct sum of the BRST cohomologies, with appropriate parity shifts. We determine the nonzero magnetic sectors, their conformal grading and their characters.

We consider two vertex products on this state space. In Section~\ref{sec:add}, we explicitly construct a vertex product that allows only additive magnetic charge channels. This product can be regarded as a vertex-algebraic analogue of the perturbative contribution to monopole OPEs. However, it does not give the B-twisted boundary vertex superalgebra that we seek to construct to realize mirror symmetry. For the latter, we also allow non-additive magnetic charge channels, which are analogous to non-perturbative contributions from monopole bubbling. In Sections~\ref{sec:threepoint} and~\ref{sec:fourpoint}, we develop an approach analogous to the conformal bootstrap to determine the OPE coefficients and give sufficient conditions for the construction of a simple vertex superalgebra.

\subsection{Spectral flow and magnetic modules}\label{a:sec:monopole}
\begin{definition}[Magnetic charges]\label{def:magnetic-charges}
We define the magnetic charge lattice by
\begin{equation}\label{eq:v23:reduction:001}
 \Lambda\coloneqq\operatorname{Hom}(\mathbb C^\times,T),
\end{equation}
the cocharacter lattice of the maximal torus $T$. We identify $\Lambda$ with its image under the embedding
\begin{equation}\label{eq:v37:cocharacter-embedding}
 \Lambda\hookrightarrow\mathfrak h,\qquad
 m\longmapsto\left.\frac{d}{dt}m(e^t)\right|_{t=0}.
\end{equation}
Under this identification, we have
\begin{equation}\label{eq:v273:cocharacter-lattice}
 \Lambda=\Lambda_G\coloneqq\{m\in\mathfrak h\mid\exp_T(2\pi i m)=1\},
\end{equation}
where $\exp_T\colon\mathfrak h\to T$ is the exponential map.
A magnetic charge $m\in\Lambda$ is called \emph{dominant} if $\alpha(m)\geq0$ for every $\alpha\in\Delta_+$. We denote the set of dominant magnetic charges by
\begin{equation}\label{eq:v25:dominant}
 \Lambda_+\coloneqq\{m\in\Lambda\mid \alpha(m)\geq0\text{ for all }\alpha\in\Delta_+\}.
\end{equation}
For $m\in\Lambda$, we define
\begin{equation}\label{a:eq:data}
 \ell\coloneqq m+\mu.
\end{equation}
Here $\mu$ is the improvement element defined in Section~\ref{a:sec:naive-brst}.
\end{definition}

We construct the complexes for every $m\in\Lambda$, not only the dominant ones. The improvement element $\mu$ need not be a cocharacter.
\begin{lemma}[Integrality of $k$]\label{lem:v37:integrality}
The form $k$ is integral on the cocharacter lattice $\Lambda$, that is,
\begin{equation}\label{eq:v23:reduction:002}
 k(m,n)\in\mathbb Z\qquad\text{for all }m,n\in\Lambda.
\end{equation}
\end{lemma}
\begin{proof}
Decompose $M$ into its $T$-weight spaces,
\begin{equation}\label{eq:v23:reduction:003}
 M=\bigoplus_{\lambda}M_\lambda.
\end{equation}
For $m,n\in\Lambda$, we have
\begin{equation}\label{eq:v23:reduction:004}
 \operatorname{Tr}_M(mn)=\sum_\lambda\dim M_\lambda\,\lambda(m)\lambda(n),
\end{equation}
where $\lambda(m),\lambda(n)\in\mathbb Z$. The $T$-invariance of the symplectic form $\Omega$ implies that
\begin{equation}\label{eq:v23:reduction:005}
 \Omega(M_\lambda,M_\eta)=0\qquad\text{unless }\lambda+\eta=0.
\end{equation}
Since $\Omega$ is nondegenerate, it induces a perfect pairing between $M_\lambda$ and $M_{-\lambda}$. In particular,
\begin{equation}\label{eq:v23:reduction:006}
 \dim M_\lambda=\dim M_{-\lambda}.
\end{equation}
Thus, grouping the nonzero weights into pairs $\{\lambda,-\lambda\}$, we obtain
\begin{equation}\label{eq:v23:reduction:007}
 \frac12\operatorname{Tr}_M(mn)=\sum_{\{\lambda,-\lambda\},\,\lambda\ne0}\dim M_\lambda\,\lambda(m)\lambda(n)\in\mathbb Z.
\end{equation}
On the other hand, the adjoint trace is given by
\begin{equation}\label{eq:v23:reduction:008}
 \kappa_{\mathfrak g}(m,n)=\sum_{\alpha\in\Delta}\alpha(m)\alpha(n)\in\mathbb Z,
\end{equation}
where $\Delta$ is the root system of $\mathfrak g$. Therefore,
\begin{equation}\label{eq:v23:reduction:009}
 k(m,n)=\frac12\operatorname{Tr}_M(mn)-\kappa_{\mathfrak g}(m,n)\in\mathbb Z.
\end{equation}
\end{proof}

As explained in \cite{CDG}, a magnetic charge $m$ determines a point of the affine Grassmannian through the loop $g_m(z)=z^m$. In this monopole background a field $X(z)$ of gauge weight $w$ is transformed by the factor $z^{w(m)}$, inducing the mode shift
\begin{equation}\label{eq:v23:reduction:010}
 X[n]\longmapsto X[n+w(m)].
\end{equation}
This motivates the description of magnetic sectors in terms of spectrally flowed modules of the affine vertex superalgebra.

\begin{definition}[Spectral flow and perturbative magnetic modules]\label{def:spectral-flow}
Let $m\colon\C^\times\to T$ be a cocharacter. As in \eqref{eq:v37:cocharacter-embedding}, differentiating the curve $s\mapsto m(e^s)$ at $s=0$ gives an element of the Cartan subalgebra $\h\subset\g$. Applying the affine current construction \eqref{eq:v23:framework:018} to this element, we define
\begin{equation}\label{eq:magnetic-cartan-current}
\begin{aligned}
 J_m[n]&\coloneqq\left(\left.\frac{d}{ds}m(e^s)\right|_{s=0}\right)\otimes t^n,\\
 J_m(z)&\coloneqq\sum_{n\in\Z}J_m[n]z^{-n-1}.
\end{aligned}
\end{equation}
In Lie brackets such as $[m,X]$, we use $m$ for its image in $\h$ under \eqref{eq:v37:cocharacter-embedding}. For an eigenvector $X\in\s$ of $\ad m$, write
\begin{equation}\label{eq:v23:reduction:011}
 [m,X]=w_m(X)X.
\end{equation}
At level one, we define the \emph{spectral flow} $\sigma_m$ by
\begin{equation}\label{a:eq:flow}
 \sigma_m(X[n])\coloneqq X[n+w_m(X)]+B(m,X)\delta_{n,0}.
\end{equation}
We define the \emph{perturbative magnetic module} of magnetic charge $m$ by
\begin{equation}\label{eq:v23:reduction:012}
 \mathcal V_m\coloneqq\sigma_m^*\bigl(V^B(\mathfrak s)\bigr),
\end{equation}
where $\sigma_m^*$ denotes the pullback of the affine module along $\sigma_m$.
\end{definition}

With Dirichlet boundary conditions on the gauge field, gauge transformations that are constant along the boundary act as a global symmetry \cite{DGP}. Before imposing the Nahm pole constraints, $J_m(z)$ is the affine current for the Cartan generator associated with $m$. In the sector of magnetic charge $n$, equation~\eqref{a:eq:flow} gives
\begin{equation}\label{eq:magnetic-cartan-zero-mode}
 \sigma_n\bigl(J_m[0]\bigr)=J_m[0]+k(n,m)\,\id.
\end{equation}
Since $J_m[0]$ annihilates the affine vacuum, the flowed vacuum has boundary electric charge $k(n,m)$ in the Cartan direction $m$. This is the boundary counterpart of the electric charge induced on a bulk monopole by a Chern--Simons coupling.

Physically, $\mathcal V_m$ describes the states associated with a boundary monopole operator of magnetic charge $m$ before imposing the constraints associated with the Nahm pole boundary condition. The terminology is motivated by the perturbative (one-loop) contributions around a monopole background, which preserve the magnetic charge in the absence of monopole bubbling. As we show in Proposition~\ref{prop:selection}, the intertwining operators between these modules obey the additive magnetic charge conservation law.
\begin{lemma}[Conformal grading under spectral flow]\label{lem:flow}
The map $\sigma_m$ in Definition~\ref{def:spectral-flow} is an automorphism of the centrally extended loop algebra at level one.

On $\mathcal V_m$, the Sugawara stress tensor and the Cartan current $\mu(z)$, with $\mu\in\mathfrak h$, act as
\begin{equation}\label{eq:v23:reduction:021}
 T_{\rm aff}^{(m)}(z)=T_{\rm aff}(z)+\frac{J_m(z)}{z}+\frac{k(m,m)}{2z^2}.
\end{equation}
\begin{equation}\label{eq:v23:reduction:022}
 \mu^{(m)}(z)=\mu(z)+\frac{k(m,\mu)}{z}.
\end{equation}
Therefore, the improved stress tensor transforms as
\begin{equation}\label{eq:v23:reduction:023}
\begin{aligned}
 T_{\rm aff}^{(m)}(z)-\partial_z\mu^{(m)}(z)
 ={}&T_{\rm aff}(z)-\partial_z\mu(z)\\
 &+\frac{J_m(z)}{z}+\frac{\frac12 k(m,m)+k(m,\mu)}{z^2}.
\end{aligned}
\end{equation}
Expanding the left-hand side as
\begin{equation}\label{eq:v37:flowed-virasoro-expansion}
 T_{\rm aff}^{(m)}(z)-\partial_z\mu^{(m)}(z)
 =\sum_{n\in\mathbb Z}L_n^{(m)}z^{-n-2},
\end{equation}
we obtain
\begin{equation}\label{eq:framework:d13}
\begin{aligned}
 L_n^{(m)}={}&L_n^{\rm aff}+J_m[n]+(n+1)\mu[n]\\
 &+\delta_{n,0}\left(\frac12 k(m,m)+k(m,\mu)\right),
\end{aligned}
\end{equation}
where $L_n^{\rm aff}$ are the Virasoro modes of the original Sugawara stress tensor $T_{\rm aff}(z)$. In particular,
\begin{equation}\label{eq:v23:reduction:013}
 L_0^{(m)}=L_0^{\rm aff}+J_m[0]+\mu[0]+\frac12k(m,m)+k(m,\mu).
\end{equation}
\end{lemma}
\begin{proof}
We first show that $\sigma_m$ preserves the commutation relations. Let $X,Y\in\mathfrak s$ be eigenvectors of $\operatorname{ad}m$ of definite parity. The invariance of $B$ implies
\begin{equation}\label{eq:v23:reduction:014}
\begin{aligned}
 B(m,[X,Y])&=w_m(X)B(X,Y),\\
 (w_m(X)+w_m(Y))B(X,Y)&=0.
\end{aligned}
\end{equation}
Since $[X,Y]$ has weight $w_m(X)+w_m(Y)$ whenever it is nonzero, we obtain
\begin{equation}\label{eq:v23:reduction:015}
\begin{aligned}
&[\sigma_m(X[r]),\sigma_m(Y[s])\}\\
&=[X,Y][r+s+w_m(X)+w_m(Y)]\\
&\quad +(r+w_m(X))\delta_{r+s+w_m(X)+w_m(Y),0}B(X,Y)\\
&=\sigma_m([X,Y][r+s])+r\delta_{r+s,0}B(X,Y)\\
&=\sigma_m([X[r],Y[s]\}).
\end{aligned}
\end{equation}
Since $\sigma_{-m}$ is the inverse of $\sigma_m$, the map $\sigma_m$ is an automorphism. The shifts of mode indices preserve lower truncation on each state.

We next compute the transformation of the stress tensor under spectral flow. For each $m\in\Lambda$, define the operator
\begin{equation}\label{eq:delta-domain-codomain}
 \Delta_m(z)\colon V^B(\s)\longrightarrow V^B(\s)[z,z^{-1}]
\end{equation}
by
\begin{equation}\label{eq:v23:reduction:016}
\Delta_m(z)\coloneqq z^{J_m[0]}
\exp\left(\sum_{j\geq1}\frac{(-1)^{j+1}}{j}J_m[j]z^{-j}\right).
\end{equation}
Let $\omega_{\rm aff}\coloneqq L_{-2}^{\rm aff}\mathbf1_{\rm aff}$ be the conformal vector associated with the Sugawara stress tensor $T_{\rm aff}(z)$ (see Definition~\ref{def:vosa}). By the spectral flow construction in Section~\ref{a:sec:prod}, the transformed stress tensor is given by
\begin{equation}\label{eq:v23:reduction:017}
 T_{\rm aff}^{(m)}(z)=\mathsf{Y}_{\rm aff}(\Delta_m(z)\omega_{\rm aff},z).
\end{equation}
Since $J_m(z)$ is primary of conformal weight one,
\begin{equation}\label{eq:v23:reduction:018}
\begin{aligned}
 J_m[0]\omega_{\rm aff}&=0,\\
 J_m[1]\omega_{\rm aff}&=J_m[-1]\mathbf 1_{\rm aff},\\
 J_m[j]\omega_{\rm aff}&=0\qquad(j\geq2).
\end{aligned}
\end{equation}
Moreover,
\begin{equation}\label{eq:v23:reduction:019}
 J_m[1]^2\omega_{\rm aff}=k(m,m)\mathbf 1_{\rm aff}.
\end{equation}
Consequently,
\begin{equation}\label{eq:v23:reduction:020}
 \Delta_m(z)\omega_{\rm aff}=\omega_{\rm aff}
 +\frac{J_m[-1]\mathbf 1_{\rm aff}}{z}+\frac{k(m,m)}{2z^2}\mathbf 1_{\rm aff}.
\end{equation}
Thus \eqref{eq:v23:reduction:021} follows. The transformation \eqref{eq:v23:reduction:022} of the Cartan current follows directly from \eqref{a:eq:flow}. Substituting these two expressions gives \eqref{eq:v23:reduction:023}. Comparing the coefficients of $z^{-n-2}$ gives the formula \eqref{eq:framework:d13} for $L_n^{(m)}$.
\end{proof}

It follows from Lemma~\ref{lem:flow} that
\begin{equation}\label{eq:sec3-review:vacuum-energy}
 L_0^{(m)}\mathbf1_{\rm aff}
 =\left(\frac12 k(m,m)+k(m,\mu)\right)\mathbf1_{\rm aff}.
\end{equation}
For the computation of BRST cohomology, it is convenient to subtract this vacuum energy.

\begin{definition}[Vacuum-normalized grading]\label{def:relative-grading}
We define the \emph{vacuum-normalized grading} on $\mathcal V_m$ by requiring, for each nonzero $L_0^{(m)}$-eigenvector $v$,
\begin{equation}\label{eq:sec3-review:normalized-degree}
 (\deg v)v=\left(L_0^{(m)}-\frac12 k(m,m)-k(m,\mu)\right)v.
\end{equation}
More explicitly, if $h$ is its $L_0^{(m)}$-eigenvalue,
\begin{equation}\label{eq:v38:normalized-degree-scalar}
 \deg v\coloneqq h-\frac12 k(m,m)-k(m,\mu).
\end{equation}
In particular,
\begin{equation}\label{eq:v25:relative-vacuum}
 \deg\vac_{\rm aff}=0.
\end{equation}
Let $A\in\mathfrak s$ be a weight vector of weight $w\in\mathfrak h^*$, satisfying
\begin{equation}\label{eq:v25:gauge-weight}
 [H,A]=w(H)A\qquad(H\in\mathfrak h).
\end{equation}
For the creation modes of the affine algebra before spectral flow, the vacuum-normalized degree is given by
\begin{equation}\label{eq:v25:relative-mode}
 \deg A[-r]=r+w(\ell),\qquad r\in\mathbb Z_{>0},
\end{equation}
where $\ell=m+\mu$ is defined in Definition~\ref{def:magnetic-charges}. Hence,
\begin{equation}\label{eq:sec3-review:monomial-degree}
 \deg(A_1[-r_1]\cdots A_s[-r_s]\vac_{\rm aff})
 =\sum_{i=1}^s\bigl(r_i+w_i(\ell)\bigr),
\end{equation}
where $w_i$ is the weight of $A_i$.
\end{definition}

We now impose the principal DS constraints for each magnetic charge.

\begin{definition}[Magnetic BRST complex]\label{def:magnetic-brst}
For each magnetic charge $m\in\Lambda$, we define the BRST complex by
\begin{equation}\label{eq:v23:reduction:024}
 C_m\coloneqq \mathcal V_m\otimes\mathcal F_{bc}(\mathfrak u),
\end{equation}
equipped with the BRST differential
\begin{equation}\label{a:eq:Qm}
 Q_{\mathrm B}^{(m)}\coloneqq\operatorname{Res}_{z=0}\left(\norm{c^a(\sigma_m(X_a)-\chi_a)}-\frac12 f_{ab}{}^c\norm{c^ac^bb_c}\right)(z).
\end{equation}
Here the constraint Lie algebra $\mathfrak u$ and the character $\chi$ are given in Definition~\ref{def:principal-ds}, and the ghost vertex superalgebra $\mathcal F_{bc}(\mathfrak u)$ is given in Definition~\ref{def:abs}. The notation $\sigma_m(X_a)(z)$ denotes the current obtained by applying the spectral flow \eqref{a:eq:flow} to each mode of $X_a(z)$, expressed on the underlying vector space of $\mathcal V_m$ in the original modes. Spectral flow acts trivially on the ghost sector.
\end{definition}

For $m=0$ this recovers the complex and differential of Definition~\ref{def:abs} with the principal choice of constraints.

\begin{proposition}[Nilpotency of the BRST differential]\label{a:prop:Q}
For every $m\in\Lambda$,
\begin{equation}\label{eq:v23:reduction:025}
 (Q_{\mathrm B}^{(m)})^2=0.
\end{equation}
\end{proposition}
\begin{proof}
Since spectral flow preserves the current commutation relations and the ghost system is unchanged, the OPE calculation in Section~\ref{a:sec:naive-brst} applies to $C_m$ in the vertex-module realization of Section~\ref{a:sec:prod}. In particular, the same BRST calculation gives $(Q_{\mathrm B}^{(m)})^2=0$.
\end{proof}

\begin{definition}[Ghost-number grading of the BRST complex]\label{def:v39:ghost-number-grading}
We decompose the BRST complex according to the ghost number of Definition~\ref{def:abs} as
\begin{equation}\label{eq:v39:ghost-number-decomposition}
 C_m=\bigoplus_{j\in\mathbb Z}C_m^j,
\end{equation}
where
\begin{equation}\label{eq:v39:ghost-number-piece}
 C_m^j\coloneqq\{v\in C_m\mid\deg_{\rm gh}v=j\}.
\end{equation}
It follows from \eqref{a:eq:Qm} that $Q_{\mathrm B}^{(m)}$ is odd and
\begin{equation}\label{eq:v39:brst-ghost-degree}
 \deg_{\rm gh}Q_{\mathrm B}^{(m)}=1.
\end{equation}
By Proposition~\ref{a:prop:Q}, we obtain the cochain complex
\begin{equation}\label{eq:v23:reduction:026}
 \cdots\xrightarrow{Q_{\mathrm B}^{(m)}}C_m^{j-1}
 \xrightarrow{Q_{\mathrm B}^{(m)}}C_m^j
 \xrightarrow{Q_{\mathrm B}^{(m)}}C_m^{j+1}
 \xrightarrow{Q_{\mathrm B}^{(m)}}\cdots .
\end{equation}
\end{definition}

On $C_m$, the Virasoro generator $L_0^{\rm tot}$ associated with the total stress tensor \eqref{eq:v23:framework:025} acts as
\begin{equation}\label{eq:review:total-L0}
 \left.L_0^{\rm tot}\right|_{C_m}
 =L_0^{(m)}\otimes\mathrm{id}+\mathrm{id}\otimes L_0^{bc},
\end{equation}
where $L_0^{bc}$ is the zeroth Virasoro generator associated with the ghost stress tensor $T_{bc}$. The BRST differential preserves the conformal grading:
\begin{equation}\label{eq:v39:brst-conformal-grading}
 [Q_{\mathrm B}^{(m)},L_0^{\rm tot}]=0
\end{equation}
on $C_m$, since the BRST current remains primary of conformal weight one with respect to the total stress tensor.

\begin{definition}[Magnetic BRST cohomology]\label{def:reduced-sector}
For each magnetic charge $m\in\Lambda$, we define the \emph{magnetic BRST cohomology module} by
\begin{equation}\label{eq:v23:reduction:027}
 \HH_m\coloneqq H^\bullet(C_m,Q_{\mathrm B}^{(m)}),
\end{equation}
where
\begin{equation}\label{eq:v40:cohomology-sum}
 H^\bullet(C_m,Q_{\mathrm B}^{(m)})
 \coloneqq\bigoplus_{j\in\mathbb Z}H^j(C_m,Q_{\mathrm B}^{(m)})
\end{equation}
and
\begin{equation}\label{eq:v40:cohomology-degree}
 H^j(C_m,Q_{\mathrm B}^{(m)})
 \coloneqq
 \frac{\ker(Q_{\mathrm B}^{(m)}\colon C_m^j\to C_m^{j+1})}
 {\operatorname{im}(Q_{\mathrm B}^{(m)}\colon C_m^{j-1}\to C_m^j)}.
\end{equation}
\end{definition}

After BRST reduction, non-additive channels are no longer excluded by the pre-reduction argument for magnetic charge conservation. As shown in Section~\ref{sec:magnetic-selection}, the zero modes that enforce additive magnetic charge conservation before reduction need not commute with the BRST differential. Finding a non-additive intertwining operator and showing that it occurs in the vertex product are separate steps. Section~\ref{a:sec:prod} describes the action of the neutral algebra on these modules.

The magnetic BRST cohomology modules provide the states from which we seek to construct the B-twisted boundary vertex superalgebra. We now specify the extension problem, before establishing the properties of the individual sectors.

\begin{definition}[State space of the B-twisted boundary vertex superalgebra]\label{def:b-twisted-boundary}
For the gauge data $(G,M)$ of Section~\ref{a:sec:input}, let $\epsilon\colon\Lambda\to\Z_2$ be the parity shift. We define the candidate super vector space, before removing any free factors, by
\begin{equation}\label{eq:v27:boundary-space}
 \mathbb V_B(G,M)\coloneqq\bigoplus_{m\in\Lambda_+}\Pi^{\epsilon(m)}\HH_m,
 \qquad \epsilon(m)\coloneqq k(m,m)\bmod 2.
\end{equation}
Here $\Pi$ denotes the parity reversal defined in Appendix~\ref{app:va}, \eqref{eq:v40:parity-reversal}. Explicitly,
\begin{equation}\label{eq:v40:magnetic-parity-cases}
 \Pi^{\epsilon(m)}\HH_m=
 \begin{cases}
 \HH_m,& k(m,m)\text{ is even},\\
 \Pi\HH_m,& k(m,m)\text{ is odd}.
 \end{cases}
\end{equation}
The shifted copies \(\Pi^{\epsilon(m)}\HH_m\) carry the action of the neutral algebra \(\HH_0\) described in Section~\ref{a:sec:prod}. The grading and translation are induced by the total conformal vector of the BRST construction. When the neutral algebra $\HH_0$ and its shifted modules satisfy the conditions of Definition~\ref{def:local-extension}, a \emph{local extension} of $\HH_0$ by the sectors of nonzero magnetic charge is a vertex superalgebra structure on $\mathbb V_B(G,M)$ in the sense of that definition. It preserves the vertex product of $\HH_0$, its action on the magnetic sectors, the vacuum, the conformal vector, translation, the grading and parity. Its fields are mutually local. We call it a \emph{simple local extension} if it has no nonzero proper ideals. For input magnetic charges $m,n$ and output magnetic charge $p$, an OPE channel is the component of the vertex product in the sector of charge $p$. We call the channel \emph{additive} if $p=m+n$ and \emph{non-additive} otherwise.

A non-additive component is given by an intertwining operator of the form
\begin{equation}\label{eq:v27:boundary-channel}
 I_{m,n}^{p}\colon\Pi^{\epsilon(m)}\HH_m\otimes\Pi^{\epsilon(n)}\HH_n
 \longrightarrow\bigl(\Pi^{\epsilon(p)}\HH_p\bigr)((z)),\qquad p\ne m+n.
\end{equation}
The OPE contains only integer powers of \(z\) and preserves the \(\Z_2\)-grading defined by the parity shifts. We denote a chosen extension by $V_B(G,M)$. We call it a B-twisted boundary vertex operator superalgebra (VOSA) when it also satisfies the grading conditions of Definition~\ref{def:vosa}; simplicity is a further requirement for the simple VOSA sought here.
\end{definition}

The conformal vector of the extension is the one in the neutral sector \(\HH_0\). Its self-OPE is therefore the same as in \(\HH_0\), and the extension has central charge \(c_B\) given by \eqref{eq:framework:boundary-central-charge}.

The parity shift is motivated by the exchange statistics of the spectral-flow vacuum fields \(\mathsf{Y}^{\mathrm{add}}([\vac_{\rm aff}]_m,z)=\Gamma_m(z)\) defined in \eqref{a:eq:Gamma}. As shown in \eqref{eq:v55:flow-order-powers}, the OPE of two such fields contains the factor
\begin{equation}\label{eq:v40:exchange-factor}
 (z-w)^{k(m,m)}.
\end{equation}
Exchanging the two fields gives
\begin{equation}\label{eq:v40:exchange-sign}
 (w-z)^{k(m,m)}=(-1)^{k(m,m)}(z-w)^{k(m,m)}.
\end{equation}
To make the parity of the shifted vacuum consistent with the exchange statistics of the corresponding field, we introduce the parity shift $\epsilon(m)=k(m,m)\bmod2$. Since the ghost contribution to the leading OPE power is an even integer (see \eqref{a:eq:power}), the same parity shift is required after BRST reduction.

\subsection{Magnetic charge selection rules}\label{sec:magnetic-selection}
We first investigate the possible OPE channels between magnetic sectors before DS reduction. Using the zero modes of the currents $\xi(\phi(z))$, we show that the magnetic charge of the output sector must be the sum of the incoming magnetic charges, i.e., magnetic charges are conserved in the OPE. In particular, for a nonzero dominant magnetic charge $m$, the OPE between two states in $\mathcal V_m$ cannot contain the vacuum channel, since $2m\ne0$. As we show in Section~\ref{sec:add}, when the root system is nonempty, a vertex superalgebra on the full family of dominant magnetic sectors with only additive products cannot be simple.
\begin{proposition}[Magnetic charge conservation before DS reduction]\label{prop:selection}
For $l,m,n\in\Lambda$, we have
\begin{equation}\label{eq:framework:d23}
 \mathcal I_{V^B(\mathfrak s)}\binom{\mathcal V_l}{\mathcal V_m\ \mathcal V_n}=0\quad\text{unless}\quad l=m+n.
\end{equation}
Similarly, for the BRST complexes, we have
\begin{equation}\label{eq:v23:reduction:028}
 \mathcal I_{C_0}\binom{C_l}{C_m\ C_n}=0\quad\text{unless}\quad l=m+n.
\end{equation}
\end{proposition}
\begin{proof}
We extend $\xi\in\h^*$ to an element of $\g^*$ by
\begin{equation}\label{eq:v23:reduction:029}
 \xi(x)\coloneqq\begin{cases}
 \xi(x),&x\in\h,\\
 0,&x\in\g_\alpha,\quad\alpha\in\Delta,
 \end{cases}
\end{equation}
and use the same symbol $\xi$ for the extension.
For $X\in\g$, $\eta\in\g^*$ and $\psi\in\Pi M$, the commutation relations in Section~\ref{a:sec:input} give
\begin{equation}\label{eq:v23:reduction:030}
\begin{aligned}
 [\xi(\phi[0]),X[r]]&=(\xi\circ\ad_X)(\phi[r]),\\
 [\xi(\phi[0]),\eta(\phi[r])]&=0,\\
 [\xi(\phi[0]),\psi[r]]&=0.
\end{aligned}
\end{equation}
Since $\xi(\phi[0])\vac_{\rm aff}=0$, we obtain
\begin{equation}\label{eq:v23:reduction:031}
\begin{aligned}
 &\xi(\phi[0])X_1[-r_1]\cdots X_N[-r_N]\vac_{\rm aff}\\
 &\quad=\sum_{i=1}^N X_1[-r_1]\cdots (\xi\circ\ad_{X_i})(\phi[-r_i])\cdots X_N[-r_N]\vac_{\rm aff},
 \qquad r_i>0.
\end{aligned}
\end{equation}
It follows that
\begin{equation}\label{eq:v23:reduction:032}
 (\xi(\phi[0]))^{N+1}X_1[-r_1]\cdots X_N[-r_N]\vac_{\rm aff}=0.
\end{equation}
The same holds for states containing $N$ creation modes from $\g$ together with arbitrary factors of $\eta(\phi[r])$ and $\psi[r]$. Hence, for any $u\in V^B(\mathfrak s)$, there exists a positive integer $p$ such that
\begin{equation}\label{eq:v23:reduction:033}
 (\xi(\phi[0]))^p u=0.
\end{equation}
Thus $\xi(\phi[0])$ is locally nilpotent on $V^B(\mathfrak s)$.

For any $m\in\Lambda$, we have $[m,\xi]=0$ and $B(m,\xi)=\xi(m)$. By Lemma~\ref{lem:flow}, the action of $\xi(\phi[0])$ on $\mathcal V_m$ is therefore given by
\begin{equation}\label{eq:v23:reduction:034}
 \sigma_m(\xi(\phi[0]))=\xi(\phi[0])+\xi(m)\id,
\end{equation}
Here $\id$ denotes the identity operator. The right-hand side acts on the underlying vector space $V^B(\mathfrak s)$.
For any $a\in\mathcal V_m$ and $b\in\mathcal V_n$, local nilpotency on this vector space implies that there exist positive integers $p,q$ such that
\begin{equation}\label{eq:v23:reduction:035}
\begin{aligned}
 (\sigma_m(\xi(\phi[0]))-\xi(m)\id)^p a&=(\xi(\phi[0]))^p a=0,\\
 (\sigma_n(\xi(\phi[0]))-\xi(n)\id)^q b&=(\xi(\phi[0]))^q b=0.
\end{aligned}
\end{equation}
Let $I\in \mathcal I_{V^B(\mathfrak s)}\binom{\mathcal V_l}{\mathcal V_m\ \mathcal V_n}$. The zero-mode Jacobi identity gives
\begin{equation}\label{eq:v23:reduction:036}
\begin{aligned}
 \sigma_l(\xi(\phi[0]))I(a,z)b
 &=I(\sigma_m(\xi(\phi[0]))a,z)b\\
 &\quad+I(a,z)\sigma_n(\xi(\phi[0]))b.
\end{aligned}
\end{equation}
Iterating this identity, for any integer $k\geq0$ we obtain
\begin{equation}\label{eq:v23:reduction:037}
\begin{aligned}
 &\bigl(\sigma_l(\xi(\phi[0]))-(\xi(m)+\xi(n))\id\bigr)^kI(a,z)b\\
 &\quad=\sum_{j=0}^k\binom{k}{j}
 I\bigl((\sigma_m(\xi(\phi[0]))-\xi(m)\id)^ja,z\bigr)\\
 &\hspace{42mm}\times(\sigma_n(\xi(\phi[0]))-\xi(n)\id)^{k-j}b.
\end{aligned}
\end{equation}
For $k=p+q-1$, each term vanishes since $j\geq p$ or $k-j\geq q$. Thus
\begin{equation}\label{eq:framework:d24}
 \bigl(\sigma_l(\xi(\phi[0]))-(\xi(m)+\xi(n))\id\bigr)^{p+q-1}I(a,z)b=0.
\end{equation}
On the underlying vector space of $\mathcal V_l$, we have
\begin{equation}\label{eq:v23:reduction:038}
 \sigma_l(\xi(\phi[0]))-(\xi(m)+\xi(n))\id
 =\xi(\phi[0])+\xi(l-m-n)\id.
\end{equation}
If $\xi(l-m-n)\ne0$, this operator has the inverse
\begin{equation}\label{eq:v23:reduction:039}
 \frac{1}{\xi(l-m-n)}\sum_{j\geq0}
 \left(-\frac{\xi(\phi[0])}{\xi(l-m-n)}\right)^j.
\end{equation}
The sum is finite on each state by local nilpotency. Applying the $(p+q-1)$-th power of the inverse coefficientwise to \eqref{eq:framework:d24} gives $I(a,z)b=0$ for all $a,b$. Hence $I\ne0$ requires
\begin{equation}\label{eq:v23:reduction:040}
 \xi(l-m-n)=0
\end{equation}
for all $\xi\in\h^*$. Since $\h^*$ separates the cocharacters in $\h$, we have $l=m+n$. No Weyl quotient is taken.

Since spectral flow acts trivially on the ghost sector, the same proof applies to the BRST complexes by replacing
\begin{equation}\label{eq:v23:reduction:041}
 \sigma_k(\xi(\phi[0]))\quad\text{with}\quad
 \sigma_k(\xi(\phi[0]))\otimes\id_{\mathcal F_{bc}(\mathfrak u)}
 \qquad(k=l,m,n).
\end{equation}
\end{proof}
In particular, a vacuum channel before DS reduction requires $m+n=0$.

To investigate whether non-additive channels can occur after DS reduction, we check whether $\sigma_m(\xi(\phi[0]))$ on $C_m$ commutes with the BRST differential $Q_{\mathrm B}^{(m)}$, with $\xi\in\h^*$ extended to $\g^*$ as above.

Recall that the coadjoint action is given by
\begin{equation}\label{eq:v24:coadjoint}
 \ad_X^*\xi=-\xi\circ\ad_X.
\end{equation}
Choose a constraint basis from the two summands of $\mathfrak u$. Spectral flow acts on currents mode by mode and preserves the mode commutators. For each $X_a\in\n$, we have
\begin{equation}\label{eq:v23:reduction:042}
 [\sigma_m(\xi(\phi[0])),\sigma_m(X_a(z))]
 =-\sigma_m\bigl((\ad_{X_a}^*\xi)(\phi(z))\bigr).
\end{equation}
The zero mode $\sigma_m(\xi(\phi[0]))$ commutes with the constraints in $\mathfrak p$ and all ghost fields. It follows from \eqref{a:eq:Qm} that
\begin{equation}\label{eq:framework:d25}
 [\sigma_m(\xi(\phi[0])),Q_{\mathrm B}^{(m)}]
 =-\sum_{a:\,X_a\in\n}\Res_{z=0}\norm{c^a(z)\,\sigma_m\bigl((\ad_{X_a}^*\xi)(\phi(z))\bigr)}.
\end{equation}
Contracting with the corresponding antighost modes isolates each term in the sum. By the PBW basis of the universal affine vacuum module and the invertibility of spectral flow, a nonzero such current cannot have all its flowed modes acting trivially. Thus, the commutator vanishes if and only if
\begin{equation}\label{eq:v24:descent-condition}
 \ad_X^*\xi=0\qquad\text{for all }X\in\n.
\end{equation}
In particular, for general $\xi\in\h^*$, the action of $\sigma_m(\xi(\phi[0]))$ does not commute with the BRST differential and hence does not descend directly to BRST cohomology. Consequently, intertwining operators of the form
\begin{equation}\label{eq:v23:reduction:043}
 I\colon\HH_m\otimes\HH_n\longrightarrow\HH_p\{z\},\qquad p\ne m+n,
\end{equation}
are no longer excluded by the selection rule of Proposition~\ref{prop:selection}. The existence of such intertwining operators still has to be proved.

A nonzero OPE component is a \emph{monopole screening channel} if its output charge lies strictly below the sum of the input charges in the dominance order (Definition~\ref{def:screening}). This decrease is analogous to monopole bubbling \cite{BFN,BDG}. Sections~\ref{sec:add} and~\ref{sec:threepoint} discuss conditions for non-additive channels, and Section~\ref{sec:fourpoint} gives a criterion for mutual locality.

However, magnetic charge conservation still holds for the central part of the gauge group, as shown in the following lemma.
\begin{lemma}[Central magnetic charge conservation after DS reduction]\label{lem:central}
Let
\begin{equation}\label{eq:v24:coroot-lattice}
 Q^\vee\coloneqq\sum_i\Z\alpha_i^\vee
\end{equation}
be the coroot lattice. For every $\xi\in\g^*$ satisfying
\begin{equation}\label{eq:v24:central-covector}
 \xi([\g,\g])=0,
\end{equation}
the element $\xi$ is central in $\s$, and
\begin{equation}\label{eq:v24:central-brst-statement}
 [\sigma_m(\xi(\phi[r])),Q_{\mathrm B}^{(m)}]=0\qquad(r\in\Z).
\end{equation}
Moreover, the zero mode $\sigma_m(\xi(\phi[0]))$ acts on both $C_m$ and $\HH_m$ as $\xi(m)\id$.

Suppose that the neutral algebra contains the BRST cohomology classes of these currents and that they act on the magnetic sectors as above. Then the existence of a nonzero intertwining operator
\begin{equation}\label{eq:v24:central-intertwiner}
 I\colon\HH_m\otimes\HH_n\longrightarrow\HH_p\{z\}
\end{equation}
implies that
\begin{equation}\label{eq:v24:central-additivity}
 \xi(p)=\xi(m)+\xi(n)
\end{equation}
for every such $\xi$. Equivalently,
\begin{equation}\label{eq:central}
 m+n-p\in\Lambda\cap(Q^\vee\otimes_{\Z}\mathbb Q).
\end{equation}
\end{lemma}
\begin{proof}
Since $\xi([\g,\g])=0$, we have
\begin{equation}\label{eq:v24:central-finite-bracket}
 [X,\xi]=\ad_X^*\xi=0\qquad(X\in\g).
\end{equation}
The other brackets with $\xi$ also vanish by \eqref{a:eq:s}, so $\xi$ is central in $\s$. The commutation relation in the affine Lie superalgebra, from \eqref{eq:framework:d09}, is
\begin{equation}\label{eq:v24:central-affine-bracket}
 [\xi(\phi[r]),X[s]]=r\,\xi(X)\delta_{r+s,0}.
\end{equation}
Since $\n\subset[\g,\g]$, the right-hand side vanishes for $X\in\n$. Furthermore, the modes of $\xi(\phi(z))$ commute with the constraints in $\mathfrak p$ (including the central term) and all ghost fields. Since spectral flow preserves the mode commutators, it follows that
\begin{equation}\label{eq:v23:reduction:044}
 [\sigma_m(\xi(\phi[r])),Q_{\mathrm B}^{(m)}]=0\qquad(r\in\Z).
\end{equation}
In particular, the current state $\xi(\phi[-1])\vac_{\rm aff}\otimes\vac_{\rm gh}$ in $C_0$ is BRST closed.

The zero mode $\xi(\phi[0])$ annihilates the vacuum and commutes with all creation operators. Hence,
\begin{equation}\label{eq:v24:central-unflowed-zero}
 \xi(\phi[0])=0\qquad\text{on }V^B(\mathfrak s).
\end{equation}
By the definition of spectral flow \eqref{a:eq:flow}, we obtain
\begin{equation}\label{eq:v23:reduction:045}
\begin{aligned}
 \sigma_m(\xi(\phi[0]))&=\xi(\phi[0])+B(m,\xi)\id\\
 &=\xi(m)\id.
\end{aligned}
\end{equation}
Since spectral flow leaves the ghost system unchanged, the zero mode acts as $\xi(m)\id$ on $C_m$ and hence on $\HH_m$.

The zero-mode Jacobi identity for the intertwining operator $I$ gives
\begin{equation}\label{eq:v23:reduction:046}
\begin{aligned}
 \xi(p)I(a,z)b
 &=I(\xi(m)a,z)b+I(a,z)\xi(n)b\\
 &=(\xi(m)+\xi(n))I(a,z)b.
\end{aligned}
\end{equation}
Since $I\ne0$, we obtain
\begin{equation}\label{eq:v24:central-additivity-proof}
 \xi(p)=\xi(m)+\xi(n).
\end{equation}
The common kernel in $\h$ of all $\xi$ satisfying $\xi([\g,\g])=0$ is
\begin{equation}\label{eq:v24:coroot-span}
 \h\cap[\g,\g]=Q^\vee\otimes_{\Z}\C.
\end{equation}
Intersecting with the cocharacter lattice $\Lambda$, we obtain
\begin{equation}\label{eq:v24:central-saturation-proof}
 m+n-p\in\Lambda\cap(Q^\vee\otimes_{\Z}\mathbb Q),
\end{equation}
since the coroots are integral. This completes the proof.
\end{proof}

\begin{remark}[Central currents]\label{rem:central-currents}
Under principal Nahm pole reduction, the subspace of the neutral BRST cohomology represented by the original gauge Cartan currents is naturally isomorphic to the center $\mathfrak z(\g)$ of the gauge Lie algebra. In particular, $J_m(z)$ descends to BRST cohomology precisely when the image of $m$ in $\h$ lies in $\mathfrak z(\g)$.

For such $m$ and for $\xi([\g,\g])=0$, the zero-mode actions in a dominant sector of magnetic charge $n$ are
\begin{equation}\label{eq:central-current-zero-mode-actions}
\begin{aligned}
 \sigma_n\bigl(J_m[0]\bigr)[\vac_n]
 &=k(n,m)[\vac_n],\\
 \sigma_n\bigl(\xi(\phi[0])\bigr)
 &=\xi(n)\,\id_{\HH_n}.
\end{aligned}
\end{equation}
The first eigenvalue is the boundary electric charge of the shifted vacuum (Definition~\ref{def:filled-vector}). The second measures the central magnetic charge throughout the sector.
\end{remark}

Thus, the conserved magnetic charge takes values in
\begin{equation}\label{eq:v24:central-quotient}
 \frac{\Lambda}{\Lambda\cap(Q^\vee\otimes_{\Z}\mathbb Q)}
 \simeq\frac{\pi_1(G)}{\operatorname{Tor}\pi_1(G)},
\end{equation}
where $\pi_1(G)\simeq\Lambda/Q^\vee$. The central zero-mode argument alone does not establish the conservation of torsion magnetic charges. Theorem~\ref{thm:magnetic-oper-support} below strengthens this result to conservation in the full quotient \(\Lambda/Q^\vee\) for the magnetic sector family of Definition~\ref{def:b-twisted-boundary}.

If the current state $\xi(\phi[-1])\vac_{\rm aff}\otimes\vac_{\rm gh}$ were BRST exact, its modes would act trivially on BRST cohomology. This is impossible on a nonzero sector $\HH_m$ with $\xi(m)\ne0$. When taking a commutant or restricting to multiplicity spaces, one must check again whether the neutral algebra contains these currents and whether they act as above.

\step{The overall magnetic charge}
For the compact gauge group $U(N)$, whose complexification is $GL_N(\C)$, the trace character gives the overall magnetic charge
\begin{equation}\label{eq:topcharge}
 Q_T(m)\coloneqq\sum_{i=1}^N m_i.
\end{equation}
Lemma~\ref{lem:central} implies that
\begin{equation}\label{eq:v24:topcharge-additivity}
 Q_T(p)=Q_T(m)+Q_T(n).
\end{equation}
Thus, the overall $U(1)$ magnetic charge is conserved even in non-additive channels. The magnetic charge can be decomposed as
\begin{equation}\label{eq:v24:topcharge-decomposition}
 m=\frac{Q_T(m)}{N}(1,\ldots,1)+m_{\rm rel}.
\end{equation}
However, since
\begin{equation}\label{eq:v24:unitary-quotient}
 U(N)=(U(1)\times SU(N))/\mathbb Z_N,
\end{equation}
the traceless part $m_{\rm rel}$ need not be an integral $SU(N)$ cocharacter. This conservation law therefore does not imply a factorization of the vertex superalgebra into its abelian and non-abelian parts.

\subsection{BRST cohomology vanishing theorem}
We use the magnetic complexes $C_m$ constructed in Definition~\ref{def:magnetic-brst}, with the vacuum-normalized grading on $\mathcal V_m$ introduced in Definition~\ref{def:relative-grading}. The original affine vacuum and the ordinary ghost vacuum have ghost number zero. We work with the algebraic complex: every vector is a finite linear combination of finite mode monomials.

For dominant $m$, spectral flow moves the creation threshold of each constraint of root $-\alpha$ by $\alpha(m)\geq0$. We introduce a ghost vacuum in which the displaced ghost modes are occupied.

\begin{definition}[Shifted vacuum vector]\label{def:filled-vector}
For dominant $m$, we define the shifted vacuum vector $\vac_m$ in $C_m$ as the tensor product of the affine vacuum before spectral flow and the ghost vacuum for the shifted modes. Fix an ordering of the positive roots and of the two constraint species for each root. Let $a$ run over both constraint species associated with each negative root $-\alpha_a$. Explicitly,
\begin{equation}\label{a:eq:filled}
 \vac_m\coloneqq \vac_{\rm aff}\otimes
 \left(\prod_a\prod_{i=1}^{\alpha_a(m)}c^a_{(-i)}\right)\vac_{\rm gh}.
\end{equation}
Here $\vac_{\rm aff}$ and $\vac_{\rm gh}$ denote the original affine vacuum and the ordinary ghost vacuum, respectively.
\end{definition}

Since each positive root contributes two constraint species, the ghost number of $\vac_m$ is
\begin{equation}\label{eq:v25:filled-degree}
 \deg_{\rm gh}\vac_m=\sum_a\alpha_a(m)=2\sum_{\alpha\in\Delta_+}\alpha(m)=4\rho(m).
\end{equation}
We measure the energy of states in $C_m$ relative to the improved energy of $\vac_m$ when $m$ is dominant. The shifted ghost modes are described in Appendix~\ref{a:sec:ghost}.

\begin{theorem}[Vanishing theorem]\label{a:thm:main}
Use the principal DS reduction of Definition~\ref{def:principal-ds}. If \(m\notin\Lambda_+\), then \(C_m\) is contractible. For \(m\in\Lambda_+\), the BRST cohomology is concentrated in ghost degree \(g_m\coloneqq 4\rho(m)\), and the class of the shifted vacuum vector is nonzero:
\begin{equation}\label{eq:main:vanishing-other-degrees}
 H^j(C_m,Q_{\mathrm B}^{(m)})=0 \qquad \text{for }j\ne 4\rho(m),
\end{equation}
and
\begin{equation}\label{a:eq:main}
 0\ne[\vac_m]\in H^{4\rho(m)}(C_m,Q_{\mathrm B}^{(m)}).
\end{equation}
\end{theorem}

We refer to $[\vac_m]$ as the shifted vacuum class.\footnote{The shifted vacuum class need not correspond to a monopole operator in the Coulomb branch chiral ring. For \(SU(2)\) SQCD with \(N_f\geq3\), the image of \([\vac_{\alpha^\vee}]\) in the reduced even \(C_2\)-algebra corresponds to \(c(\Tr\phi^2)^{N_f-1}\), where \(c\) is a nonzero constant, under the isomorphism of Section~\ref{sec:su2-associated} (see \cite{SQCD}).}

\begin{corollary}[Graded character]\label{a:cor:graded-character}
Let \(m\in\Lambda_+\), and take the improved conformal energy of \(\vac_m\) as the origin. The resulting grading on \(\HH_m\) is bounded below and has finite-dimensional graded components. Its ordinary character is
\begin{equation}\label{a:eq:hilbert}
 \sum_s\dim(\HH_m)_s\,q^s=
 \prod_{n\ge1}(1-q^n)^{-2(\dim\h-a_n)}
 \prod_{\lambda\in\mathrm{wt}(M)}\prod_{r\ge1}
 (1+q^{r+\lambda(\ell)})^{\dim M_\lambda},
\end{equation}
where \(a_n\coloneqq \#\{\alpha\in\Delta_+:\alpha(\ell)=n\}\) and the product runs over the distinct weights of \(M\).
\end{corollary}

We prove Theorem~\ref{a:thm:main} and Corollary~\ref{a:cor:graded-character} in Appendix~\ref{app:brst-cohomology}.

\subsection{Character and supercharacter}\label{a:sec:examples}
By \eqref{eq:v39:brst-conformal-grading}, $L_0^{\rm tot}$ descends to $\HH_m$. We define the character and supercharacter of $\mathbb V_B(G,M)$ by
\begin{align}
 \ch\mathbb V_B(G,M)(q)&\coloneqq\Tr_{\mathbb V_B(G,M)}q^{L_0^{\rm tot}},\label{eq:review:character-definition}\\
 \operatorname{sch}\mathbb V_B(G,M)(q)&\coloneqq\Tr_{\mathbb V_B(G,M)}\left((-1)^Fq^{L_0^{\rm tot}}\right),\label{eq:review:supercharacter-definition}
\end{align}
where $(-1)^F$ is the parity operator.

To determine whether the conformal weights in $\bigoplus_{m\in\Lambda_+}\Pi^{\epsilon(m)}\HH_m$ are bounded below and whether the eigenspaces of $L_0^{\rm tot}$ are finite-dimensional, we compute the lowest conformal weight in each magnetic sector. We first compute the conformal weight of the shifted vacuum vector $\vac_m$. We denote the $L_0^{\rm tot}$-eigenvalue of a nonzero eigenvector $v$ by $\wt_{\rm tot}(v)$. By Definition~\ref{def:abs}, the ghost $c^a$ appearing in \eqref{a:eq:filled} has conformal weight $h_a=\alpha_a(\mu)$ (see \eqref{eq:v23:framework:027}). Hence the mode $c^a_{(-i)}$ increases the conformal weight by $\alpha_a(\mu)+i-1$. From \eqref{eq:sec3-review:vacuum-energy} and \eqref{a:eq:filled}, we obtain
\begin{equation}\label{eq:v45:shifted-vacuum-weight}
\begin{aligned}
 \wt_{\rm tot}(\vac_m)
 &=\frac12 k(m,m)+k(m,\mu)+2\sum_{\alpha\in\Delta_+}\sum_{i=1}^{\alpha(m)}
              \bigl(\alpha(\mu)+i-1\bigr)\\
 &=\frac14\Tr_M(m^2)+\frac12\Tr_M(m\mu)-2\rho(m).
\end{aligned}
\end{equation}

When the graded traces are well defined, \eqref{a:eq:hilbert} and \eqref{eq:v45:shifted-vacuum-weight} give the character
\begin{equation}\label{eq:v45:full-character}
\begin{aligned}
 \ch\mathbb V_B(G,M)(q)
 ={}&\sum_{m\in\Lambda_+} q^{\wt_{\rm tot}(\vac_m)}
       \prod_{n\ge1}(1-q^n)^{-2(\dim\h-a_n)}\\
 &\qquad\times\prod_{\lambda\in\wt(M)}\prod_{r\ge1}
          \bigl(1+q^{r+\lambda(\ell)}\bigr)^{\dim M_\lambda},
\end{aligned}
\end{equation}
where $\ell=m+\mu$ and $a_n=\#\{\alpha\in\Delta_+:\alpha(\ell)=n\}$ in each summand. The supercharacter is
\begin{equation}\label{eq:v45:full-supercharacter}
\begin{aligned}
 \operatorname{sch}\mathbb V_B(G,M)(q)
 ={}&\sum_{m\in\Lambda_+}(-1)^{\epsilon(m)}q^{\wt_{\rm tot}(\vac_m)}
       \prod_{n\ge1}(1-q^n)^{-2(\dim\h-a_n)}\\
 &\qquad\times\prod_{\lambda\in\wt(M)}\prod_{r\ge1}
          \bigl(1-q^{r+\lambda(\ell)}\bigr)^{\dim M_\lambda}.
\end{aligned}
\end{equation}
Since the shifted vacuum \(\vac_m\) has even parity before the parity shift, the overall sign \((-1)^{\epsilon(m)}\) arises from the parity shift of the \(m\)-sector.

The exponents \(r+\lambda(\ell)\) in \eqref{a:eq:hilbert} can be negative. Hence the shifted vacuum class \([\vac_m]\) need not have the lowest conformal weight in \(\HH_m\). The lowest conformal weight in \(\HH_m\) is obtained by adding the lowest exponent of \(q\) in \eqref{a:eq:hilbert} to \(\wt_{\rm tot}(\vac_m)\). We define the difference between the lowest conformal weights of \(\HH_m\) and \(\HH_0\) by
\begin{equation}\label{eq:relative-lowest-weight}
 h(m)\coloneqq
 \min_{\OO\in\HH_m}\wt_{\rm tot}(\OO)
 -
 \min_{\OO\in\HH_0}\wt_{\rm tot}(\OO),
\end{equation}
where the minima are taken over nonzero states of definite conformal weight.

To study the behavior of $h(m)$ at large magnetic charge, we define the function $\delta_\infty(x)$ for $x\in\Lambda\otimes_{\mathbb Z}\mathbb R$ by
\begin{equation}\label{a:eq:slope}
 \delta_\infty(x)\coloneqq\frac14\sum_{\lambda\in\mathrm{wt}(M)}\dim M_\lambda\,|\lambda(x)|-\sum_{\alpha\in\Delta_+}\alpha(x).
\end{equation}

\begin{proposition}[Lower boundedness of conformal weights and finite-dimensional weight spaces]\label{a:prop:growth}
For each dominant magnetic charge $m\in\Lambda_+$,
\begin{equation}\label{a:eq:min}
\begin{aligned}
 h(m)={}&\frac14\sum_{\lambda\in\mathrm{wt}(M)}\dim M_\lambda
          \bigl(|\lambda(m+\mu)|-|\lambda(\mu)|\bigr)\\
 &-\sum_{\alpha\in\Delta_+}\alpha(m).
\end{aligned}
\end{equation}
In particular,
\begin{equation}\label{eq:v52:asymptotic-weight}
 \lim_{N\to\infty}\frac{h(Nm)}{N}=\delta_\infty(m).
\end{equation}
The eigenvalues of $L_0^{\rm tot}$ on $\mathbb V_B(G,M)$ are bounded below and each eigenspace is finite-dimensional if and only if
\begin{equation}\label{eq:v52:finite-grading-condition}
 \delta_\infty(x)>0
\end{equation}
for every nonzero dominant $x\in\Lambda\otimes_{\mathbb Z}\mathbb R$.
\end{proposition}
\begin{proof}
From \eqref{a:eq:hilbert}, the lowest exponent of $q$ is obtained by selecting $q^{r+\lambda(\ell)}$ from every factor with a negative exponent. For a pair of opposite weights $\lambda,-\lambda$, we use
\begin{equation}\label{eq:reduction:d36}
 \sum_{\substack{r\geq1\\r<u}}(r-u)
 =-\frac12\left(u^2-u+\{u\}(1-\{u\})\right),
\end{equation}
where $u=|\lambda(m+\mu)|$ and $\{u\}$ denotes the fractional part of $u$.
Since $\lambda(m)$ is an integer and the fractional term is invariant under a change of sign, this term cancels when we subtract the contribution at $m=0$. Adding the matter contribution in \eqref{eq:v45:shifted-vacuum-weight}, we obtain
\begin{equation}\label{eq:v53:pair-cancellation}
\begin{aligned}
 &\frac12\left(\lambda(m+\mu)^2-\lambda(\mu)^2\right)\\
 &\quad-\frac12\bigl(
 \lambda(m+\mu)^2-\lambda(\mu)^2
 -|\lambda(m+\mu)|+|\lambda(\mu)|
 \bigr)\\
 &=\frac12\left(|\lambda(m+\mu)|-|\lambda(\mu)|\right).
\end{aligned}
\end{equation}
Summing over the weight pairs with multiplicity and including the term
\begin{equation}\label{eq:v53:root-contribution}
 -2\rho(m)=-\sum_{\alpha\in\Delta_+}\alpha(m)
\end{equation}
in \eqref{eq:v45:shifted-vacuum-weight}, we obtain \eqref{a:eq:min}.

Equation \eqref{eq:v52:asymptotic-weight} follows directly from \eqref{a:eq:min}. Moreover, by the triangle inequality,
\begin{equation}\label{eq:v53:uniform-bound}
 |h(m)-\delta_\infty(m)|
 \leq\frac12\sum_{\lambda\in\mathrm{wt}(M)}
 \dim M_\lambda\,|\lambda(\mu)|.
\end{equation}
If \eqref{eq:v52:finite-grading-condition} holds, compactness of the unit sphere intersected with the dominant cone gives $\delta_\infty(m)\geq c\|m\|$ for some $c>0$. Thus
\begin{equation}\label{eq:v53:minimum-growth}
 h(m)\longrightarrow+\infty
 \qquad\text{as}\qquad
 \|m\|\longrightarrow\infty.
\end{equation}
Hence the conformal weights are bounded below and only finitely many magnetic sectors contribute to each conformal weight. By Corollary~\ref{a:cor:graded-character}, each of these contributions is finite-dimensional.

Conversely, since $\delta_\infty$ is linear with rational coefficients on each of finitely many rational polyhedral cones, failure of \eqref{eq:v52:finite-grading-condition} implies that there is a nonzero rational direction with nonpositive $\delta_\infty$. Rescaling, we obtain a nonzero dominant cocharacter $m$ with
\begin{equation}\label{eq:v53:nonpositive-slope}
 \delta_\infty(m)\leq0.
\end{equation}
If $\delta_\infty(m)<0$, then $h(Nm)$ tends to minus infinity. If $\delta_\infty(m)=0$, then \eqref{a:eq:min} shows that $h(Nm)$ is constant for sufficiently large $N$, because each absolute value is then affine in $N$. In the latter case, infinitely many magnetic sectors contribute to the same conformal weight, since each minimum in Corollary~\ref{a:cor:graded-character} is attained.
\end{proof}

\begin{remark}[Good, ugly and bad theories]\label{rem:good}
For a representation of cotangent type \(M=R\oplus R^*\), the function \(\delta_\infty(m)\) on the dominant chamber coincides with the UV \(R\)-charge of a bare monopole operator~\cite{CHZ},
\begin{equation}\label{eq:reduction:d37}
 \Delta(m)\coloneqq
 \frac12\sum_{w\in\mathrm{wt}(R)}\dim R_w\,|w(m)|
 -\sum_{\alpha\in\Delta_+}|\alpha(m)|.
\end{equation}

Following~\cite{GW}, a theory is good if \(\Delta(m)\geq 1\) for every allowed nonzero magnetic charge, ugly if the minimum is \(\tfrac12\), and bad if \(\Delta(m)\leq 0\) for some nonzero charge. By Proposition~\ref{a:prop:growth}, when nonzero magnetic charges are allowed, the conformal weights are bounded below and the weight spaces are finite-dimensional precisely for good and ugly theories. If \(\Delta(m)=0\) for a nonzero dominant charge, infinitely many magnetic sectors contribute to the same conformal weight, whereas a negative \(\Delta(m)\) makes the conformal weights unbounded below. This criterion does not construct an infrared free factor.
\end{remark}

\section{Perturbative B-twisted boundary vertex superalgebra}\label{sec:add}
In this section, we construct a vertex superalgebra on the direct sum of the perturbative magnetic modules with the prescribed parity shifts. The vertex product sends the sectors of charges \(m\) and \(n\) to the sector of charge \(m+n\). This product descends to BRST cohomology and defines the perturbative B-twisted boundary vertex superalgebra \(V_B^{\mathrm{pert}}(G,M)\).

\subsection{Construction of the perturbative B-twisted boundary vertex superalgebra}\label{a:sec:prod}
Before taking BRST cohomology, we use the lattice vertex-operator construction \cite{Li}. We allow the integral form $k$ to be degenerate.

\begin{proposition}[Additive vertex product on the magnetic modules]\label{a:prop:lattice}\label{prop:flow}
For each $m\in\Lambda$, let $\mathcal V_m$ be the perturbative magnetic module of Definition~\ref{def:spectral-flow}. The direct sum
\begin{equation}\label{eq:review4:affine-sum}
 \mathcal V^{\mathrm{add}}
 \coloneqq\bigoplus_{m\in\Lambda}\Pi^{\epsilon(m)}\mathcal V_m
\end{equation}
admits a vertex superalgebra structure whose vertex product restricts to
\begin{equation}\label{eq:additive-product-charge}
 \bigl(\Pi^{\epsilon(m)}\mathcal V_m\bigr)\otimes
 \bigl(\Pi^{\epsilon(n)}\mathcal V_n\bigr)
 \xrightarrow{\;\mathsf{Y}^{\mathrm{add}}\;}
 \bigl(\Pi^{\epsilon(m+n)}\mathcal V_{m+n}\bigr)((z))
 \qquad (m,n\in\Lambda).
\end{equation}
In particular, setting $m=0$ and using $\Pi^{\epsilon(0)}\mathcal V_0=V^B(\s)$ gives
\begin{equation}\label{eq:additive-product-neutral}
 V^B(\s)\otimes\bigl(\Pi^{\epsilon(n)}\mathcal V_n\bigr)
 \xrightarrow{\;\mathsf{Y}^{\mathrm{add}}\;}
 \bigl(\Pi^{\epsilon(n)}\mathcal V_n\bigr)((z)).
\end{equation}
This restriction agrees with the module action of Definition~\ref{def:spectral-flow}, given on the affine current modes by \eqref{a:eq:flow}.
\end{proposition}
\begin{proof}
We construct the state-field correspondence on $\mathcal V^{\mathrm{add}}$ by applying the reconstruction theorem for vertex superalgebras \cite{Primc}. We first define the fields corresponding to neutral states and spectral-flow vacuum states, and then verify the conditions of the reconstruction theorem.

By Definition~\ref{def:spectral-flow}, $\mathcal V_m$ has the same underlying vector space as $V^B(\s)$, with the affine action pulled back along $\sigma_m$. The parity shift $\Pi^{\epsilon(m)}$ changes the grading of this vector space. We denote the identity map on the underlying vector space by
\begin{equation}\label{eq:magnetic-sector-state-map}
 V^B(\s)\longrightarrow\Pi^{\epsilon(m)}\mathcal V_m,
 \qquad v\longmapsto[v]_m.
\end{equation}
For formal series, we apply this map to each coefficient. In particular, $[\vac_{\rm aff}]_m$ is the image of the affine vacuum under this map. For $v$ of definite parity, the parity operator on this sector acts by
\begin{equation}\label{eq:magnetic-sector-parity-operator}
 (-1)^F[v]_m=(-1)^{|v|+\epsilon(m)}[v]_m,
\end{equation}
where $|v|$ is the parity of $v$ as in Appendix~\ref{app:va}.

\proofstep{1. Construction of generating fields}
We define the action $\mathsf{Y}_n(u,z)$ of a neutral state $u\in V^B(\s)$ on the sector of charge $n$, and the field $\Gamma_m(z)$ associated with the spectral-flow vacuum state $[\vac_{\rm aff}]_m$.

Let $\mathsf{Y}_{\rm aff}$ be the state-field correspondence of $V^B(\s)$ from Definition~\ref{def:aff}.
The integrality of $k$ on $\Lambda$ was established in Section~\ref{a:sec:monopole}. For a weight vector $X\in\s$ of weight $\lambda$,
\begin{equation}\label{eq:v54:cartan-mode-weight}
 [J_m[0],X[-r]]=\lambda(m)X[-r].
\end{equation}
Since $\lambda(m)\in\Z$, the PBW basis of $V^B(\s)$ consists of eigenvectors of $J_m[0]$ with integral eigenvalues.

Choose an ordered basis $(u_i)$ of $\Lambda$ and write
\begin{equation}\label{eq:v55:lattice-coordinates}
 m=\sum_i m_i u_i,\qquad n=\sum_i n_i u_i.
\end{equation}
We define
\begin{equation}\label{eq:v55:lattice-pairing}
 k_{ij}\coloneqq k(u_i,u_j),\qquad
 \epsilon_i\coloneqq k_{ii}\bmod2,
\end{equation}
and
\begin{equation}\label{eq:reduction:d23}
 E(m,n)\coloneqq (-1)^{\sum_{i>j}m_i n_j(\epsilon_i\epsilon_j+k_{ij})}.
\end{equation}
Since $k$ is integral and symmetric, $\epsilon(m+n)=\epsilon(m)+\epsilon(n)$ modulo two. The sign $E(m,n)$ is multiplicative in each argument and satisfies
\begin{equation}\label{eq:review4:bicharacter}
 \frac{E(m,n)}{E(n,m)}
 =(-1)^{\epsilon(m)\epsilon(n)+k(m,n)}.
\end{equation}
Indeed, the diagonal terms in $\epsilon(m)\epsilon(n)+k(m,n)$ vanish modulo two.

For each $m\in\Lambda$, we use the operators
\begin{equation}\label{eq:cartan-exponential-maps}
\begin{aligned}
 E_m^-(z)&\colon V^B(\s)\longrightarrow V^B(\s)[[z]],\\
 E_m^+(z)&\colon V^B(\s)\longrightarrow V^B(\s)[z^{-1}].
\end{aligned}
\end{equation}
Their definitions and the resulting expression for $\Delta_m(z)$ are
\begin{equation}\label{eq:reduction:d24}
\begin{aligned}
 E_m^-(z)&\coloneqq \exp\left(\sum_{j\geq1}\frac{J_m[-j]}{j}z^j\right),\\
 E_m^+(z)&\coloneqq \exp\left(-\sum_{j\geq1}\frac{J_m[j]}{j}z^{-j}\right),\\
 \Delta_m(z)&= z^{J_m[0]}E_m^+(-z),
\end{aligned}
\end{equation}
where $\Delta_m(z)$ is the operator defined in \eqref{eq:v23:reduction:016}.

\begin{samepage}
For each $n\in\Lambda$, we define the action
\begin{equation}\label{eq:neutral-action-map}
 \mathsf{Y}_n\colon V^B(\s)\otimes\Pi^{\epsilon(n)}\mathcal V_n
 \longrightarrow
 \bigl(\Pi^{\epsilon(n)}\mathcal V_n\bigr)((z))
\end{equation}
by
\begin{equation}\label{a:eq:neutral}
 \mathsf{Y}_n(u,z)[v]_n\coloneqq [\mathsf{Y}_{\rm aff}(\Delta_n(z)u,z)v]_n.
\end{equation}
\end{samepage}
For $m,n\in\Lambda$, we define the map
\begin{equation}\label{eq:charged-vacuum-field-map}
 \Gamma_m(z)\colon\Pi^{\epsilon(n)}\mathcal V_n
 \longrightarrow
 \bigl(\Pi^{\epsilon(m+n)}\mathcal V_{m+n}\bigr)((z))
\end{equation}
by
\begin{equation}\label{a:eq:Gamma}
\begin{aligned}
 \Gamma_m(z)[v]_n\coloneqq{}&
 E(m,n)(-1)^{\epsilon(m)|v|}z^{k(m,n)}\\
 &\times[E_m^-(z)\Delta_m(-z)v]_{m+n}.
\end{aligned}
\end{equation}
The neutral currents in $\mathsf{Y}_n$ act according to the spectral-flow formula \eqref{a:eq:flow}.

\proofstep{2. Lower truncation}
Before spectral flow,
\begin{equation}\label{eq:v54:positive-mode-weight}
 [L_0^{\rm aff},x[i]]=-ix[i],
 \qquad x\in\h.
\end{equation}
Since $L_0^{\rm aff}$ has nonnegative eigenvalues, for a state $v$ of conformal weight $d$,
\begin{equation}\label{eq:v54:positive-mode-vanishing}
 x_1[i_1]\cdots x_r[i_r]v=0
 \qquad\text{if}\qquad i_a>0,\quad \sum_{a=1}^r i_a>d.
\end{equation}
Consequently, $E_m^+(z)v$ and $\Delta_m(z)v$ are Laurent polynomials. Since $E_m^-(z)$ contains only nonnegative powers of $z$ and $\mathsf{Y}_{\rm aff}$ is lower truncated, both $\mathsf{Y}_n(u,z)$ and $\Gamma_m(z)$ are lower truncated.

\proofstep{3. Locality}
We first derive two identities used in the proof of locality:
\begin{align}
 \Delta_m(x)\mathsf{Y}_{\rm aff}(u,y)
 &=\mathsf{Y}_{\rm aff}(\iota_{x,y}\Delta_m(x+y)u,y)\Delta_m(x),
 \label{eq:reduction:delta-conjugation}\\
 E_m^-(z)^{-1}\mathsf{Y}_{\rm aff}(u,y)E_m^-(z)
 &=\mathsf{Y}_{\rm aff}(\iota_{y,z}\Delta_m(y-z)\Delta_{-m}(y)u,y).
 \label{eq:reduction:minus-conjugation}
\end{align}
Here $\iota_{x,y}$ denotes expansion in nonnegative powers of $y/x$.

Both identities follow from the current commutator
\begin{equation}\label{eq:review4:mode-commutator}
 [J_m[i],\mathsf{Y}_{\rm aff}(u,y)]
 =
 \sum_{j\ge0}\binom ij y^{i-j}\mathsf{Y}_{\rm aff}(J_m[j]u,y).
\end{equation}
For the first identity, multiply this commutator by $\log x$ for $i=0$ and by $-(-x)^{-i}/i$ for $i>0$, and sum over $i$. The coefficient of the mode $J_m[j]$ acting on $u$ is
\begin{equation}\label{eq:review4:log-derivative}
 \frac{1}{j!}\partial_y^j\log(x+y).
\end{equation}
For the second identity, sum over $i=-s<0$ with coefficient $-z^s/s$. The corresponding coefficient is
\begin{equation}\label{eq:v55:log-derivative-minus}
 \frac{1}{j!}\partial_y^j\log(1-z/y).
\end{equation}
Exponentiating these relations gives \eqref{eq:reduction:delta-conjugation} and \eqref{eq:reduction:minus-conjugation}, since the nonnegative Cartan modes commute. The logarithms are expanded formally, and the eigenvalues of $J_m[0]$ are integral.

\proofstep{Locality of two neutral fields}
For states $u,v\in V^B(\s)$ of definite parity, we apply the Jacobi identity for $\mathsf{Y}_{\rm aff}$ to $\Delta_n(x_1)u$ and $\Delta_n(x_2)v$. Using \eqref{eq:reduction:delta-conjugation} at $x_1=x_2+x_0$, we obtain
\begin{equation}\label{eq:review4:neutral-iterate}
\begin{aligned}
 &\mathsf{Y}_{\rm aff}\bigl(\iota_{x_2,x_0}\Delta_n(x_2+x_0)u,x_0\bigr)\Delta_n(x_2)v\\
 &\qquad=\Delta_n(x_2)\mathsf{Y}_{\rm aff}(u,x_0)v.
\end{aligned}
\end{equation}
By \eqref{a:eq:neutral} and \eqref{eq:review4:neutral-iterate}, the Jacobi identity for $\mathsf{Y}_{\rm aff}$ reduces to the module Jacobi identity for $\mathsf{Y}_n$.

Choose $N\geq 0$ such that
\begin{equation}\label{eq:neutral-locality-truncation}
 x_0^N \mathsf{Y}_{\rm aff}(u,x_0)v\in V^B(\s)[[x_0]].
\end{equation}
Multiply the module Jacobi identity by $x_0^N$ and take the residue in $x_0$. The right-hand side has zero residue because both the delta function on that side and the multiplied iterate contain only nonnegative powers of $x_0$. On the left, the residues give
\begin{equation}\label{eq:neutral-fields-locality}
 (x_1-x_2)^N
 \left(
 \mathsf{Y}_n(u,x_1)\mathsf{Y}_n(v,x_2)
 -(-1)^{|u||v|}\mathsf{Y}_n(v,x_2)\mathsf{Y}_n(u,x_1)
 \right)=0.
\end{equation}
Thus the neutral fields are mutually local. The same $N$ works in every magnetic sector because it is determined by $\mathsf{Y}_{\rm aff}(u,x_0)v$.

\proofstep{Locality of a neutral field and a spectral-flow vacuum field}
Consider the two products
\begin{equation}\label{eq:review4:mixed-orders}
 \mathsf{Y}_{m+n}(u,y)\Gamma_m(z)[v]_n,\qquad
 (-1)^{\epsilon(m)|u|}\Gamma_m(z)\mathsf{Y}_n(u,y)[v]_n.
\end{equation}
After extracting the common scalar factor
\begin{equation}\label{eq:v55:mixed-scalar}
 E(m,n)(-1)^{\epsilon(m)|v|}z^{k(m,n)},
\end{equation}
the two identities above express these products as the two expansions of
\begin{equation}\label{eq:reduction:d27}
 E_m^-(z)\mathsf{Y}_{\rm aff}(\Delta_n(y)\Delta_m(y-z)u,y)\Delta_m(-z)v
\end{equation}
in the realization before spectral flow.
The pole order at $y=z$ is bounded by the negative powers of $y-z$ in $\Delta_m(y-z)u$. This bound is independent of $n$ and $v$, proving locality.

\proofstep{Locality of two spectral-flow vacuum fields}
The central term in the Cartan current commutator gives
\begin{equation}\label{eq:review4:flow-contraction}
 E_m^+(z)E_p^-(w)
 =(1-w/z)^{k(m,p)}E_p^-(w)E_m^+(z).
\end{equation}
The change of the magnetic charge in the definition of $\Gamma_m(z)$ supplies the additional factor $z^{k(m,p)}$. Thus the two orders of the product give the factors
\begin{equation}\label{eq:v55:flow-order-powers}
 (z-w)^{k(m,p)},\qquad (w-z)^{k(m,p)}.
\end{equation}
Using \eqref{eq:review4:bicharacter} with $n=p$, and the fact that the exponentials preserve charge and parity, we obtain
\begin{equation}\label{eq:v55:flow-locality}
\begin{aligned}
 (z-w)^N\Gamma_m(z)\Gamma_p(w)
 ={}&(-1)^{\epsilon(m)\epsilon(p)}
 (z-w)^N\Gamma_p(w)\Gamma_m(z),
\end{aligned}
\end{equation}
where $N=\max(0,-k(m,p))$, independently of the sector on which the fields act. Thus all the generating fields are mutually local.

\proofstep{4. Vacuum and creation properties}
The vacuum of $\mathcal V^{\mathrm{add}}$ is $[\vac_{\rm aff}]_0$. Since
\begin{equation}\label{eq:v55:delta-vacuum}
 \Delta_n(z)\vac_{\rm aff}=\vac_{\rm aff},
\end{equation}
we have
\begin{equation}\label{eq:v55:vacuum-identity}
 \mathsf{Y}_n(\vac_{\rm aff},z)=\mathrm{id}.
\end{equation}
The creation property for neutral states follows from that of the affine vertex superalgebra:
\begin{equation}\label{eq:v55:neutral-creation}
 \mathsf{Y}_0(u,z)[\vac_{\rm aff}]_0
 =[e^{zL_{-1}^{\rm aff}}u]_0.
\end{equation}
For the spectral-flow vacuum fields, we obtain
\begin{equation}\label{eq:v55:flow-creation}
\begin{aligned}
 \Gamma_m(z)[\vac_{\rm aff}]_0
 &=[E_m^-(z)\vac_{\rm aff}]_m\\
 &=[\vac_{\rm aff}]_m+O(z).
\end{aligned}
\end{equation}

\proofstep{5. Translation covariance}
By Lemma~\ref{lem:flow}, the translation operator on $\mathcal V_m$ is given by
\begin{equation}\label{eq:v54:translation}
 L_{-1}^{(m)}=L_{-1}^{\rm aff}+J_m[-1].
\end{equation}
The translation operator annihilates the vacuum.
Using the affine commutation relations, we obtain
\begin{equation}\label{eq:reduction:d28}
\begin{aligned}
 [L_{-1}^{\rm aff},\Delta_n(y)]&=-\partial_y\Delta_n(y),\\
 [J_n[-1],\mathsf{Y}_{\rm aff}(u,y)]
 &=\mathsf{Y}_{\rm aff}((\partial_y\Delta_n(y))\Delta_{-n}(y)u,y).
\end{aligned}
\end{equation}
These identities give the translation covariance of the neutral fields:
\begin{equation}\label{eq:v55:neutral-translation}
 [L_{-1}^{(n)},\mathsf{Y}_n(u,y)]=\partial_y\mathsf{Y}_n(u,y).
\end{equation}
For the spectral-flow vacuum fields, we use
\begin{align}
 [L_{-1}^{(n)},E_m^+(z)]&=\partial_zE_m^+(z)
 +E_m^+(z)\frac{J_m[0]+k(m,n)}{z},\label{eq:reduction:comm-plus}\\
 [L_{-1}^{(n)},E_m^-(z)]&=\partial_zE_m^-(z)-J_m[-1]E_m^-(z).\label{eq:reduction:comm-minus}
\end{align}
Since
\begin{equation}\label{eq:v55:translation-difference}
 L_{-1}^{(m+n)}-L_{-1}^{(n)}=J_m[-1]
\end{equation}
in the realization before spectral flow, substitution into the definition of $\Gamma_m(z)$ gives
\begin{equation}\label{eq:review4:flow-translation}
 L_{-1}^{(m+n)}\Gamma_m(z)-\Gamma_m(z)L_{-1}^{(n)}
 =\partial_z\Gamma_m(z).
\end{equation}
Thus $\Gamma_m(z)$ also satisfies translation covariance.

\proofstep{6. Reconstruction of the vertex superalgebra}
Since $\Delta_n(x)\Delta_{-n}(x)=1$, we have
\begin{equation}\label{eq:reduction:d30}
 \mathsf{Y}_n(\Delta_{-n}(x)u,x)[\vac_{\rm aff}]_n
 =[e^{xL_{-1}^{\rm aff}}u]_n .
\end{equation}
Taking the constant term shows that every state $[u]_n$ can be obtained from $[\vac_{\rm aff}]_n$ by the modes of neutral fields. Moreover, the spectral-flow vacuum states are obtained from the vacuum of $\mathcal V^{\mathrm{add}}$ by the fields $\Gamma_m(z)$.

Therefore, the modes of the generating fields span $\mathcal V^{\mathrm{add}}$ from its vacuum. Since these fields satisfy lower truncation, mutual locality, the creation property and translation covariance, the reconstruction theorem gives the vertex product
\begin{equation}\label{eq:v55:full-state-field}
 \mathsf{Y}^{\mathrm{add}}\colon \mathcal V^{\mathrm{add}}\otimes\mathcal V^{\mathrm{add}}\longrightarrow \mathcal V^{\mathrm{add}}((z)).
\end{equation}
The generating fields preserve additive magnetic charge, so the resulting vertex product also preserves it.
\end{proof}

Let $\mathsf{Y}_{bc}$ be the state-field correspondence of the ghost vertex superalgebra $\mathcal F_{bc}(\mathfrak u)$ in Definition~\ref{def:abs}. We define the vertex product $\mathsf{Y}^{\mathrm{tot}}$ on $\mathcal V^{\mathrm{add}}\otimes\mathcal F_{bc}(\mathfrak u)$ by
\begin{equation}\label{eq:total-tensor-product}
\begin{aligned}
 \mathsf{Y}^{\mathrm{tot}}(u\otimes a,z)(v\otimes b)
 \coloneqq{}&(-1)^{|a||v|}
 \bigl(\mathsf{Y}^{\mathrm{add}}(u,z)v\bigr)\otimes\bigl(\mathsf{Y}_{bc}(a,z)b\bigr),
\end{aligned}
\end{equation}
where $u,v\in\mathcal V^{\mathrm{add}}$ and $a,b\in\mathcal F_{bc}(\mathfrak u)$ all have definite parity. The sign comes from moving the ghost field $\mathsf{Y}_{bc}(a,z)$ past the state $v$ in the first factor. For arbitrary states, we decompose each tensor factor into its even and odd parts and sum the resulting terms. This is the standard tensor product of vertex superalgebras, so $\mathsf{Y}^{\mathrm{tot}}$ satisfies the vertex superalgebra axioms.

\begin{corollary}[Perturbative B-twisted boundary vertex superalgebra]\label{cor:BRST}
The vertex product $\mathsf{Y}^{\mathrm{tot}}$ descends to a vertex superalgebra structure on
\begin{equation}\label{eq:v28:additive-space}
 V_B^{\mathrm{pert}}(G,M)\coloneqq\bigoplus_{m\in\Lambda_+}\Pi^{\epsilon(m)}\HH_m.
\end{equation}
Its vacuum is the BRST class
\begin{equation}\label{eq:perturbative-vacuum}
 [\vac_0]=[\vac_{\rm aff}\otimes\vac_{\rm gh}]\in\HH_0,
\end{equation}
and its vertex product is
\begin{equation}\label{eq:perturbative-vertex-product}
 \mathsf{Y}^{\mathrm{pert}}([u],z)[v]\coloneqq[\mathsf{Y}^{\mathrm{tot}}(u,z)v]
\end{equation}
for BRST-closed representatives $u$ and $v$. In particular, the product restricts to
\begin{equation}\label{eq:perturbative-additive-channels}
 \bigl(\Pi^{\epsilon(m)}\HH_m\bigr)\otimes\bigl(\Pi^{\epsilon(n)}\HH_n\bigr)
 \xrightarrow{\;\mathsf{Y}^{\mathrm{pert}}\;}
 \bigl(\Pi^{\epsilon(m+n)}\HH_{m+n}\bigr)((z))
 \qquad(m,n\in\Lambda_+).
\end{equation}
\end{corollary}
\begin{proof}
We define the BRST differential $Q_{\mathrm B}$ on the direct sum of all magnetic sectors,
\begin{equation}\label{eq:total-brst-complex}
 \mathcal V^{\mathrm{add}}\otimes\mathcal F_{bc}(\mathfrak u)
 =\bigoplus_{m\in\Lambda}\Pi^{\epsilon(m)}C_m.
\end{equation}
Its action on each magnetic sector is defined by
\begin{equation}\label{eq:total-brst-differential}
 Q_{\mathrm B}\big|_{\Pi^{\epsilon(m)}C_m}
 =(-1)^{\epsilon(m)}Q_{\mathrm B}^{(m)}.
\end{equation}
The sign comes from the additional parity \(\epsilon(m)\) of the affine factor in the ghost sign in \eqref{eq:total-tensor-product}. It does not affect the BRST cohomology. By \eqref{a:eq:neutral}, $Q_{\mathrm B}$ is the zero mode of the BRST current. The Jacobi identity gives
\begin{equation}\label{eq:reduction:d32}
\begin{aligned}
 Q_{\mathrm B}\mathsf{Y}^{\mathrm{tot}}(u,z)v
 ={}&\mathsf{Y}^{\mathrm{tot}}(Q_{\mathrm B}u,z)v\\
 &+(-1)^{|u|}\mathsf{Y}^{\mathrm{tot}}(u,z)Q_{\mathrm B}v.
\end{aligned}
\end{equation}
Thus the product of two BRST-closed states is BRST-closed, and the product of a BRST-exact state with a BRST-closed state is BRST-exact. The translation operator commutes with $Q_{\mathrm B}$, and the tensor product vacuum $\vac_0$ is BRST-closed. Its class is nonzero by Theorem~\ref{a:thm:main}. Therefore, the induced vertex product on the BRST cohomology satisfies the axioms of a vertex superalgebra.

By Theorem~\ref{a:thm:main}, the cohomology in each dominant magnetic sector is concentrated in ghost degree $4\rho(m)$. Since
\begin{equation}\label{eq:v55:ghost-degree-additivity}
 4\rho(m+n)=4\rho(m)+4\rho(n),
\end{equation}
and the sum of two dominant magnetic charges is dominant, the induced vertex product preserves additive magnetic charge on \eqref{eq:v28:additive-space}.
\end{proof}

We omit $(G,M)$ when fixed. The grading by magnetic charge is analogous to that of the associated graded Coulomb branch algebra under the dominant coweight filtration \cite{BFN}, without asserting an isomorphism.

\begin{remark}[Abelian gauge theories]\label{rem:abelian-gauge-theories}
When \(G\) is a torus, the DS constraints are empty, so the BRST differential vanishes and
\begin{equation}\label{eq:abelian-sector-cohomology}
 \mathcal H_m=\mathcal V_m
\end{equation}
in every magnetic sector (Definition~\ref{def:magnetic-brst}). Lemma~\ref{lem:central} then forces the output charge of a nonzero OPE channel with input charges \(m\) and \(n\) to be \(m+n\). The charge-additive product therefore gives a vertex superalgebra on the torus sectors. For the abelian gauge theories considered in \cite{BCDN}, this reproduces the spectral-flow construction of the B-twisted boundary vertex superalgebra.
\end{remark}

\subsection{Leading OPE of shifted vacuum classes and monopole screening}\label{a:sec:monopole-ope}
For $m\in\Lambda_+$, consider the field $\mathsf{Y}^{\mathrm{pert}}([\vac_m],z)$ associated with the shifted vacuum class in the parity-shifted summand. This class need not have the lowest conformal weight in $\HH_m$ (Section~\ref{a:sec:examples}). We use the OPE conventions of Appendix~\ref{app:va}.

Let $a$ be a cocharacter whose image in $\g$ is central. By \eqref{a:eq:flow} and \eqref{eq:central-current-zero-mode-actions}, the OPE with this field is
\begin{equation}\label{eq:pert-central-current-ope}
 J_a(z)\mathsf{Y}^{\mathrm{pert}}([\vac_m],w)
 \sim \frac{k(m,a)}{z-w}\,\mathsf{Y}^{\mathrm{pert}}([\vac_m],w).
\end{equation}
The residue is the boundary counterpart of the electric charge induced on a bulk monopole by a Chern--Simons coupling.

We use intertwining operators in the sense of Definition~\ref{def:app:intertwining}.

\begin{theorem}[Leading OPE of shifted vacuum classes]\label{a:thm:prod}
For $m,n\in\Lambda_+$, the leading term of the OPE of the shifted vacuum classes in the perturbative vertex superalgebra is
\begin{equation}\label{eq:v28:filled-ope}
 \mathsf{Y}^{\mathrm{pert}}([\vac_m],z)[\vac_n]
 =c_{m,n}z^{\frac12\Tr_M(mn)}[\vac_{m+n}]+\cdots,
\end{equation}
where $c_{m,n}\in\{+1,-1\}$ and the omitted terms have strictly higher powers of $z$. The sign $c_{m,n}$ depends on the choice of $E(m,n)$ in \eqref{eq:reduction:d23} and the ordering of the ghost creation modes.
\end{theorem}

\begin{proof}
By Corollary~\ref{cor:BRST}, the vertex product on the BRST complexes descends to cohomology. We compute the leading term of the product of the shifted vacuum vectors before taking BRST cohomology.

\proofstep{1. Contribution from the affine vertex superalgebra}
By the definition of $\Gamma_m(z)$ in \eqref{a:eq:Gamma},
\begin{equation}\label{eq:v56:affine-leading}
\begin{aligned}
 \Gamma_m(z)[\vac_{\rm aff}]_n
 &=E(m,n)z^{k(m,n)}[E_m^-(z)\vac_{\rm aff}]_{m+n}\\
 &=E(m,n)z^{k(m,n)}\left([\vac_{\rm aff}]_{m+n}+O(z)\right).
\end{aligned}
\end{equation}
Thus the affine part contributes $k(m,n)$ to the leading exponent.

\proofstep{2. Contribution from the ghost vertex superalgebra}
For a fixed positive root $\alpha$, consider one of the two ghost species associated with the negative root $-\alpha$. We write
\begin{equation}\label{eq:v56:ghost-notation}
 p\coloneqq\alpha(m),\qquad q\coloneqq\alpha(n),\qquad
 \partial^{[i]}\coloneqq\frac{1}{i!}\partial^i.
\end{equation}
By Definition~\ref{def:filled-vector}, the ghost creation modes in the first and second shifted vacuum vectors are
\begin{equation}\label{eq:v56:ghost-creation-lists}
 c_{(-1)},\ldots,c_{(-p)}
 \qquad\text{and}\qquad
 c_{(-1)},\ldots,c_{(-q)},
\end{equation}
respectively. The field corresponding to the first ghost state is
\begin{equation}\label{eq:review4:ghost-word}
 :c(z)\partial^{[1]}c(z)\cdots\partial^{[p-1]}c(z):,
\end{equation}
with the empty product interpreted as the identity field. Since the OPE between $c$-ghosts is regular, there are no contractions, and we use the Taylor expansion
\begin{equation}\label{eq:review4:ghost-taylor}
 \partial^{[i]}c(z)=\sum_{s\ge i}\binom{s}{i}z^{s-i}\partial^{[s]}c(0).
\end{equation}
The modes with indices $s=0,\ldots,q-1$ are already occupied in the second ghost state. Fermionic antisymmetry requires the new indices to be distinct and greater than or equal to $q$.

The lowest power of $z$ is therefore obtained by choosing
\begin{equation}\label{eq:v56:ghost-minimum-indices}
 s=q,q+1,\ldots,q+p-1.
\end{equation}
The corresponding exponent is
\begin{equation}\label{eq:review4:ghost-power}
 \sum_{j=0}^{p-1}(q+j)-\sum_{i=0}^{p-1}i
 =pq=\alpha(m)\alpha(n).
\end{equation}
The coefficient of the resulting ordered product of ghost creation modes is, up to an overall sign,
\begin{equation}\label{eq:reduction:d33}
 \det\left(\binom{q+j}{i}\right)_{0\le i,j<p}=1.
\end{equation}
This follows from Pascal's identity by subtracting consecutive columns, starting with the last column, and expanding along the first row. The empty determinant is one.

Hence the leading term contains precisely the ghost creation modes of the shifted vacuum of charge $m+n$. Since there are two ghost species for each positive root, the total ghost contribution to the leading exponent is
\begin{equation}\label{eq:v56:total-ghost-exponent}
 2\sum_{\alpha>0}\alpha(m)\alpha(n).
\end{equation}
Combining the affine and ghost contributions, we obtain
\begin{equation}\label{a:eq:power}
\begin{aligned}
 k(m,n)+2\sum_{\alpha>0}\alpha(m)\alpha(n)
 &=k(m,n)+\kappa_\g(m,n)\\
 &=\frac12\Tr_M(mn).
\end{aligned}
\end{equation}
Here we used the definition of $k$ in Section~\ref{a:sec:input}. Thus the ghost contribution cancels the adjoint contribution to $k(m,n)$.

\proofstep{3. Nonvanishing in BRST cohomology}
Combining the results above, the product on the BRST complexes takes the form
\begin{equation}\label{eq:v56:chain-leading}
 \mathsf{Y}(\vac_m,z)\vac_n
 =c_{m,n}z^{\frac12\Tr_M(mn)}\vac_{m+n}+\cdots,
\end{equation}
where $c_{m,n}\in\{+1,-1\}$, including the signs from the chosen ghost ordering and parity reversals. Since $m+n\in\Lambda_+$, Theorem~\ref{a:thm:main} gives
\begin{equation}\label{eq:v56:leading-class}
 [\vac_{m+n}]\ne0.
\end{equation}
The leading coefficient therefore remains nonzero in BRST cohomology, and Corollary~\ref{cor:BRST} gives the claimed OPE.
\end{proof}

\begin{remark}[Scope of the nonvanishing argument]\label{a:scope}
The proof of Theorem~\ref{a:thm:prod} uses the leading product on the BRST complexes: its affine part is the vacuum term and its ghost part is the product of the two families of ghost creation modes. The BRST differential acts as a derivation, and the leading coefficient represents a nonzero cohomology class. For a quotient, one must check that the functional detecting the shifted vacuum class descends, or replace it with another such functional. After splitting off a free factor, one must check that the splitting is compatible with the products and that the products restrict to the multiplicity spaces. Invertibility of a field with central magnetic charge must also be checked on those spaces.
\end{remark}

We next check the conformal grading. The quadratic term in \eqref{eq:sec3-review:vacuum-energy} changes under addition by $k(m,n)$, while the linear term is additive. In \eqref{a:eq:Gamma}, the factor $z^{k(m,n)}$ accounts for the former change, and $(-z)^{J_m[0]}$ accounts for the shift of the Cartan zero mode in \eqref{eq:v23:reduction:013}. Each Cartan oscillator changes the degree by the corresponding power of $z$. Thus the coefficient of $z^j$ in $\Gamma_m(z)$ changes the improved affine conformal weight by
\begin{equation}\label{eq:review4:weight-change}
 \frac12 k(m,m)+k(m,\mu)+j.
\end{equation}
The ghost creation modes give the additional exponent computed in \eqref{eq:review4:ghost-power}. For neutral and ghost fields, the mode $u_{(r)}$ changes the conformal weight by $\wt(u)-r-1$. These observations give compatibility of the additive products with the conformal grading of Section~\ref{a:sec:examples}.

\begin{corollary}[Additive ideal]\label{a:cor:ideal}
The direct sum over the dominant charges is a vertex superalgebra. If the root system is nonempty, the sum of the sectors with $\alpha(m)>0$ for at least one positive root $\alpha$ is a nonzero proper ideal.
\end{corollary}
\begin{proof}
For dominant charges, all $\alpha(m)$ with $\alpha>0$ are nonnegative. Addition of a dominant charge therefore preserves the condition $\alpha(m)>0$ for at least one positive root. Since the product preserves additive magnetic charge and translation preserves each sector, the indicated sum is an ideal. It does not contain the vacuum of $\HH_0$, which survives by \eqref{a:eq:tau}. The cocharacter $2\rho^\vee$ in the coroot lattice has strictly positive simple-root evaluations, and its cohomology is nonzero by Theorem~\ref{a:thm:main}. Thus the ideal is nonzero and proper.
\end{proof}

We define the magnetic width by $w(m)\coloneqq 2\rho(m)=\sum_{\alpha>0}\alpha(m)$ and denote the ideal in Corollary~\ref{a:cor:ideal} by
\begin{equation}\label{eq:v28:additive-ideal}
 J^{\mathrm{pert}}\coloneqq\bigoplus_{\substack{m\in\Lambda_+\\w(m)>0}}\Pi^{\epsilon(m)}\HH_m.
\end{equation}
Since $w(m)=0$ for a dominant charge precisely when $m$ lies in the center, we have
\begin{equation}\label{eq:v28:additive-quotient}
 V_B^{\mathrm{pert}}/J^{\mathrm{pert}}\cong\bigoplus_{\substack{m\in\Lambda_+\\w(m)=0}}\Pi^{\epsilon(m)}\HH_m,
\end{equation}
with the vertex product inherited from $V_B^{\mathrm{pert}}$. For semisimple $G$, the quotient is $\HH_0$.

For a non-abelian gauge group, $V_B^{\mathrm{pert}}$ is therefore not simple. To obtain a simple B-twisted boundary VOSA on the same state space (Definition~\ref{def:b-twisted-boundary}), we must modify the products of charged states while keeping the neutral action fixed.

\begin{definition}[Monopole screening]\label{def:screening}
For the cocharacter lattice and dominant chamber of Section~\ref{sec:reduction}, write
\begin{equation}\label{eq:review4:coroot-cone}
 Q^\vee_+\coloneqq\sum_i\Z_{\ge0}\alpha_i^\vee,
 \qquad r\preceq m\quad\Longleftrightarrow\quad m-r\in Q^\vee_+ .
\end{equation}
In a local extension on the magnetic sector family of Definition~\ref{def:b-twisted-boundary}, an \emph{actual channel} is a nonzero component of the vertex product
\begin{equation}\label{eq:review4:actual-channel}
 \Pi^{\epsilon(m_1)}\mathcal H_{m_1}\otimes\Pi^{\epsilon(m_2)}\mathcal H_{m_2}\longrightarrow\bigl(\Pi^{\epsilon(m_3)}\mathcal H_{m_3}\bigr)((z))
\end{equation}
for dominant charges $m_1,m_2,m_3$. It is a \emph{monopole screening channel} if
\begin{equation}\label{eq:screening}
 m_1+m_2-m_3\in Q^\vee_+\setminus\{0\}.
\end{equation}
Equivalently, the output charge satisfies $m_3\prec m_1+m_2$. Thus every monopole screening channel is non-additive, with the additional requirement of a strict decrease in the dominance order.
\end{definition}

\begin{remark}\label{rem:screening}
The existence of a nonzero intertwining operator does not guarantee that the corresponding OPE channel is nonzero. Monopole screening channels can be regarded as a boundary analogue of monopole bubbling in the bulk; see \cite{DFPY,OY,ACR}.
\end{remark}

\begin{theorem}[Tensor product rule for magnetic intertwiners]\label{thm:magnetic-oper-support}
Let \(G^\vee\) be the Langlands dual group of \(G\), and let \(V_s\) denote its finite-dimensional irreducible representation of highest weight \(s\in\Lambda_+\).

For \(m,n,p\in\Lambda_+\), suppose that there exists a nonzero ordinary \(\HH_0\)-intertwining operator of either parity,
\begin{equation}\label{eq:magnetic-selection:intertwiner}
 I\colon
 \Pi^{\epsilon(m)}\HH_m\otimes\Pi^{\epsilon(n)}\HH_n
 \longrightarrow\bigl(\Pi^{\epsilon(p)}\HH_p\bigr)\{z\}.
\end{equation}
Then
\begin{equation}\label{eq:magnetic-selection:dominance}
\begin{gathered}
 \Hom_{G^\vee}(V_p,V_m\otimes V_n)\ne0,\\
 \text{and hence}\qquad m+n-p\in Q^\vee_+\quad(p\preceq m+n).
\end{gathered}
\end{equation}
Thus every non-additive OPE channel in a vertex superalgebra structure on \(\mathbb V_B(G,M)\) compatible with the \(\HH_0\)-action is a monopole screening channel.
\end{theorem}
We prove the theorem in Appendix~\ref{app:magnetic-oper-support}.
For fixed inputs, the finite-dimensional tensor product leaves only
finitely many candidates. This is a necessary condition: it neither guarantees the existence of an
intertwiner nor determines its multiplicity or the OPE coefficients.
By the dominance conclusion, every nonzero intertwiner satisfies
\begin{equation}\label{eq:v167:screening-charge-mod-coroot}
 m+n=p\pmod{Q^\vee}.
\end{equation}
This conserves magnetic charge in \(\Lambda/Q^\vee\), including the
torsion invisible to the central currents of Lemma~\ref{lem:central}.

\begin{corollary}[Dominance filtration]\label{cor:dominance-filtration}
For any local extension as in Definition~\ref{def:b-twisted-boundary}, set
\begin{equation}\label{eq:conjectures:filtration}
 F_{\preceq m}\coloneqq\bigoplus_{\substack{r\in\Lambda_+\\r\preceq m}}
 \Pi^{\epsilon(r)}\mathcal H_r .
\end{equation}
For \(m,n\in\Lambda_+\) and \(j\in\Z\) one has
\begin{equation}\label{eq:conjectures:filtration-product}
 (F_{\preceq m})_{(j)}F_{\preceq n}\subseteq F_{\preceq m+n}.
\end{equation}
\end{corollary}
\begin{proof}
Each sector projection of the product on two fixed sectors satisfies
Definition~\ref{def:app:intertwining}. Indeed, projection commutes with
the neutral modes, so the Jacobi identity with a neutral insertion and
the derivative identity descend, as does truncation. Here we use
\cite[Prop.~2.2.4]{LiLocal} for Definition~\ref{def:app:va}.
By Theorem~\ref{thm:magnetic-oper-support}, inputs of charges
\(r\preceq m\) and \(s\preceq n\) give only \(p\preceq r+s\preceq m+n\).
\end{proof}

\begin{proposition}[Simplicity forces a decrease of width]\label{prop:width}
Suppose the root system is nonempty. A simple local extension on the full family of dominant cohomologies of Theorem~\ref{a:thm:main}, with the prescribed parity shifts, must have an actual channel with $w(m_3)<w(m_1)+w(m_2)$. By Theorem~\ref{thm:magnetic-oper-support}, the extension therefore has a monopole screening channel.

For any screening channel, write $m_1+m_2-m_3=\sum_i c_i\alpha_i^\vee$ with $c_i\in\Z_{\ge0}$. The height of the difference is $\hts(m_1+m_2-m_3)\coloneqq\sum_i c_i$, and
\begin{equation}\label{eq:widthdrop}
 w(m_1)+w(m_2)-w(m_3)=2\,\hts(m_1+m_2-m_3).
\end{equation}
\end{proposition}
\begin{proof}
Suppose no actual channel decreases the width. Since dominant charges have nonnegative width, every nonzero output of a product with a positive-width input then has positive width. Translation preserves each sector, so the sum of the positive-width sectors is a parity-graded ideal. The vacuum lies in the zero sector, so the ideal is proper. It is nonzero because $2\rho^\vee\in Q^\vee\subset\Lambda$ is strictly dominant and its cohomology is nonzero by Theorem~\ref{a:thm:main}. This contradicts simplicity.

By Theorem~\ref{thm:magnetic-oper-support}, strict decrease in width rules out $m_3=m_1+m_2$, so the channel satisfies \eqref{eq:screening}. A simple reflection permutes the positive roots other than its own simple root. Hence $w(\alpha_i^\vee)=2$ for each $i$, and \eqref{eq:widthdrop} follows by linearity.
\end{proof}

The same ideal argument applies to an extension on the multiplicity spaces after removing a free factor, provided that it retains the vacuum in the zero sector, preserves the sectors under translation, and has a nonzero positive-width sector. For such multiplicity spaces, the tensor product rule and the dominance condition must be checked separately unless they are inherited from a compatible full extension. The following example shows that a decrease of width alone does not imply dominance.

\begin{example}\label{a:ex:width}
A decrease in magnetic width does not necessarily imply a decrease in the dominance order. For \(GL_3\), take
\begin{equation}\label{eq:v167:width-example-charges}
 m_1+m_2=(-4,1,3),\qquad m_3=(-2,-2,4).
\end{equation}
Both charges have coordinate sum zero, and
\begin{equation}\label{eq:v167:width-example-widths}
 w(m_1+m_2)=14,\qquad w(m_3)=12.
\end{equation}
However, in the chamber of increasing coordinates,
\begin{equation}\label{eq:v167:width-example-difference}
 m_1+m_2-m_3=2\alpha_1^\vee-\alpha_2^\vee\notin Q_+^\vee.
\end{equation}
Thus \(m_3\) is not dominated by \(m_1+m_2\), despite the decrease in width. Theorem~\ref{thm:magnetic-oper-support} excludes this candidate output charge for the full magnetic sector family.
\end{example}

\section{OPEs between magnetic sectors}\label{sec:threepoint}
\subsection{General strategy for constructing the vertex product}\label{sec:ope-strategy}
In concrete models, additional algebraic structures may simplify the required calculations or provide alternative methods for constructing the vertex product. In Sections~\ref{sec:threepoint} and~\ref{sec:fourpoint}, however, we develop a model-independent approach to determining OPE coefficients and establishing locality based on the general properties of vertex superalgebras and their modules.

The strategy is as follows.
\begin{enumerate}
 \item We first choose states in the BRST cohomology sectors,
 \begin{equation}\label{eq:v166:threepoint:01}
  \OO_i\in\Pi^{\epsilon(m_i)}\HH_{m_i},
  \qquad m_i\in\Lambda_+,
 \end{equation}
 as candidate generators. Their generating property will be checked in Step~5. Since the action of \(\HH_0\) is already known, for each \(m_i\ne0\), we consider candidate OPE channels
 \begin{equation}\label{eq:v166:threepoint:02}
  \Pi^{\epsilon(m_i)}\HH_{m_i}\times\Pi^{\epsilon(n)}\HH_n\longrightarrow\Pi^{\epsilon(p)}\HH_p
 \end{equation}
 for which \(V_p\) occurs in \(V_{m_i}\otimes V_n\), as required by
 Theorem~\ref{thm:magnetic-oper-support}. Here \(V_s\) is the irreducible representation of \(G^\vee\) of highest weight \(s\).
 For each \(n\in\Lambda_+\), this gives a finite list of candidates.
 The existence of the required intertwiners is checked in Step~2.

 \item For each of the above OPE channels, we next seek an even intertwining operator with integral Laurent powers,
 \begin{equation}\label{eq:v166:threepoint:03}
  I_{m_i,n}^{p}\colon
  \Pi^{\epsilon(m_i)}\HH_{m_i}\otimes\Pi^{\epsilon(n)}\HH_n
  \longrightarrow\bigl(\Pi^{\epsilon(p)}\HH_p\bigr)((z)).
 \end{equation}
 To determine the intertwining operators, we consider the three-point functions
 \begin{equation}\label{eq:v166:threepoint:04}
  \bigl\langle\OO_3^\vee(\infty)\,\OO_1(1)\,\OO_2(0)\bigr\rangle,
 \end{equation}
 where the inserted states range over the corresponding modules,
 \begin{equation}\label{eq:v166:threepoint:05}
  \OO_1\in\Pi^{\epsilon(m_i)}\HH_{m_i},\quad
  \OO_2\in\Pi^{\epsilon(n)}\HH_n,\quad
  \OO_3^\vee\in\bigl(\Pi^{\epsilon(p)}\HH_p\bigr)^\vee.
 \end{equation}
 Theorem~\ref{b:thm:ward} establishes a one-to-one correspondence between intertwining operators and three-point conformal blocks satisfying the Ward identities of \(\HH_0\), with the parity and integral-power conditions imposed as appropriate. Appendix~\ref{app:threepoint:survive} gives a sufficient test for nonzero blocks by reducing the quotient by Ward relations to a simpler space under suitable assumptions.

 For simplicity, we first describe the case in which the space of even intertwining operators with integral Laurent powers in each relevant channel has dimension at most one, as in the channels of the minimal monopole in \(SU(2)\) SQCD discussed in Section~\ref{sec:su2-local}. If this dimension is one, the intertwiner is uniquely determined up to normalization. For states of definite conformal weight, its matrix elements are given by \eqref{b:eq:phi}.
 Thus, constructing the intertwiner in a given channel requires determining a nonzero solution of the three-point Ward identities. Determining the independent three-point matrix elements from the infinitely many Ward identities can be difficult in general. In concrete models, however, additional algebraic structures may considerably simplify this calculation. Intertwiners obtained by other methods may be used instead.

 Having normalized the intertwining operator in each nonzero channel, we write the candidate vertex product as
 \begin{equation}\label{eq:v166:threepoint:07}
  \mathsf{Y}(\OO_i,z)\OO_2
  =\sum_p c_{m_i,n}^{p} I_{m_i,n}^{p}(\OO_i,z)\OO_2,
 \end{equation}
 where the sum runs over the allowed channels admitting nonzero intertwining operators. The sum is finite for each input sector by Theorem~\ref{thm:magnetic-oper-support}. The corresponding expression for \(SU(2)\) SQCD is given in \eqref{eq:su2:field}. If the dimension of the intertwiner space in a channel is greater than one, we replace the corresponding term by a linear combination of basis intertwiners. In either case, the coefficients are constrained by the consistency conditions on four-point functions in Step~3.

 \item As in the conformal bootstrap~\cite{BPZ}, we then impose the consistency conditions on the two radial OPE expansions of four-point functions to constrain the OPE coefficients \(c_{m_i,n}^{p}\) in the candidate vertex product, as described in Section~\ref{b:sec:norm}. The individual channel contributions are not necessarily rational functions of the cross-ratio, even when their sum is rational. When these contributions are algebraic functions, it is useful to pass to a finite cover on which they become single-valued.
 \item We establish mutual locality of the chosen charged fields, including self-locality. By Theorem~\ref{b:thm:local}, it suffices to show that the two radial OPE expansions give a common rational function with poles only at \(0,1,\infty\), and that the pole order at \(t=1\) is bounded uniformly over all external states and magnetic sectors. When applying Proposition~\ref{b:prop:cover}, we check the model-dependent branch correspondence, common ratios, and pole bounds for the sums over sheets meeting at each point of the cover in Section~\ref{b:sec:norm}. Alternatively, the two radial expansions and the uniform pole bound can be checked directly.
 \item Finally, we verify the vacuum and translation properties of the chosen fields in \eqref{eq:app:vacuum} and \eqref{eq:app:translation}, and check that their modes, together with those of fields in \(\HH_0\), generate the full state space from the vacuum. Theorem~\ref{b:thm:extension} then gives the reconstruction of the vertex superalgebra. Under the module assumptions of the same theorem, the simplicity of the resulting vertex superalgebra follows if every magnetic sector can be generated from the vacuum and, conversely, the vacuum can be generated from each magnetic sector through nonzero OPE channels. The grading conditions for a VOSA in \eqref{eq:framework:d01} must also be checked.
\end{enumerate}
In the companion paper~\cite{SQCD}, we use explicit reductions of the Ward relations for the relevant monopole channels in \(SU(2)\) SQCD, as summarized in Section~\ref{sec:applications}.

\subsection{Intertwining operators from Ward identities}\label{sec:threepoint-ward}
To construct the vertex product of \(V_B(G,M)\), we need to determine the OPE of states in different magnetic sectors. As in Step~1 of Section~\ref{sec:ope-strategy}, we fix the input magnetic charges \(m,n\) and a candidate output magnetic charge \(p\). For this channel, we seek a three-point conformal block in the sense of Definition~\ref{def:app:blocks}, with the following insertions.
\begin{equation}\label{eq:v23:threepoint:001}
 \langle \OO_3^\vee(\infty)\,\OO_1(1)\,\OO_2(0)\rangle,
 \qquad
 \OO_1\in\Pi^{\epsilon(m)}\HH_m,\quad
 \OO_2\in\Pi^{\epsilon(n)}\HH_n,\quad
 \OO_3^\vee\in\bigl(\Pi^{\epsilon(p)}\HH_p\bigr)^\vee.
\end{equation}
We first show how to recover the intertwining operator from such a block. In our application to the B-twisted boundary theory, we take
\begin{equation}\label{eq:threepoint:b-twisted-modules}
 \begin{aligned}
 W&=\HH_0,\\
 \mathcal U_1&=\Pi^{\epsilon(m)}\HH_m,\qquad
 \mathcal U_2=\Pi^{\epsilon(n)}\HH_n,\qquad
 \mathcal U_3=\Pi^{\epsilon(p)}\HH_p.
 \end{aligned}
\end{equation}
The following discussion applies more generally to any conformal vertex superalgebra \(W\) and three ordinary \(W\)-modules \(\mathcal U_1,\mathcal U_2,\mathcal U_3\) satisfying the assumptions stated below.

Let \(W\) be a conformal vertex superalgebra with weights in \(\frac12\Z\). We assume that \(W\) is generated as a vertex superalgebra by a set \(S\) of quasi-primary states of definite conformal weight and parity. Each \(u\in S\) satisfies \(L_1u=0\), and the conformal vector of \(W\) belongs to the vertex superalgebra generated by \(S\).

We also assume that \(\mathcal U_1,\mathcal U_2,\mathcal U_3\) are ordinary \(W\)-modules in the sense of Definition~\ref{def:app:module}. We consider logarithm-free intertwining operators and use the given \(\Z_2\)-grading of each module for parity.

We insert \(\OO_1\in \mathcal U_1\) at \(1\), \(\OO_2\in \mathcal U_2\) at \(0\), and \(\OO_3^\vee\in \mathcal U_3^\vee\) at \(\infty\). Here \(\mathcal U_3^\vee\) is the restricted dual of the output module \(\mathcal U_3\) (Definition~\ref{def:app:dual}), with the pairing \(\langle\OO_3^\vee,\OO'\rangle=\OO_3^\vee(\OO')\) for \(\OO'\in \mathcal U_3\).

Let \(u\in S\) be one of the chosen generators of \(W\), and let \(h\) be its conformal weight. Take \(\OO'\in\mathcal U_3\) and \(\OO_3^\vee\in\mathcal U_3^\vee\), with \(\OO_3^\vee\) of definite parity. In the local coordinate \(1/z\) at infinity, \eqref{eq:app:transpose} gives
\begin{equation}\label{eq:threepoint:infinity-mode}
 \bigl\langle u_{(n)}\OO_3^\vee,\OO'\bigr\rangle
 =
 (-1)^{|u||\OO_3^\vee|}e^{\pi\mathrm{i}h}
 \bigl\langle\OO_3^\vee,u_{(2h-2-n)}\OO'\bigr\rangle .
\end{equation}
The modes on the left act on \(\mathcal U_3^\vee\), and those on the right act on \(\mathcal U_3\).
We impose the Ward identities \eqref{eq:app:ward}--\eqref{eq:app:ward-expanded} for every choice of the three inserted states.

The three-point coinvariant space \(\Q_S\) is the quotient of \(\mathcal U_3^\vee\otimes \mathcal U_1\otimes \mathcal U_2\) by the span of the Ward relations for \(S\), as defined in \eqref{eq:app:coinvariants}. For each tested generator, such a relation is the sum of its three local residue actions with the super signs in \eqref{eq:app:total-residue}. The coordinates and residue conventions are given in Appendix~\ref{app:blocks}. For a three-point conformal block \(\langle-\rangle\) as in Definition~\ref{def:app:blocks}, we write
\begin{equation}\label{eq:threepoint:block-notation}
 \Phi(\OO_3^\vee,\OO_1,\OO_2)
 \coloneqq
 \bigl\langle\OO_3^\vee(\infty)\,\OO_1(1)\,\OO_2(0)\bigr\rangle .
\end{equation}

Ward identities constrain three-point functions in the conformal bootstrap \cite{BPZ}. In~\cite{Liu2}, it was shown that three-point conformal blocks are in one-to-one correspondence with intertwining operators for vertex operator algebras of CFT type (with nonnegative conformal weights and a weight-zero subspace spanned by the vacuum). In this result, the Ward identities are imposed for all states of the vertex operator algebra. See also \cite{Liu} and the twisted version in \cite{GLZ}.

Here, we show that it suffices to impose the Ward identities for the generators \(u\in S\). With \(\Q_S\) defined by these relations, Theorem~\ref{b:thm:ward} gives the isomorphism
\begin{equation}\label{eq:threepoint:ward-isomorphism}
 \Q_S^\vee\cong\mathcal I_W\binom{\mathcal U_3}{\mathcal U_1\,\mathcal U_2}.
\end{equation}
The theorem also applies to conformal vertex superalgebras outside CFT type that satisfy the assumptions above.

\begin{theorem}[Intertwining operators from Ward identities]\label{b:thm:ward}
For \(q\in\{0,1\}\), the ordinary intertwining operators of parity \(q\) and type \(\binom{\mathcal U_3}{\mathcal U_1\,\mathcal U_2}\) are canonically in one-to-one correspondence with the parity-\(q\) part of \(\Q_S^\vee\).

An intertwining operator \(I\) determines the three-point block
\begin{equation}\label{eq:app:block-evaluation}
 \Phi(\OO_3^\vee,\OO_1,\OO_2)
 =
 (-1)^{q|\OO_3^\vee|}
 \OO_3^\vee\bigl(I(\OO_1,1)\OO_2\bigr)
\end{equation}
for states of definite parity. Conversely, for states of definite conformal weight and parity, \(\Phi\) determines the matrix coefficients of \(I\) by
\begin{equation}\label{b:eq:phi}
 \OO_3^\vee\bigl(I(\OO_1,z)\OO_2\bigr)
 =
 (-1)^{q|\OO_3^\vee|}
 z^{\wtc{\OO_3^\vee}-\wtc{\OO_1}-\wtc{\OO_2}}
 \Phi(\OO_3^\vee,\OO_1,\OO_2).
\end{equation}
For \(q=1\), one can equivalently view \(I\) as an even intertwining operator with target \(\Pi\mathcal U_3\).

The intertwining operator \(I\) contains only integral powers of \(z\) if and only if, for states of definite conformal weight and parity,
\begin{equation}\label{eq:threepoint:integral-vanishing}
 \Phi(\OO_3^\vee,\OO_1,\OO_2)=0
\end{equation}
whenever
\begin{equation}\label{eq:threepoint:nonintegral-weight}
 \wtc{\OO_3^\vee}-\wtc{\OO_1}-\wtc{\OO_2}\notin\Z.
\end{equation}
\end{theorem}

The proof of Theorem~\ref{b:thm:ward} is given in Appendix~\ref{app:threepoint:proof}. The essential step is to use Li's construction of vertex superalgebras from mutually local fields~\cite{LiLocal} to extend the Jacobi identity from the generators of \(W\) to all states of \(W\). Appendix~\ref{app:threepoint:survive} gives a sufficient condition for the existence of nonzero three-point conformal blocks.

\section{Construction of B-twisted boundary VOAs}\label{sec:fourpoint}
We use conformal sewing in chiral CFT (see, e.g., Moore and Seiberg~\cite{MooreSeiberg}) to construct four-point conformal blocks from three-point conformal blocks. In the conformal bootstrap, crossing symmetry relates different OPE expansions of a four-point function~\cite{BPZ}. In a non-chiral CFT, single-valuedness constrains the pairing of holomorphic and antiholomorphic conformal blocks. In the chiral setting considered here, the full four-point correlation function must be a rational function. We compare the two radial orderings of the chiral four-point function
\begin{equation}\label{eq:v23:sewing_criteria:001}
 \langle \OO_4^\vee(\infty)\,\OO_3(1)\,\OO_1(t)\,\OO_2(0)\rangle
\end{equation}
to obtain a sufficient condition for mutual locality of the generating fields.

The notation \(|t|<1\) and \(|t|>1\) refers to the formal expansions at \(t=0\) and \(t=\infty\), respectively. For \(|t|<1\) we first take the OPE at \(t,0\). For \(|t|>1\) we first take the OPE at \(1,0\). We use the same three-point coefficients whenever the same OPE appears. If both orders give expansions of a single rational function, an upper bound on the pole order at \(t=1\) gives locality. For a fixed pair of fields, the bound must hold for all external bras and kets. We also give a sufficient condition for mutual locality using a finite cover of the \(t\)-sphere. In Section~\ref{b:sec:extension}, we give sufficient conditions for constructing a vertex superalgebra on \(\mathbb V_B(G,M)\) from mutually local generating fields.

Related mathematical results on conformal blocks, intertwining operators and vertex algebra extensions have been established in different settings. For \(C_1\)-cofinite modules, products and iterates of intertwining operators give matrix elements that satisfy differential equations with regular singularities~\cite{HuangDE}. For factorization and sewing of conformal blocks, see \cite{DGT} in the rational, \(C_2\)-cofinite setting and \cite{Gui} for formal sewing and its convergence. For vertex algebra extensions in braided tensor categories, see \cite{HKL} and \cite{CKM}. In what follows, we work directly with ordinary modules without assuming cofiniteness, rationality or the existence of a vertex tensor category structure.

\subsection{Four-point functions and mutual locality}\label{b:sec:sew}
Let \(W\) be as in Section~\ref{sec:threepoint-ward}, and let \(\mathcal U_1,\ldots,\mathcal U_4\) be ordinary \(W\)-modules. We insert \(\OO_1\in\mathcal U_1\), \(\OO_2\in\mathcal U_2\), and \(\OO_3\in\mathcal U_3\) at \(t,0,1\), respectively, as in \eqref{eq:v23:sewing_criteria:001}. We denote the states corresponding to these field insertions by \(|\OO_i\rangle\). At infinity we insert \(\OO_4^\vee\) from the restricted dual \(\mathcal U_4^\vee\) (Definition~\ref{def:app:dual}) and write \(\langle\OO_4^\vee|\) for the corresponding bra.

For \(|t|<1\), we first apply an even intertwining operator \(I\) to \(\OO_1(t)\) and \(\OO_2(0)\), and then apply another even intertwining operator \(J\) with \(\OO_3(1)\). The resulting contribution to the four-point function is given formally by
\begin{equation}\label{eq:four-point-intertwiner-product}
 \langle\OO_4^\vee|J(\OO_3,1)I(\OO_1,t)|\OO_2\rangle.
\end{equation}
Let \(\mathcal M_P\) be the intermediate ordinary \(W\)-module, so that \(I\) is of type \(\binom{\mathcal M_P}{\mathcal U_1\,\mathcal U_2}\) and \(J\) is of type \(\binom{\mathcal U_4}{\mathcal U_3\,\mathcal M_P}\). For each conformal weight \(h\), we choose a basis \(\{|P,h,\alpha\rangle\}\) of its weight-\(h\) subspace, where \(P\) labels the intermediate module and \(\alpha\) labels the basis states at fixed conformal weight \(h\). We denote the corresponding dual basis by \(\{\langle P,h,\alpha^\vee|\}\). Inserting a complete set of intermediate states, we express the contribution to the four-point function as a sum of products of three-point matrix elements.
\begin{equation}\label{b:eq:sew}
 F_{J,I}(t)\coloneqq
 \sum_{h,\alpha}
  \langle\OO_4^\vee|J(\OO_3,1)|P,h,\alpha\rangle\,
  \langle P,h,\alpha^\vee|I(\OO_1,t)|\OO_2\rangle .
\end{equation}

For \(|t|>1\), we first take the OPE of \(\OO_3(1)\) with \(\OO_2(0)\), and then apply the field at \(t\) to the intermediate state. When comparing the two orders, we include the sign for exchanging \(\OO_1\) and \(\OO_3\).

\begin{definition}[Fusion path]\label{def:fusion-path}
For a fixed radial ordering, a fusion path is a choice of an intermediate ordinary \(W\)-module \(\mathcal M_P\) and two even intertwining operators \(I,J\) as described above. We denote this fusion path by \(p=(P,I,J)\).
\end{definition}

\begin{lemma}[Formal sewing of chiral conformal blocks]\label{b:lem:sew}
In either radial ordering, each fusion path gives a finite sum of Laurent series multiplied by powers of the local coordinate. The resulting series satisfy the four-point Ward identities for \(W\). For an even quasi-primary state \(u\in W\) of integral conformal weight, the Ward identity takes the same contour form as \eqref{eq:app:ward-contour}. For any rational test function \(g(x)\) with coefficients in \(\C(t)\) and poles only at \(x=0,t,1,\infty\), we have
\begin{equation}\label{eq:four-point-ward-contour}
 \sum_{c\in\{0,t,1,\infty\}}\Res_{x=c}
 \Bigl[g(x)\bigl\langle
 \OO_4^\vee(\infty)\,u(x)\,\OO_3(1)\,\OO_1(t)\,\OO_2(0)
 \bigr\rangle\,dx\Bigr]=0.
\end{equation}
Each residue is taken in the local expansion at the indicated point, with the conventions of Appendix~\ref{app:fourpoint:sew}.
\end{lemma}

Sewing the two three-point conformal blocks in \eqref{b:eq:sew} gives the four-point Ward identities by cancellation of the intermediate residues. For the formal sewing argument, see \cite[Theorem~10.4]{Gui}; the superalgebra version used here is given in Appendix~\ref{app:fourpoint:sew}.

Let \(V=\bigoplus_\lambda\mathcal M_\lambda\) be an algebraic direct sum of ordinary \(W\)-modules, with \(\mathcal M_0=W\). We choose states \(\OO_i\in\mathcal M_{\nu_i}\) of definite conformal weight and parity. As in \eqref{eq:v166:threepoint:07}, we define the corresponding fields by
\begin{equation}\label{eq:v198:chosen-field}
 \OO_i(z)v\coloneqq\sum_\mu I^\mu_{\nu_i,\lambda}(\OO_i,z)v,\qquad v\in\mathcal M_\lambda,
\end{equation}
where \(I^\mu_{\nu_i,\lambda}\) is the chosen even intertwining operator in each channel. In this section, we absorb the OPE coefficients into the intertwining operators. We require each field to have integer powers of \(z\) and the sum to have finite support for each \(\lambda\). Note that mutual locality of these fields has not yet been established. Once locality and the remaining conditions in Section~\ref{b:sec:extension} are satisfied, the fields \eqref{eq:v198:chosen-field} uniquely determine the state-field correspondence \(\mathsf Y\) on \(V\), with
\begin{equation}\label{eq:v273:charged-field-sector-sum}
 \mathsf Y(\OO_i,z)v=\sum_\mu I^\mu_{\nu_i,\lambda}(\OO_i,z)v,
 \qquad v\in\mathcal M_\lambda.
\end{equation}
This completes the construction of the vertex superalgebra on \(V\) (Theorem~\ref{b:thm:extension}).

Fix \(\OO_i(z)\) and \(\OO_j(z)\). For any \(\lambda,\mu\), take \(v\in\mathcal M_\lambda\) and \(f\in\mathcal M_\mu^\vee\), both of definite conformal weight and parity. Summing over the intermediate channels in each radial ordering gives
\begin{equation}\label{eq:sewing-criteria:d16}
\begin{aligned}
 A_0(t)&\coloneqq\bigl[\langle f|\OO_j(1)\OO_i(t)|v\rangle\bigr]_0,\\
 A_\infty(t)&\coloneqq
 (-1)^{|\OO_i||\OO_j|}\bigl[\langle f|\OO_i(t)\OO_j(1)|v\rangle\bigr]_\infty .
\end{aligned}
\end{equation}
The brackets with subscripts \(0\) and \(\infty\) denote the formal expansions obtained by sewing at \(t=0\) and \(t=\infty\), respectively.

To prove locality for this pair of fields, it suffices to find a single \(K_{ij}\in\Z_{\ge0}\) such that
\begin{equation}\label{b:eq:radial}
 (1-t)^{K_{ij}}A_0(t)=(1-t)^{K_{ij}}A_\infty(t)
\end{equation}
for all \(\lambda,\mu\) and every choice of \(v\) and \(f\) as above.

\begin{theorem}[Mutual locality from two expansions]\label{b:thm:local}
For each ordered pair \((i,j)\), including \(i=j\), fix \(K_{ij}\in\Z_{\ge0}\). Suppose that, for all \(\lambda,\mu\) and every choice of \(v\) and \(f\) as above, the two series in \eqref{eq:sewing-criteria:d16} are expansions at \(t=0\) and \(t=\infty\) of a single rational function \(G_{f,v}(t)\). Suppose that its poles lie in \(\{0,1,\infty\}\) and that \(K_{ij}\) is a uniform bound on the pole order at \(t=1\) for all these choices. Then
\begin{equation}\label{b:eq:locality}
 (z-w)^{K_{ij}}[\OO_j(z),\OO_i(w)\}=0
 \qquad\text{on }V,
\end{equation}
where \([\,\cdot,\cdot\,\}\) denotes the supercommutator defined in \eqref{eq:app:supercommutator}.
\end{theorem}

\begin{proof}
Multiplying \(G_{f,v}(t)\) by \((1-t)^{K_{ij}}\) removes the pole at \(t=1\). The result is a Laurent polynomial, so its expansions at \(0\) and \(\infty\) agree, giving \eqref{b:eq:radial}.

To restore the insertion points \(z\) and \(w\), we set \(t=w/z\). By conformal grading, the matrix elements transform as
\begin{equation}\label{eq:v200:scaling}
\begin{aligned}
 &\langle f|\OO_j(z)\OO_i(w)|v\rangle\\
 &\qquad=z^{\wt f-\wt v-\wt\OO_i-\wt\OO_j}A_0(w/z).
\end{aligned}
\end{equation}
The same scaling factor appears in the reverse radial ordering, with the exchange sign included in \(A_\infty(w/z)\). If the exponent of \(z\) is nonintegral, both matrix elements vanish by the integral-power hypothesis. For each source module, only finitely many intermediate modules contribute to either radial ordering. Since the conformal weights in these modules are bounded below, the powers of \(t\) in \(A_0(t)\) are bounded below, while those in \(A_\infty(t)\) are bounded above. Since \(z(1-t)=z-w\), equation \eqref{b:eq:radial} gives
\begin{equation}\label{eq:v166:sewing-criteria:01}
 \bigl\langle f\bigr|
 (z-w)^{K_{ij}}[\OO_j(z),\OO_i(w)\}
 \bigl|v\bigr\rangle=0 .
\end{equation}
Equation \eqref{eq:v166:sewing-criteria:01} holds for every bra \(\langle f|\) and ket \(|v\rangle\) with the same exponent \(K_{ij}\). Thus all matrix elements of each coefficient of the formal series vanish. This gives the operator identity \eqref{b:eq:locality}.
\end{proof}

Conversely, locality gives \eqref{b:eq:radial}. The expansion at \(0\) bounds the powers of \(t\) from below, and the expansion at \(\infty\) bounds them from above. Their common series is therefore a Laurent polynomial. Dividing by \((1-t)^{K_{ij}}\) recovers a rational function with the required poles. If one radial sum is empty, injectivity of rational expansion forces the common function to be zero.

\subsection{Determination of OPE coefficients on a finite cover}\label{b:sec:norm}
In this subsection, we give a sufficient condition for mutual locality using a finite cover of the \(t\)-sphere. We use finite-cover calculations to determine the OPE coefficients in \(SU(2)\) SQCD, as discussed in Section~\ref{sec:applications}. The resulting rational functions and the uniform pole bounds established in~\cite{SQCD} give mutual locality by Theorem~\ref{b:thm:local}.

To apply Theorem~\ref{b:thm:local}, we have to construct a rational function \(G_{f,v}(t)\) whose expansions at \(t=0\) and \(t=\infty\) reproduce the two OPE sums in \eqref{eq:sewing-criteria:d16}:
\begin{equation}\label{eq:sewing-criteria:matching-expansions}
 A_0(t)=\bigl[G_{f,v}(t)\bigr]_0,\qquad
 A_\infty(t)=\bigl[G_{f,v}(t)\bigr]_\infty .
\end{equation}
The poles of \(G_{f,v}(t)\) must lie in \(\{0,1,\infty\}\). For a fixed pair of fields, the same bound \(K_{ij}\) on the pole order at \(t=1\) must hold for every bra \(\langle f|\) and ket \(|v\rangle\).

Although the full four-point function \eqref{eq:v23:sewing_criteria:001} must be rational, the individual contributions in \eqref{eq:four-point-intertwiner-product} may be algebraic rather than rational. In this case, it is useful to work on a finite cover of the \(t\)-sphere. Here we assume the existence of a suitable finite cover of \(\mathbb P^1\), whose branches at \(t=0,\infty\) correspond to the fusion paths in the two radial orderings. The existence of the cover and the branch correspondence must be checked in each model.

First, we use the four-point Ward identities to relate amplitudes with different external states and derive consistency conditions on the OPE coefficients in the two radial orderings. The required pole bounds must be established separately for each model. For example, in \(SU(2)\) SQCD (Section~\ref{sec:su2-sqcd}), the uniform bound at \(t=1\) is obtained by direct calculations with the Ward identities. Proposition~\ref{b:prop:cover} gives sufficient conditions under which the sum over the OPE channels is a rational function with the required expansions and pole bound.

\paragraph*{Normalization.}
Let \(\mathcal C\) be the smooth projective covering curve. For simplicity, we assume that the covering curve \(\mathcal C\) is connected.\footnote{All the covers in the examples we have studied are connected. The disconnected case can be treated similarly by applying the argument to each connected component. For instance, two decoupled copies of a theory with a nontrivial cover give rise to a cover with at least two connected components.} The covering map is
\begin{equation}\label{eq:cover-component}
 \pi\colon\mathcal C\longrightarrow\mathbb P^1.
\end{equation}
For a fusion path \(p=(P,I,J)\) (Definition~\ref{def:fusion-path}), we denote the four-point amplitude by \(\Phi_p(\OO)\). For the radial ordering \(|t|<1\), we have
\begin{equation}\label{eq:four-point-path-amplitude}
 \begin{aligned}
 \Phi_p(\OO)&=F_{J,I}(t)\\
 &=\sum_{h,\alpha}
 \langle\OO_4^\vee|J(\OO_3,1)|P,h,\alpha\rangle
 \,\langle P,h,\alpha^\vee|I(\OO_1,t)|\OO_2\rangle,
 \end{aligned}
\end{equation}
as in \eqref{b:eq:sew}, with the intermediate module label \(P\) fixed. Here,
\begin{equation}\label{eq:four-point-external-tensor}
 \OO=\OO_4^\vee\otimes\OO_3\otimes\OO_1\otimes\OO_2
 \in\mathcal U_4^\vee\otimes\mathcal U_3\otimes\mathcal U_1\otimes\mathcal U_2.
\end{equation}
The amplitude for \(|t|>1\) is defined similarly. We extend \(\Phi_p\) linearly to the tensor product.

We choose a fixed reference tensor
\begin{equation}\label{eq:four-point-reference-tensor}
 \OO_{\mathrm{ref}}\in\mathcal U_4^\vee\otimes\mathcal U_3\otimes\mathcal U_1\otimes\mathcal U_2
\end{equation}
such that \(\Phi_p(\OO_{\mathrm{ref}})\ne0\) for every fusion path under consideration.

We assume that the points above \(t=0\) and \(t=\infty\) are unramified and correspond bijectively to the fusion paths in the respective radial orderings, as required in Proposition~\ref{b:prop:cover}. We denote the local expansion at the point corresponding to a fusion path \(p\) by \(\iota_p\).
We further assume that, for each \(\OO\), there is a rational function \(R_{\OO}\in\C(\mathcal C)\) satisfying
\begin{equation}\label{eq:four-point-common-ratio}
 \frac{\Phi_p(\OO)}{\Phi_p(\OO_{\mathrm{ref}})}=\iota_p(R_{\OO})
\end{equation}
for every fusion path \(p\) on \(\mathcal C\). The existence of these common ratios and the identification of the branches are model-dependent inputs. They can be checked using the Ward identities and the action of intermediate zero modes, or by an explicit calculation of the sewn amplitudes.

We define the action of \(D\) on the external tensor by
\begin{equation}\label{eq:four-point-translation}
 D\OO\coloneqq\OO_4^\vee\otimes\OO_3\otimes(L_{-1}\OO_1)\otimes\OO_2
\end{equation}
and extend it linearly. In either radial ordering, the derivative property of the intertwiner at \(t\) gives
\begin{equation}\label{eq:v273:cover-derivative}
 \partial_t\Phi_p(\OO)=\Phi_p(D\OO),
\end{equation}
as in \eqref{eq:sewing-criteria:d02}. Applying \eqref{eq:four-point-common-ratio} to \(D\OO_{\mathrm{ref}}\), we obtain
\begin{equation}\label{eq:sewing-criteria:log-derivative}
 \frac{\partial_t\Phi_p(\OO_{\mathrm{ref}})}{\Phi_p(\OO_{\mathrm{ref}})}
 =\frac{\Phi_p(D\OO_{\mathrm{ref}})}{\Phi_p(\OO_{\mathrm{ref}})}
 =\iota_p(R_{D\OO_{\mathrm{ref}}}).
\end{equation}
Suppose that a nonzero rational function \(F\in\C(\mathcal C)\) satisfies
\begin{equation}\label{eq:four-point-reference-function}
 \frac{dF}{F}=R_{D\OO_{\mathrm{ref}}}\,dt.
\end{equation}
By \eqref{eq:sewing-criteria:log-derivative}, the reference amplitude \(\Phi_p(\OO_{\mathrm{ref}})\) and the local expansion \(\iota_p(F)\) have the same logarithmic derivative. Their ratio is therefore a nonzero constant \(c_p\). Substituting
\begin{equation}\label{eq:v273:cover-reference-amplitude}
 \Phi_p(\OO_{\mathrm{ref}})=c_p\iota_p(F)
\end{equation}
into \eqref{eq:four-point-common-ratio}, we obtain
\begin{equation}\label{eq:four-point-normalized-amplitude}
 \Phi_p(\OO)=c_p\,\iota_p(FR_{\OO}).
\end{equation}
When \(\mathcal C\) is a rational curve, Proposition~\ref{b:prop:scalar} gives a criterion for the existence of \(F\) in terms of the poles and residues of the logarithmic differential.

Although \(FR_{\OO}\) is common to all fusion paths on \(\mathcal C\), the normalization constant \(c_p\) may depend on the fusion path. To express the four-point amplitudes as local expansions of a single rational function \(cFR_{\OO}\) on \(\mathcal C\), we normalize the intertwiners so that
\begin{equation}\label{eq:v273:cover-common-constant}
 c_p=c
\end{equation}
for all fusion paths in both radial orderings.

Since an intertwiner may appear in more than one fusion path, the constants \(c_p\) cannot be adjusted independently. The required rescalings must satisfy the equations \eqref{eq:sewing-criteria:d14} in all comparisons simultaneously while preserving the vacuum normalizations.

\paragraph*{Descent to the \(t\)-sphere.}
To construct the rational function \(G_{f,v}(t)\) satisfying \eqref{eq:sewing-criteria:matching-expansions}, we sum the contributions from all sheets of the finite cover.

For a generic value of \(t\), let \(\widetilde t\in\pi^{-1}(t)\) denote a point of \(\mathcal C\) lying over \(t\).
After matching the normalizations, we define
\begin{equation}\label{eq:sewing-criteria:global-trace}
 G_{f,v}(t)
 \coloneqq c\sum_{\widetilde t\in\pi^{-1}(t)}
 F(\widetilde t)R_{\OO}(\widetilde t).
\end{equation}
Here the sum runs over all points lying over \(t\) on \(\mathcal C\), and \(R_{\OO}\) is defined in \eqref{eq:four-point-common-ratio}. The resulting function is a single-valued algebraic function of \(t\), since permutations of the points in each fiber leave the sum invariant. It is therefore rational in \(t\).

At a point over \(t=t_0\) with \(t_0\) finite, write
\begin{equation}\label{eq:v273:cover-ramification-coordinate}
 t-t_0=s^e,
\end{equation}
where \(e\in\Z_{\geq1}\) is the ramification index. The contribution to \eqref{eq:sewing-criteria:global-trace} from the sheets meeting at this point is the sum of the expansions at
\begin{equation}\label{eq:v273:cover-sheet-coordinates}
 s,\ \zeta s,\ \ldots,\ \zeta^{e-1}s,
\end{equation}
with \(\zeta\) a primitive \(e\)-th root of unity. Since
\begin{equation}\label{eq:v273:cover-root-sum}
 \sum_{k=0}^{e-1}(\zeta^ks)^j
 =
 \begin{cases}
 e(t-t_0)^{j/e}, & e\mid j,\\
 0, & e\nmid j,
 \end{cases}
\end{equation}
a term \(s^j\) cancels unless \(e\) divides \(j\). The same calculation at infinity uses \(1/t\) in place of \(t-t_0\).

Suppose that the function \(cFR_{\OO}\) has a Laurent expansion around a point over \(t=t_0\),
\begin{equation}\label{eq:v273:cover-local-laurent}
 cFR_{\OO}=\sum_{j\geq-eK_{ij}-(e-1)} A_js^j.
\end{equation}
Summing over the \(e\) sheets meeting at this point gives
\begin{equation}\label{eq:v273:cover-local-sum}
 e\sum_{\ell\geq-K_{ij}}A_{e\ell}(t-t_0)^\ell.
\end{equation}
Thus, the sum over these \(e\) sheets has a pole of order at most \(K_{ij}\) at \(t=t_0\). In particular, away from \(t=0,1,\infty\), the sum is regular if \(cFR_{\OO}\) has a pole of order at most \(e-1\) at the corresponding point of \(\mathcal C\).

These estimates can be used to verify conditions (2) and (3) of Proposition~\ref{b:prop:cover}. Alternatively, one can check the sums over the sheets directly. For fixed fields \(\OO_i\) and \(\OO_j\), the bound \(K_{ij}\) on the pole order at \(t=1\) must be independent of \(f,v\) and their sectors.

\begin{proposition}[A sufficient condition for mutual locality]\label{b:prop:cover}
Fix \(\OO_i(z),\OO_j(z)\) and \(K_{ij}\) as in Theorem~\ref{b:thm:local}. For each pair of source and target sectors \(\mathcal M_\lambda\) and \(\mathcal M_\mu\), take \(|v\rangle\in\mathcal M_\lambda\) and \(\langle f|\in\mathcal M_\mu^\vee\) as in that theorem. Assume that the sets of fusion paths for the two radial orderings are either both empty or both nonempty. If both are empty, take \(G_{f,v}=0\). Otherwise, assume the following.
\begin{enumerate}
 \item The cover \(\mathcal C\) is connected and unramified at each point over \(t=0,\infty\). The points over \(t=0\) and \(t=\infty\) correspond bijectively to the fusion paths in the respective radial orderings. At the point corresponding to a fusion path \(p\), the expansion of \(cFR_{\OO}\) agrees with the sewn amplitude, including the exchange sign. The same constant \(c\) is used for all fusion paths in both radial orderings and for all input tensors. The intertwiner normalizations must be chosen simultaneously for all comparisons while preserving the vacuum normalizations.
 \item At each point over \(t\notin\{0,1,\infty\}\), the sum over the sheets meeting at that point is regular for every external bra and ket.
 \item At each point over \(t=1\), the sum over the sheets meeting at that point has pole order at most \(K_{ij}\) for every external bra and ket.
\end{enumerate}
Then, by Theorem~\ref{b:thm:local}, the fields \(\OO_i(z)\) and \(\OO_j(w)\) are mutually local:
\begin{equation}\label{eq:cover-locality}
 (z-w)^{K_{ij}}[\OO_i(z),\OO_j(w)\}=0.
\end{equation}
\end{proposition}

\begin{proof}
By condition (1), the expansions of \eqref{eq:sewing-criteria:global-trace} at \(t=0\) and \(t=\infty\) give \(A_0(t)\) and \(A_\infty(t)\), respectively, as required in \eqref{eq:sewing-criteria:matching-expansions}. Condition (2) ensures that \(G_{f,v}(t)\) has no poles away from \(0,1,\infty\), while condition (3) gives a uniform bound \(K_{ij}\) on the pole order at \(t=1\). The claim follows from Theorem~\ref{b:thm:local}.
\end{proof}

\subsection{Reconstruction and simplicity}\label{b:sec:extension}
We now give sufficient conditions for constructing a vertex superalgebra from the neutral algebra and the mutually local charged fields. We impose the vacuum creation property
\begin{equation}\label{eq:sewing-criteria:vacuum-creation}
 \OO_i(z)\one=e^{zL_{-1}}\OO_i.
\end{equation}

\begin{theorem}[Reconstruction and simplicity]\label{b:thm:extension}
Let \(V=\bigoplus_\lambda\mathcal M_\lambda\), with \(\mathcal M_0=W\), and let \(\OO_i(z)\) be the fields constructed from intertwining operators in Section~\ref{b:sec:sew}. Assume that the states \(\OO_i\) are linearly independent modulo \(W\), i.e.,
\begin{equation}\label{eq:v273:reconstruction-independence}
 \sum_i c_i\OO_i\in W\quad\Longrightarrow\quad c_i=0\quad\text{for all }i.
\end{equation}
Then the following statements hold.
\begin{enumerate}
 \item[(a)] \emph{Reconstruction.} Assume \eqref{eq:sewing-criteria:vacuum-creation}, translation covariance and mutual locality,
 \begin{equation}\label{eq:v273:reconstruction-locality}
 (z-w)^{K_{ij}}[\OO_j(z),\OO_i(w)\}=0,
 \end{equation}
 including \(i=j\). If the modes of the neutral and charged fields generate \(V\) from the vacuum, there exists a unique vertex superalgebra structure on \(V\) with the given vacuum, neutral action and state-field correspondence \(\mathsf{Y}(\OO_i,z)=\OO_i(z)\).

 \item[(b)] \emph{Generation.} Suppose that the following conditions hold:
 \begin{itemize}
  \item Each \(\mathcal M_\lambda\) is a simple graded \(W\)-module.
  \item Either the neutral modes can separate the components of any vector in \(V\) into their respective sectors, or the \(\mathcal M_\lambda\) are pairwise nonisomorphic as graded \(W\)-modules.
  \item Every sector can be reached from \(0\) along the arrows defined below:
  \begin{equation}\label{eq:v273:generation-path}
   0\longrightarrow\lambda_1\longrightarrow\cdots\longrightarrow\lambda.
  \end{equation}
 \end{itemize}
 Then the modes of the neutral and charged fields generate \(V\) from the vacuum.

 Here we write \(\lambda\to\mu\) if a field \(\OO_i(z)\) has a nonzero component from \(\mathcal M_\lambda\) to \(\mathcal M_\mu\), i.e.,
 \begin{equation}\label{eq:v273:generation-arrow}
 I^\mu_{\nu_i,\lambda}(\OO_i,z)\ne0
 \end{equation}
 for some \(i\).

 \item[(c)] \emph{Simplicity.} Under the assumptions of (b), if every sector can also reach \(0\) along the arrows, the reconstructed vertex superalgebra is graded simple.

 On the other hand, if a nonempty proper subset \(S\) of the sector labels satisfies
 \begin{equation}\label{eq:v273:closed-sector-set}
 \lambda\in S,\quad\lambda\to\mu\quad\Longrightarrow\quad\mu\in S,
 \end{equation}
 then
 \begin{equation}\label{eq:v273:closed-sector-sum}
 \bigoplus_{\lambda\in S}\mathcal M_\lambda
 \end{equation}
 is a proper graded ideal of \(V\).

 \item[(d)] \emph{Simple VOSA.} The reconstructed vertex superalgebra has the conformal vector of \(W\), with the same central charge and translation operator \(L_{-1}\).

 Suppose that \(V\) is graded simple as in (c) and satisfies the following additional conditions:
 \begin{itemize}
  \item The conformal weights are nonnegative half-integers.
  \item Each conformal weight space \(V_h\) is finite-dimensional.
  \item \(V_0=\C\one\).
 \end{itemize}
 Then \(V\) is a simple VOSA.
\end{enumerate}
\end{theorem}

\begin{proof}
Before proving (a)--(d), we verify lower truncation, translation covariance and locality with the neutral fields.

The lower truncation of each intertwining operator and the finite target support in \eqref{eq:v198:chosen-field} imply
\begin{equation}\label{eq:v273:reconstruction-lower-truncation}
 \OO_i(z)v\in V((z)),\qquad v\in V.
\end{equation}
The Jacobi identity and the derivative identity for the intertwining operators give
\begin{equation}\label{eq:v273:reconstruction-translation}
 [L_{-1},\OO_i(z)]=\partial_z\OO_i(z).
\end{equation}
For each \(u\in W\), choose \(N\geq0\) such that \(u_{(n)}\OO_i=0\) for all \(n\geq N\). The Jacobi identity then gives
\begin{equation}\label{eq:v273:reconstruction-neutral-locality}
 (z-w)^N[u(z),\OO_i(w)\}=0.
\end{equation}
The integer \(N\) is independent of the source sector. Together with the assumptions in (a), these properties allow us to apply the reconstruction theorem for vertex superalgebras~\cite[Theorem~2.2]{Primc}. We thus obtain a unique state-field correspondence \(\mathsf Y\) on \(V\) satisfying
\begin{equation}\label{eq:v273:reconstruction-state-field}
 \mathsf Y(\OO_i,z)=\OO_i(z).
\end{equation}
This proves (a).

For (b), let \(V'\) be the subspace generated from the vacuum by the modes of the neutral and charged fields. It is a graded \(W\)-submodule of \(V\).

For any vector
\begin{equation}\label{eq:v273:generation-sector-components}
 v=\sum_\lambda v_\lambda\in V',\qquad v_\lambda\in\mathcal M_\lambda,
\end{equation}
if the neutral modes can separate the components of \(v\) as assumed in (b), then \(v_\lambda\in V'\) for each \(\lambda\). The same holds for pairwise nonisomorphic simple graded \(W\)-modules by semisimplicity on finite direct sums. By simplicity of each \(W\)-module,
\begin{equation}\label{eq:v273:generation-sector-inclusion}
 v_\lambda\ne0\quad\Longrightarrow\quad\mathcal M_\lambda\subseteq V'.
\end{equation}
It follows from the definition of the arrows that
\begin{equation}\label{eq:v273:generation-arrow-inclusion}
 \mathcal M_\lambda\subseteq V',\quad\lambda\to\mu
 \quad\Longrightarrow\quad\mathcal M_\mu\subseteq V'.
\end{equation}
Since \(\mathcal M_0=W\subseteq V'\), every sector reachable from \(0\) is contained in \(V'\). Hence \(V'=V\).

For (c), let \(J\) be a nonzero graded ideal of \(V\). The same argument as in (b) shows that \(J\) contains some sector \(\mathcal M_\lambda\) and that
\begin{equation}\label{eq:v273:simplicity-arrow-inclusion}
 \mathcal M_\lambda\subseteq J,\quad\lambda\to\mu
 \quad\Longrightarrow\quad\mathcal M_\mu\subseteq J.
\end{equation}
Since \(\lambda\) can reach \(0\), we obtain
\begin{equation}\label{eq:v273:simplicity-vacuum}
 \one\in\mathcal M_0\subseteq J.
\end{equation}
Hence \(J=V\).

Now consider a nonempty proper subset \(S\) satisfying the condition in (c), and put
\begin{equation}\label{eq:v273:simplicity-closed-ideal}
 J_S\coloneqq\bigoplus_{\lambda\in S}\mathcal M_\lambda.
\end{equation}
By assumption, all modes of the neutral and charged fields preserve \(J_S\). Since these fields generate \(V\), all modes of \(V\) preserve \(J_S\). Together with translation invariance and skew symmetry, this shows that \(J_S\) is a proper graded ideal.

For (d), the conformal vector of \(W\) gives a Virasoro action on \(V\) with the same central charge. The operator \(L_0\) acts diagonally, and \(L_{-1}\) is the translation operator of the reconstructed vertex superalgebra. The additional conditions in (d) then ensure that \(V\) is a VOSA in the sense of Definition~\ref{def:vosa}.

Let \(J\) be any proper ideal of \(V\). Since \(J\) is stable under \(L_0\), it is weight-graded. Moreover, \(V_0=\C\one\) implies
\begin{equation}\label{eq:v273:simplicity-weight-zero}
 J\cap V_0=0.
\end{equation}
Thus \(J+(-1)^FJ\) is a proper weight- and parity-graded ideal. By graded simplicity,
\begin{equation}\label{eq:v273:simplicity-parity-ideal}
 J+(-1)^FJ=0,
\end{equation}
and hence \(J=0\). This proves that \(V\) is a simple VOSA.
\end{proof}

\pagebreak[3]
\begin{remark}\label{rem:sector-separation}
We make four comments on the application and scope of Theorem~\ref{b:thm:extension}.

\begin{enumerate}
 \item[(1)] \textbf{Arrows and intertwining operators.} In Theorem~\ref{b:thm:extension} (b), we write \(\lambda\to\mu\) if
 \begin{equation}\label{eq:v273:arrow-nonzero-intertwiner}
 I^\mu_{\nu_i,\lambda}(\OO_i,z)\ne0
 \end{equation}
 for some \(i\). Suppose that \(\OO_i\) generates its \(W\)-module \(\mathcal M_{\nu_i}\). By \eqref{b:eq:ward} with \(j=0\),
 \begin{equation}\label{eq:v273:arrow-descendant-vanishing}
 I(\OO_i,z)=0\quad\Longrightarrow\quad I(u_{(k)}\OO_i,z)=0
 \end{equation}
 for all \(u\in W\) and \(k\in\Z\). Repeating this argument, we obtain
 \begin{equation}\label{eq:v273:arrow-intertwiner-vanishing}
 I(\OO_i,z)=0\quad\Longrightarrow\quad I=0.
 \end{equation}
 Thus, in this case, the arrows can be determined by checking whether the chosen intertwining operators are nonzero.

 \item[(2)] \textbf{Necessity of the second condition in (b).} Consider the commutative vertex algebra
 \begin{equation}\label{eq:v273:example-invariant-algebra}
 V=\C[u,u^{-1}]^{u\mapsto u^{-1}}
 \end{equation}
 with zero translation and basis
 \begin{equation}\label{eq:v273:example-invariant-basis}
 a_0=1,\qquad a_n=u^n+u^{-n}\quad(n>0).
 \end{equation}
 We take \(W=\C\one\) and \(\mathcal M_n=\C a_n\). Multiplication by \(a_1\) gives
 \begin{equation}\label{eq:v273:example-first-products}
 a_1a_0=a_1,\qquad a_1^2=a_2+2a_0,
 \end{equation}
 and
 \begin{equation}\label{eq:v273:example-recurrence}
 a_1a_n=a_{n+1}+a_{n-1},\qquad n>1.
 \end{equation}
 Thus the arrows connect all sectors in both directions:
 \begin{equation}\label{eq:v273:example-sector-graph}
 0\longleftrightarrow1\longleftrightarrow2\longleftrightarrow3\longleftrightarrow\cdots.
 \end{equation}
 However, the kernel of evaluation at \(u=1\) is a nonzero proper ideal, containing the state \(a_1-2a_0\). In this example, all sectors are isomorphic as \(W\)-modules, and the algebra is not grading-restricted. Thus the second condition in (b) cannot be omitted in general.

 \item[(3)] \textbf{Uniqueness.} The uniqueness in Theorem~\ref{b:thm:extension} is for the prescribed generating fields and vacuum, not for the state space and neutral action alone. For example, the two commutative vertex algebras with zero translation,
 \begin{equation}\label{eq:v273:example-two-algebras}
 \C[x]/(x^2),\qquad \C[x]/(x^2-1),
 \end{equation}
 have the same underlying vector space
 \begin{equation}\label{eq:v273:example-two-dimensional-space}
 V=\C\one\oplus\C x
 \end{equation}
 but different products,
 \begin{equation}\label{eq:v273:example-two-products}
 x^2=0,\qquad x^2=1,
 \end{equation}
 respectively. A vacuum-preserving linear isomorphism intertwining the generating fields also intertwines their iterates and hence is an isomorphism of vertex superalgebras.

 \item[(4)] \textbf{Converse.} Suppose that we are given a vertex superalgebra structure on \(V\) generated by the states \(\OO_i\) together with \(W\), with the prescribed neutral action, translation given by \(L_{-1}\) on each sector, and finite target support.

 For \(a\in\mathcal M_\nu\) and \(b\in\mathcal M_\lambda\), define
 \begin{equation}\label{eq:v273:converse-intertwiner}
 I^\mu_{\nu,\lambda}(a,z)b\coloneqq\pi_\mu\bigl(\mathsf Y(a,z)b\bigr),
 \end{equation}
 where \(\pi_\mu:V\to\mathcal M_\mu\) is the projection onto the sector \(\mathcal M_\mu\). These are even ordinary intertwining operators with integral powers of \(z\). Applying the reconstruction theorem to these intertwining operators evaluated on the generating states recovers the original vertex product.
\end{enumerate}
\end{remark}

We apply Theorem~\ref{b:thm:extension} to the magnetic sectors of Definition~\ref{def:b-twisted-boundary} in Section~\ref{sec:applications}.

\section{\texorpdfstring{Application to \(SU(2)\) SQCD}{Application to SU(2) SQCD}}\label{sec:applications}\label{sec:su2-sqcd}

In this section, we apply the construction developed in Sections~\ref{sec:reduction}--\ref{sec:fourpoint} to \(SU(2)\) SQCD. Theorem~\ref{thm:magnetic-oper-support} applies to the magnetic BRST cohomology modules before removing free factors. After removing these factors, we need to check that the same selection rule still holds. The detailed calculations and proofs of the results summarized in this section will be presented in the companion paper~\cite{SQCD}.

We write \(\Ff_r\) for the vertex superalgebra of \(r\) free fermions of conformal weight \(1/2\).

We apply the construction of Section~\ref{sec:fourpoint} to \(SU(2)\) SQCD with \(N_f\geq 3\) fundamental hypermultiplets. In the notation of Section~\ref{a:sec:input}, \(G=\mathrm{SL}_2(\C)\) and \(M=R\oplus R^*\), where \(R=(\C^2)^{\oplus N_f}\). Write a dominant cocharacter as \(m=n\alpha^\vee\), where \(\alpha^\vee\) is the simple coroot and \(n\in\Z_{\geq 0}\). Thus \(n=1\) corresponds to the minimal monopole charge. Here \(k(m,m)=2(N_f-4)n^2\), so the parity shift in Definition~\ref{def:b-twisted-boundary} is trivial.

\subsection{Construction of the boundary VOSA}\label{sec:su2-local}

Let \(\mathrm{Ff}_{2N_f}\) be the vertex superalgebra of \(2N_f\) free fermions in the neutral BRST cohomology. For each \(n\geq 0\) the BRST cohomology decomposes as
\begin{equation}\label{eq:su2:free-factor}
 \mathcal H_{n\alpha^\vee}\cong
 \mathrm{Ff}_{2N_f}\otimes \mathcal H_{n\alpha^\vee}^{\mathrm{red}}.
\end{equation}
Here \(\mathcal H_{n\alpha^\vee}^{\mathrm{red}}\) is the module for \(\mathcal H_0^{\mathrm{red}}\) obtained by splitting off the free fermion factor in the sector of magnetic charge \(n\alpha^\vee\). The neutral algebra \(\mathcal H_0^{\mathrm{red}}\) is strongly generated by
\begin{equation}\label{eq:su2:neutral-generators}
 T(z),\qquad S(z),\qquad G_i(z)\qquad (1\leq i\leq 2N_f).
\end{equation}
Here
\begin{equation}\label{eq:v169:su2:stress-tensor}
 T(z)\coloneqq T^{\rm tot}(z)-T_{\mathrm{Ff}}(z)
\end{equation}
is the stress tensor after removing the \(2N_f\) free fermions, where \(T_{\mathrm{Ff}}(z)\) is the stress tensor of their free fermion algebra. After imposing the DS constraints and omitting the ghost terms, we have
\begin{equation}\label{eq:v169:su2:scalar-field}
 S(z)=\frac12\Tr:\!\phi(z)^2\!:
 -\partial_z\Tr\bigl(\mu\phi(z)\bigr).
\end{equation}
The trace is taken in the fundamental representation. Both \(T(z)\) and \(S(z)\) are even fields of conformal weight \(2\). The \(G_i(z)\) are odd fields of conformal weight \(\tfrac32\) involving the hypermultiplet fermions \(\psi(z)\). We use the same symbols for these fields and their corresponding states.

Each magnetic sector, after decoupling the free fermions, is spanned by states obtained by acting with the modes of the neutral algebra \(\mathcal H_0^{\mathrm{red}}\) on a lowest-weight state \(v_n\). The lowest-weight space is one-dimensional, and
\begin{equation}\label{eq:v170:su2:lowest-weight}
 \operatorname{wt}(v_n)=hn,\qquad h\coloneqq N_f-2.
\end{equation}
We take \(v_0=\one\). The state \(v_n\) is obtained from the shifted vacuum \(\vac_{n\alpha^\vee}\) by acting with modes of the matter fermions. We define the minimal monopole field \(V_1(z)\) by the even state
\begin{equation}\label{eq:v170:su2:minimal-monopole}
 V_1\coloneqq v_1.
\end{equation}
It has conformal weight \(N_f-2\). As we will see in Section~\ref{sec:su2-associated}, the class of \(V_1\) in the reduced even \(C_2\)-algebra corresponds to the minimal monopole operator in the Coulomb branch chiral ring. In contrast, the shifted vacuum class \([\vac_{\alpha^\vee}]\) in \eqref{a:eq:main} has conformal weight \(2N_f-2\).

\topic{OPE channels and coefficients}
The calculation of the three-point Ward identities, together with Theorem~\ref{b:thm:ward}, gives one independent even intertwining operator in each of the channels
\begin{equation}\label{eq:v170:su2:intertwiner-channels}
 \mathcal H_{\alpha^\vee}^{\mathrm{red}}\times
 \mathcal H_{n\alpha^\vee}^{\mathrm{red}}
 \longrightarrow \mathcal H_{p\alpha^\vee}^{\mathrm{red}},
 \qquad p=n+1,n,n-1,\quad n>0,
\end{equation}
and no odd intertwining operators. There are no other channels. For \(n=0\), only the channel \(p=1\) occurs.

We denote the intertwining operator in each channel by \(I_{1,n}^{p}\) and choose the normalizations
\begin{equation}\label{eq:v170:su2:upward-normalization}
 I_{1,n}^{n+1}(V_1,z)v_n=v_{n+1}+O(z),
\end{equation}
\begin{equation}\label{eq:v170:su2:downward-normalization}
 I_{1,n}^{n-1}(V_1,z)v_n
 =(-1)^hz^{-2h}\bigl(v_{n-1}+O(z)\bigr).
\end{equation}
In the diagonal channel \(p=n\), the matrix element between the lowest-weight states vanishes. To fix the normalization, we introduce the descendant
\begin{equation}\label{eq:su2:volume-descendant}
 U_n\coloneqq (G_1)_{(0)}\cdots (G_{2N_f})_{(0)}v_n .
\end{equation}
Let \(v_n^\vee\) be the lowest-weight state of the restricted dual normalized by \(v_n^\vee(v_n)=1\). We impose
\begin{equation}\label{eq:su2:diagonal-normalization}
 \bigl\langle v_n^\vee,I_{1,n}^{n}(V_1,1)U_n\bigr\rangle=1.
\end{equation}
Since \(U_n\) has conformal weight \(hn+N_f\), the first nonzero diagonal contribution to \(I_{1,n}^{n}(V_1,z)v_n\) is proportional to \(z^2 U_n\).

With these normalizations, the field of the minimal monopole takes the form
\begin{equation}\label{eq:su2:field}
 \begin{aligned}
 \mathsf{Y}(V_1,z)\big|_{\mathcal H_{n\alpha^\vee}^{\mathrm{red}}}
 ={}&\underbrace{I_{1,n}^{n+1}(V_1,z)}_{\text{additive channel}}\\
 &+\underbrace{b_n I_{1,n}^{n}(V_1,z)+d_n I_{1,n}^{n-1}(V_1,z)}_{\text{monopole screening channels}},
 \qquad n>0.
 \end{aligned}
\end{equation}
On the neutral sector, the only output channel has magnetic charge \(1\), and the vacuum property reads
\begin{equation}\label{eq:v170:su2:vacuum}
 \mathsf{Y}(V_1,z)\one=e^{zL_{-1}}V_1.
\end{equation}

To determine the OPE coefficients \(b_n\) and \(d_n\), we consider the four-point matrix elements
\begin{equation}\label{eq:su2:four-point-bottom}
 \bigl\langle \OO_4^\vee,\mathsf Y(V_1,1)\mathsf Y(V_1,t)\OO_2\bigr\rangle,
\end{equation}
where the states at \(0\) and \(\infty\) belong to magnetic sectors of charges \(n\) and \(s\), respectively, with the latter taken in the restricted dual.

The four-point Ward identities give rational functions on finite covers of the \(t\)-sphere of degrees at most three. The sheets near \(t=0\) and \(t=\infty\) correspond to the intermediate magnetic sectors in the two radial orderings. We determine \(b_n\) and \(d_n\) by matching the two expansions as described in Section~\ref{b:sec:norm}.

For a nonzero vacuum contribution \(d_1\ne0\), the matching equations determine the OPE coefficients up to an overall scale. Setting this scale to one, we obtain
\begin{equation}\label{eq:su2:coefficients}
 b_n=n(n+1)^{2h+1},
 \qquad
 d_n=(-1)^h\frac{n^{2h+2}(2n+1)^{h-1}}{(2n-1)^{h+1}}.
\end{equation}
These coefficients satisfy the matching equations for all branches in both radial orderings.

\topic{Locality and reconstruction}
Using the OPE coefficients in \eqref{eq:su2:coefficients}, we evaluate the sum \eqref{eq:sewing-criteria:global-trace} over the sheets of the finite cover. Its expansions at \(t=0\) and \(t=\infty\) reproduce the two formal sewings. The sum has no poles away from \(0,1,\infty\). Moreover, the pole order at \(t=1\) is at most \(2h\) for arbitrary states at \(0\) and \(\infty\), independently of their magnetic charges.

By Theorem~\ref{b:thm:local} and Proposition~\ref{b:prop:cover}, we obtain
\begin{equation}\label{eq:su2:locality}
 (z-w)^{2h}[\mathsf{Y}(V_1,z),\mathsf{Y}(V_1,w)]=0
\end{equation}
on the full direct sum of the reduced magnetic sectors. The exponent \(2h\) is sharp because \(\mathsf{Y}(V_1,z)v_1\) has a nonzero vacuum term of order \(z^{-2h}\). The Jacobi and derivative identities give locality with the neutral fields and translation covariance, respectively.

From the normalization in \eqref{eq:v170:su2:upward-normalization}, we have
\begin{equation}\label{eq:su2:generation}
 (V_1)_{(-1)}v_n-v_{n+1}\in\bigoplus_{j=0}^{n}
 \mathcal H_{j\alpha^\vee}^{\mathrm{red}}.
\end{equation}
Thus, starting from the vacuum and acting with the modes of \(V_1\) and the neutral generators, we generate all magnetic sectors.

Each reduced magnetic sector is a simple module for the neutral algebra. The zero mode \(S_{(1)}\) has generalized eigenvalue \(n(n+1)\) on \(\mathcal H_{n\alpha^\vee}^{\mathrm{red}}\). Thus polynomials in \(S_{(1)}\) separate the magnetic sectors. Moreover, since \(d_n\ne0\) for all \(n>0\), every magnetic sector is connected to the vacuum sector by successive actions of the modes of \(V_1\).

Theorem~\ref{b:thm:extension} therefore gives a simple vertex superalgebra \(V_B^{\mathrm{red}}(\mathrm{SL}_2(\C),M)\) with state space
\begin{equation}\label{eq:v170:su2:reduced-state-space}
 \bigoplus_{n\geq0}\mathcal H_{n\alpha^\vee}^{\mathrm{red}}.
\end{equation}
Its conformal weights are nonnegative half-integers, and its weight-zero space consists only of the vacuum line. Each weight space is finite-dimensional since \(hn\) tends to infinity.

The modes of the following fields generate \(V_B^{\mathrm{red}}(\mathrm{SL}_2(\C),M)\) from the vacuum:
\begin{equation}\label{eq:su2:generators}
 T(z),\qquad S(z),\qquad G_i(z),\qquad V_1(z)\qquad (1\leq i\leq 2N_f).
\end{equation}

\topic{Monopole OPEs}
The OPEs of the neutral generators with the minimal monopole field are
\begin{equation}\label{eq:v169:su2:mixed-opes}
 \begin{aligned}
 T(z)V_1(w)&\sim\frac{hV_1(w)}{(z-w)^2}
 +\frac{\partial_w V_1(w)}{z-w},\\
 S(z)V_1(w)&\sim\frac{2V_1(w)}{(z-w)^2}
 +\frac{(S_{(0)}V_1)(w)}{z-w},\\
 G_i(z)V_1(w)&\sim\frac{((G_i)_{(0)}V_1)(w)}{z-w}.
 \end{aligned}
\end{equation}
The singular terms of \(V_1(z)V_1(w)\) lie in the neutral sector. With the normalization of \eqref{eq:su2:coefficients}, for \(N_f\geq4\) the leading terms are
\begin{equation}\label{eq:v169:su2:monopole-ope}
 \begin{aligned}
 V_1(z)V_1(w)\sim{}&
 \frac{3^{h-1}}{(z-w)^{2h}}\\
 &-\frac{3^{h-1}}{(z-w)^{2h-2}}
 \left(\frac23 T(w)+\frac{c+3h}{9}S(w)\right)
 +\cdots,
 \end{aligned}
\end{equation}
where \(c=26-11N_f\) is the central charge of the reduced algebra and the omitted terms are less singular.

For \(N_f=3\), the monopole field \(V_1(z)\) has conformal weight one and satisfies
\begin{equation}\label{eq:v175:su2:monopole-ope-three-flavors}
 V_1(z)V_1(w)\sim\frac{1}{(z-w)^2}.
\end{equation}
Thus, \(V_1(z)\) generates a rank-one Heisenberg vertex algebra. This is consistent with the emergent \(U(1)\) Coulomb branch symmetry associated with the dimension-one monopole operator~\cite{GMS}.

For \(N_f=4\), the full singular OPE is
\begin{equation}\label{eq:v169:su2:monopole-ope-four-flavors}
 \begin{aligned}
 V_1(z)V_1(w)\sim{}&
 \frac{3}{(z-w)^4}
 +\frac{4S(w)-2T(w)}{(z-w)^2}\\
 &+\frac{2\partial_w S(w)-\partial_w T(w)}{z-w}.
 \end{aligned}
\end{equation}
The remaining singular coefficients for higher flavor numbers are determined in the companion paper.
For \(N_f=4\), the reduced boundary VOSA admits a minimal strong generating set consisting of 230 fields, of which 102 are even and 128 are odd. Representative OPEs among these generators are also given in the companion paper.

Restoring the free fermion factor gives
\begin{equation}\label{eq:su2:full-extension}
 V_B(\mathrm{SL}_2(\C),M)
 \cong \mathrm{Ff}_{2N_f}\otimes V_B^{\mathrm{red}}(\mathrm{SL}_2(\C),M).
\end{equation}

\subsection{Mirror symmetry at four flavors}\label{sec:su2-mirror}

The bulk mirror of \(SU(2)\) SQCD with \(N_f=4\) is the affine \(D_4\) quiver theory~\cite{IS}. At \(N_f=4\), \(V_B^{\mathrm{red}}(\mathrm{SL}_2(\C),M)\) has central charge \(-18\). It is isomorphic to the degree-zero relative BRST algebra of the A-twisted quiver with the boundary fermions specified in \cite{SQCD}. The proof uses the gluing construction of class \(\mathcal S\) vertex algebras~\cite{ClassSArakawa}; the relative cohomology is concentrated in degree zero and is simple. In other words,
\begin{equation}\label{eq:v166:su2-sqcd:01}
 V_B^{\mathrm{red}}(\mathrm{SL}_2(\C),M)
 \simeq
 V_A\left(
 \frac{\mathrm{GL}_2(\C)\times(\C^*)^4}{(\C^*)_{\mathrm{diag}}},
 M^\vee
 \right),
\end{equation}
where \(M^\vee\) is the symplectic representation of the four bifundamental hypermultiplets,
\begin{equation}\label{eq:v166:su2-sqcd:02}
 M^\vee=\bigoplus_{i=1}^4\left(\C^2\oplus(\C^2)^*\right),
\end{equation}
with \((g,a_1,\ldots,a_4)\) acting by \(a_i^{-1}g\) on the \(i\)-th doublet and by the dual action on its dual.

To establish this isomorphism, we first compare the OPEs of the neutral generators \(T(z)\), \(S(z)\) and \(G_i(z)\) on the two sides. On the A-twisted side, the lowest-weight line in each sector is obtained from the simultaneous zero-weight space of the four Cartan generators acting on the horizontal module
\begin{equation}\label{eq:v170:su2:mirror-horizontal-module}
 \left(\operatorname{Sym}^{2n}\C^2\right)^{\otimes4}.
\end{equation}
The resulting state has conformal weight \(2n\) and eigenvalue \(n(n+1)\) under \(S_{(1)}\). The neutral modes acting on this state generate a module isomorphic to \(\mathcal H_{n\alpha^\vee}^{\mathrm{red}}\).

Since each of the three channels \(p=n+1,n,n-1\) for \(n>0\) admits a unique intertwiner up to normalization, it remains to compare the three OPE coefficients
\begin{equation}\label{eq:v170:su2:mirror-coefficients}
 1,\qquad b_n,\qquad d_n.
\end{equation}
These coefficients are determined by evaluating one matrix element in each channel. For the diagonal channel, we use the descendant \(U_n\) in \eqref{eq:su2:volume-descendant} and the normalization in \eqref{eq:su2:diagonal-normalization}. The calculation reproduces the coefficients in \eqref{eq:su2:coefficients} on the A-twisted side, including their relative signs.

The comparison of characters shows that the A-twisted algebra is exhausted by these modules. The identification of the generators and their OPEs, together with simplicity of both algebras, gives an isomorphism of vertex superalgebras. Tensoring with \(\mathrm{Ff}_{8}\) as in \eqref{eq:su2:full-extension} gives the corresponding isomorphism for the full boundary algebras.

\begin{samepage}
\subsection{Associated variety and Coulomb branch}\label{sec:su2-associated}

The associated variety of a Schur VOA is conjectured to be the Higgs branch of the corresponding 4d \(\mathcal N=2\) SCFT~\cite{BR}. For the B-twisted boundary vertex superalgebra of \(SU(2)\) SQCD, we identify the associated variety with the Coulomb branch. For a vertex superalgebra \(V\), we define
\begin{equation}\label{eq:v170:su2:c2-quotient}
 R_V\coloneqq V/C_2(V),
\end{equation}
where
\begin{equation}\label{eq:v170:su2:c2-space}
 C_2(V)\coloneqq\operatorname{span}\{a_{(-2)}b\mid a,b\in V\}.
\end{equation}
The associated variety considered below is
\begin{equation}\label{eq:applications:associated-variety}
 X_V\coloneqq\operatorname{Spec}\!\left(\bigl((R_V)_{\bar 0}\bigr)_{\mathrm{red}}\right).
\end{equation}
The product and the Poisson bracket on the reduced even \(C_2\)-algebra are induced by the \((-1)\)- and \(0\)-products, respectively.
\par
\end{samepage}

\begin{samepage}
In the reduced even \(C_2\)-algebra, we define
\begin{equation}\label{eq:v170:su2:c2-generators}
 s\coloneqq[S],\qquad x\coloneqq[V_1],\qquad y\coloneqq[S_{(0)}V_1].
\end{equation}
The classes \(s\), \(x\) and \(y/2\) correspond to the quadratic scalar invariant \(\frac12\Tr\phi^2\), the minimal monopole operator and the dressed monopole operator on the Coulomb branch, respectively.
\par
\end{samepage}
With the normalization in \eqref{eq:su2:coefficients}, the calculation in \cite{SQCD} shows that these three elements generate the reduced even algebra, with the presentation
\begin{equation}\label{eq:su2:c2-presentation}
 \bigl((R_{V_B^{\mathrm{red}}})_{\bar 0}\bigr)_{\mathrm{red}}
 \cong \C[s,x,y]\big/\bigl(y^2-4sx^2+4s^{N_f-1}\bigr).
\end{equation}
Their Poisson brackets are
\begin{equation}\label{eq:su2:c2-bracket}
 \begin{aligned}
 \{s,x\}&=y,\\
 \{s,y\}&=4sx,\\
 \{x,y\}&=-2x^2+2(N_f-1)s^{N_f-2}.
 \end{aligned}
\end{equation}
The first bracket follows from the definition of \(y\).

On the other hand, the Coulomb branch \(\mathcal M_C\) of \(SU(2)\) SQCD is described by~\cite{BFN}
\begin{equation}\label{eq:v170:su2:cb-relation}
 \xi^2=\delta\eta^2-\delta^{N_f-1},
\end{equation}
where \(\delta,\eta,\xi\) denote the suitably normalized quadratic scalar invariant, the minimal monopole and the dressed monopole, respectively. The identification
\begin{equation}\label{eq:v170:su2:cb-generators}
 s\longleftrightarrow\delta,\qquad
 x\longleftrightarrow\eta,\qquad
 \frac{y}{2}\longleftrightarrow\xi
\end{equation}
preserves both the defining relation and the Poisson brackets. We therefore obtain an isomorphism of Poisson varieties
\begin{equation}\label{eq:su2:av-cb}
 X_{V_B^{\mathrm{red}}}
 \cong \mathcal M_C.
\end{equation}

The \(C_2\)-algebra of the free fermion factor is an exterior algebra. Its positive-degree ideal contributes only nilpotents to the even \(C_2\)-algebra of the tensor product in \eqref{eq:su2:full-extension}. Thus the full boundary VOSA has the same associated variety.

\section{Coulomb branch conjecture and structural properties}\label{sec:conjectures}
In this section, we first study the relation between B-twisted boundary vertex superalgebras for gauge groups related by a finite central quotient. We then formulate two conjectures concerning their leading OPEs and associated varieties.

\subsection{Finite central quotients}\label{sec:finite-central-quotients}
The B-twisted boundary vertex superalgebra for a gauge group \(G\) is related to that for its quotient by a finite central subgroup \(K\) as follows.

\begin{proposition}[Finite central quotients]\label{prop:finite-central-quotient}
Let \(K\) be a finite subgroup of the center of \(G\), and put \(G'\coloneqq G/K\).
Let \(M\) be a rational symplectic representation of \(G\) on which \(K\) acts trivially,
so that \(M\) is also a representation of \(G'\).

The two groups have the same Lie algebra, and we use the same Cartan subalgebra, positive roots and principal DS data.
Let \(\Lambda_G\subseteq\Lambda_{G'}\) be their cocharacter lattices and define
\begin{equation}\label{eq:v273:central-quotient-character-group}
 A\coloneqq\Lambda_{G'}/\Lambda_G,
 \qquad \widehat A\coloneqq\Hom(A,\C^\times).
\end{equation}
Suppose that a simple B-twisted boundary vertex superalgebra \(V'\coloneqq V_B(G',M)\) exists in the sense of Definition~\ref{def:b-twisted-boundary}.
Each \(\eta\in\widehat A\) defines an automorphism of \(V'\) by multiplying the magnetic charge sector \(m\) by \(\eta([m])\), where \([m]\) denotes the class of \(m\) in \(A\).

The invariant subalgebra
\begin{equation}\label{eq:finite-central-quotient:1}
 (V')^{\widehat A}=\bigoplus_{m\in\Lambda_{G,+}}\Pi^{\epsilon(m)}\HH_m
\end{equation}
is a simple B-twisted boundary vertex superalgebra for \(G\).

If the simple B-twisted boundary vertex superalgebra for \(G\) is unique up to isomorphisms fixing \(\HH_0\) pointwise and preserving the magnetic labels, parity, translation and conformal grading, then
\begin{equation}\label{eq:finite-central-quotient:2}
 V_B(G,M)\cong V_B(G/K,M)^{\widehat K},
 \qquad \widehat K\coloneqq\Hom(K(\C),\C^\times),
\end{equation}
where \(A\cong K(\C)\). If \(V'\) is a VOSA, then so is its invariant subalgebra.
\end{proposition}
\begin{proof}
The quotient map identifies the Lie algebras and their Cartan subalgebras, with
\begin{equation}\label{eq:finite-central-quotient:lattices}
 Q^\vee\subseteq\Lambda_G\subseteq\Lambda_{G'}.
\end{equation}
Let $T$ be the maximal torus of $G$. The cocharacter lattices of $G$ and $G'$ are given by
\begin{equation}\label{eq:v273:central-quotient-lattices}
\begin{aligned}
 \Lambda_G&=\{m\in\mathfrak h\mid\exp_T(2\pi i m)=1\},\\
 \Lambda_{G'}&=\{m\in\mathfrak h\mid\exp_T(2\pi i m)\in K(\C)\}.
\end{aligned}
\end{equation}
The map $[m]\mapsto\exp_T(2\pi i m)$ therefore identifies $A$ with $K(\C)$.

The two theories have the same level forms, constraints and ghosts. By Lemma~\ref{lem:v37:integrality}, $k$ is integral on the larger lattice. Equations~\eqref{a:eq:flow}, \eqref{a:eq:Qm} and \eqref{a:eq:neutral} show that the BRST complexes and neutral actions agree on the magnetic sectors with $m\in\Lambda_G$, including their conformal grading and parity shifts.

By Theorem~\ref{thm:magnetic-oper-support}, a nonzero OPE channel with input magnetic charges $m,n$ and output magnetic charge $p$ satisfies
\begin{equation}\label{eq:finite-central-quotient:selection}
 m+n-p\in Q^\vee\subseteq\Lambda_G.
\end{equation}
In the quotient group $A=\Lambda_{G'}/\Lambda_G$, we therefore have
\begin{equation}\label{eq:v273:central-quotient-charge-addition}
 [p]=[m]+[n].
\end{equation}
Since $\eta\in\widehat A$ is a group homomorphism,
\begin{equation}\label{eq:finite-central-quotient:character}
 \eta([p])=\eta([m])\eta([n]).
\end{equation}
Thus, for states $a,b\in V'$ of magnetic charges $m,n$, respectively,
\begin{equation}\label{eq:v273:central-quotient-automorphism}
 \eta\cdot\bigl(\mathsf Y(a,z)b\bigr)
 =\mathsf Y(\eta\cdot a,z)(\eta\cdot b).
\end{equation}
The action of $\widehat A$ also preserves the vacuum, conformal vector and parity. Hence $\widehat A$ acts on $V'$ by automorphisms.

Since $\eta([m])=1$ for every $\eta\in\widehat A$ if and only if $m\in\Lambda_G$, the invariant subalgebra $U\coloneqq(V')^{\widehat A}$ has the state space \eqref{eq:finite-central-quotient:1}. Its fields remain mutually local, and the neutral action, translation, conformal grading and parity are inherited from $V'$.

It remains to prove simplicity. Let $v\in U$ be a nonzero state of definite parity and put
\begin{equation}\label{eq:finite-central-quotient:mode-span}
 J_v\coloneqq\operatorname{span}\{a_{(i)}v\mid a\in V',\ i\in\Z\}.
\end{equation}
For $a,b\in V'$ of definite parity, choose a sufficiently large integer $\ell\geq0$ such that $a_{(\ell+r)}v=0$ for all $r\geq0$. The mode Jacobi identity gives
\begin{equation}\label{eq:v273:fixed-algebra-mode-jacobi}
\begin{aligned}
 a_{(i)}b_{(j)}v
 ={}&\sum_{r=0}^{\ell}\binom{\ell}{r}
 (a_{(i-\ell+r)}b)_{(\ell+j-r)}v\\
 &-\sum_{r\geq1}(-1)^r\binom{i-\ell}{r}
 a_{(i-r)}b_{(j+r)}v .
\end{aligned}
\end{equation}
The first sum belongs to $J_v$. Since $b_{(j)}v=0$ for sufficiently large $j$, descending induction on $j$ gives
\begin{equation}\label{eq:v273:fixed-algebra-generated-subspace}
 a_{(i)}b_{(j)}v\in J_v
 \qquad\text{for all }i,j\in\Z .
\end{equation}
Thus $J_v$ is stable under all modes and translation. By skew symmetry, it is an ideal of $V'$. Since $V'$ is simple, we have $J_v=V'$, and hence
\begin{equation}\label{eq:finite-central-quotient:vacuum-span}
 \vac=\sum_j(a_j)_{(n_j)}v
\end{equation}
for finitely many states $a_j\in V'$ and integers $n_j$.
Averaging both sides over $\widehat A$, we obtain
\begin{equation}\label{eq:finite-central-quotient:average}
 \vac=\sum_j\left(\frac{1}{|\widehat A|}\sum_{\eta\in\widehat A}\eta\cdot a_j\right)_{(n_j)}v.
\end{equation}
Each averaged state in the parentheses belongs to $U$. Thus every nonzero state of definite parity in $U$ generates the vacuum under the action of the modes of $U$. This proves graded simplicity.

Suppose that $U$ has a nonzero proper ideal $J$. Since both $J+(-1)^FJ$ and $J\cap(-1)^FJ$ are invariant under the parity operator $(-1)^F$, graded simplicity implies
\begin{equation}\label{eq:v273:fixed-algebra-ideal-decomposition}
 J+(-1)^FJ=U,\qquad
 J\cap(-1)^FJ=0.
\end{equation}
Hence,
\begin{equation}\label{eq:finite-central-quotient:ideal-split}
 U=J\oplus(-1)^FJ.
\end{equation}
By this decomposition, we can write
\begin{equation}\label{eq:v273:fixed-algebra-vacuum-decomposition}
 \vac=e+(-1)^Fe,\qquad e\in J.
\end{equation}
Since both ideals are invariant under translation and $L_{-1}\vac=0$, we have
\begin{equation}\label{eq:v273:fixed-algebra-translation}
 L_{-1}e=L_{-1}(-1)^Fe=0.
\end{equation}
We define the odd state
\begin{equation}\label{eq:v273:fixed-algebra-odd-state}
 u\coloneqq e-(-1)^Fe.
\end{equation}
Since the mixed mode products between $J$ and $(-1)^FJ$ vanish, the vacuum identity gives
\begin{equation}\label{eq:v273:fixed-algebra-idempotents}
 e_{(-1)}e=e,\qquad
 \bigl((-1)^Fe\bigr)_{(-1)}
 \bigl((-1)^Fe\bigr)=(-1)^Fe.
\end{equation}
Therefore,
\begin{equation}\label{eq:finite-central-quotient:odd-square}
 u_{(-1)}u=e+(-1)^Fe=\vac.
\end{equation}
On the other hand, $L_{-1}u=0$ implies that $\mathsf{Y}(u,z)$ is independent of $z$. Since $u$ is odd, skew symmetry gives
\begin{equation}\label{eq:v273:fixed-algebra-odd-square}
 u_{(-1)}u=-u_{(-1)}u=0,
\end{equation}
which contradicts \eqref{eq:finite-central-quotient:odd-square}. Hence $U$ is simple.

The isomorphism \eqref{eq:finite-central-quotient:2} follows from the uniqueness assumption. The additional VOSA grading conditions, when satisfied by $V'$, are inherited by $U$.
\end{proof}

\begin{example}[$SU(2)$ and $SO(3)$]\label{ex:su2-so3-central-quotient}
Consider gauge theories with adjoint hypermultiplets, for which the center of $SU(2)$ acts trivially. The gauge groups are related by
\begin{equation}\label{eq:su2-so3:quotient}
 SO(3)=SU(2)/\Z_2.
\end{equation}
Writing $\alpha^\vee$ for the simple coroot, their cocharacter lattices are
\begin{equation}\label{eq:su2-so3:lattices}
 \Lambda_{SU(2)}=\Z\alpha^\vee,
 \qquad
 \Lambda_{SO(3)}=\frac12\Z\alpha^\vee.
\end{equation}
The nontrivial element of the dual group $\widehat A\cong\Z_2$ acts on the sector of magnetic charge $n\alpha^\vee/2$, with $n\in\Z_{\geq0}$, by $(-1)^n$. Taking the invariant subalgebra retains precisely the magnetic sectors of the $SU(2)$ theory. Under the existence and uniqueness assumptions of Proposition~\ref{prop:finite-central-quotient}, we obtain
\begin{equation}\label{eq:su2-so3:fixed-algebra}
 V_B(SU(2),M)\cong V_B(SO(3),M)^{\Z_2}.
\end{equation}
\end{example}

\begin{example}[Affine $D_4$ quiver]\label{ex:affine-d4-central-quotient}
Consider the affine $D_4$ quiver theory, which is the mirror of $SU(2)$ SQCD with four flavors, as discussed in Section~\ref{sec:su2-mirror}. Its gauge group is
\begin{equation}\label{eq:affine-d4:quotient}
 G'=\frac{SU(2)\times U(1)^4}{\Z_2}
 \cong\frac{U(2)\times U(1)^4}{U(1)}.
\end{equation}
The diagonal $\Z_2$ generated by $(-I,-1,-1,-1,-1)$ acts trivially on all bifundamental hypermultiplets. Writing $G=SU(2)\times U(1)^4$, we identify the cocharacter lattices as
\begin{equation}\label{eq:affine-d4:lattices}
 \Lambda_G=\Z^5,
 \qquad
 \Lambda_{G'}=\Z^5\cup\left(\Z+\frac12\right)^5.
\end{equation}
The nontrivial element of $\widehat A\cong\Z_2$ acts by $+1$ on the integral magnetic sectors and by $-1$ on the half-integral magnetic sectors. Under the existence and uniqueness assumptions of Proposition~\ref{prop:finite-central-quotient}, we obtain
\begin{equation}\label{eq:affine-d4:fixed-algebra}
 V_B(G,M)\cong V_B(G',M)^{\Z_2}.
\end{equation}
\end{example}

\subsection{Conjectures on leading products and associated varieties}\label{sec:remaining-conjectures}

The following two conjectures are motivated by the monopole OPEs and associated varieties computed in concrete models. Both conjectures hold for several theories, including \(SU(2)\) SQCD with \(N_f\geq3\), for which they are proved in~\cite{SQCD}. As in the case of \(SU(2)\) SQCD, the leading-product statement for the reduced algebra extends to the full algebra by tensoring with the common free fermion factor.

For a simple B-twisted boundary vertex superalgebra \(V_B(G,M)\) as in Definition~\ref{def:b-twisted-boundary}, the filtration of Corollary~\ref{cor:dominance-filtration} defines the associated graded vertex superalgebra
\begin{equation}\label{eq:conjectures:associated-graded}
 \operatorname{gr}_{F}V_B(G,M)
 \coloneqq
 \bigoplus_{m\in\Lambda_+}
 \frac{F_{\preceq m}}
 {\displaystyle\sum_{\substack{r\in\Lambda_+\\r\prec m}}F_{\preceq r}}.
\end{equation}
The degree-\(m\) subspace of \(\operatorname{gr}_F V_B(G,M)\) is naturally identified with \(\Pi^{\epsilon(m)}\mathcal H_m\). Under this identification, the vertex product in the associated graded algebra is given by
\begin{equation}\label{eq:v273:associated-graded-product}
 \mathsf Y_{\mathrm{gr}}(\OO_1,z)\OO_2
 =\pi_{m+n}\bigl(\mathsf Y(\OO_1,z)\OO_2\bigr),
\end{equation}
for \(\OO_1\in\Pi^{\epsilon(m)}\mathcal H_m\) and \(\OO_2\in\Pi^{\epsilon(n)}\mathcal H_n\), where \(\pi_{m+n}\) is the projection onto the sector of magnetic charge \(m+n\).

\begin{conjecture}[Leading products]\label{conj:F2}
There is an isomorphism of conformal vertex superalgebras
\begin{equation}\label{eq:conjectures:leading-products}
 \operatorname{gr}_{F}V_B(G,M)\cong V_B^{\mathrm{pert}}(G,M)
\end{equation}
that preserves the magnetic labels, fixes the neutral algebra, and respects parity, translation and conformal weights.
\end{conjecture}

Suppose that the leading product is related to the perturbative product by
\begin{equation}\label{eq:v273:leading-product-scalar}
 \mathsf Y_{\mathrm{gr}}(\OO_1,z)\OO_2
 =c_{m,n}\mathsf Y^{\mathrm{pert}}(\OO_1,z)\OO_2.
\end{equation}
Consider a linear map
\begin{equation}\label{eq:v273:leading-product-map}
 \Phi:\operatorname{gr}_F V_B(G,M)\longrightarrow V_B^{\mathrm{pert}}(G,M)
\end{equation}
acting by multiplication by \(s_m\in\C^\times\) on the sector of magnetic charge \(m\). For \(\Phi\) to preserve the vertex products, we require the following diagram to commute:
\begin{equation}\label{eq:v273:leading-product-diagram}
 \begin{array}{ccc}
 \Pi^{\epsilon(m)}\mathcal H_m\otimes\Pi^{\epsilon(n)}\mathcal H_n
 &\xrightarrow{\ \mathsf Y_{\mathrm{gr}}\ }&
 (\Pi^{\epsilon(m+n)}\mathcal H_{m+n})((z))
 \\[6pt]
 \Big\downarrow{\scriptstyle s_ms_n}
 &&
 \Big\downarrow{\scriptstyle s_{m+n}}
 \\[6pt]
 \Pi^{\epsilon(m)}\mathcal H_m\otimes\Pi^{\epsilon(n)}\mathcal H_n
 &\xrightarrow{\ \mathsf Y^{\mathrm{pert}}\ }&
 (\Pi^{\epsilon(m+n)}\mathcal H_{m+n})((z)).
 \end{array}
\end{equation}
Together with the vacuum condition, this gives
\begin{equation}\label{eq:conjectures:scalar-normalizations}
 s_0=1,\qquad c_{m,n}s_{m+n}=s_ms_n\qquad (m,n\in\Lambda_+).
\end{equation}

If both sides of \eqref{eq:conjectures:leading-products} admit compatible tensor product decompositions with a common free fermion factor, it suffices to compare the reduced conformal vertex superalgebras. The decompositions must preserve the conformal vectors, magnetic sectors and parity shifts, with the same magnetic multiplicity spaces and their neutral action on both sides.

\begin{conjecture}[Associated variety and Coulomb branch]\label{conj:av}
Assume that the Coulomb branch \(\mathcal M_C(G,M)\) is defined as an affine Poisson variety, as in \cite{BFN} for cotangent matter \(M=R\oplus R^*\). Let \(V_B(G,M)\) be a simple B-twisted boundary VOSA. Then
\begin{equation}\label{eq:conjectures:av-cb}
 \bigl((R_{V_B(G,M)})_{\bar 0}\bigr)_{\mathrm{red}}
 \cong\C[\mathcal M_C(G,M)]
\end{equation}
as Poisson algebras, up to a nonzero scalar rescaling of the bracket. Here
\begin{equation}\label{eq:v273:c2-algebra}
 R_V\coloneqq V/C_2(V)
\end{equation}
is the \(C_2\)-algebra of \(V\). The conjecture is stated independently of the dominance filtration.
\end{conjecture}

\appendix
\section{Basic facts and conventions of vertex algebras}\label{app:va}
In this appendix, we summarize the definitions and conventions of vertex superalgebras, their modules, intertwining operators and conformal blocks used in this paper.

All tensor products are algebraic unless otherwise specified. We use left duals and Koszul signs.

A super vector space is a $\Z_2$-graded vector space $V=V_{\bar 0}\oplus V_{\bar 1}$. A nonzero vector $v\in V_{\bar i}$ has parity $|v|=i$, where $i\in\{0,1\}$. Vectors of parity $0$ are called even, and vectors of parity $1$ are called odd.

For vectors $a$ and $b$ of definite parity, the supercommutator is defined by
\begin{equation}\label{eq:app:supercommutator}
 [a,b\}\coloneqq ab-(-1)^{|a||b|}ba.
\end{equation}

The parity reversal $\Pi V$ is defined by
\begin{equation}\label{eq:v40:parity-reversal}
 (\Pi V)_{\bar0}\coloneqq V_{\bar1},
 \qquad
 (\Pi V)_{\bar1}\coloneqq V_{\bar0}.
\end{equation}

\subsection{Vertex superalgebras and modules}\label{app:modules}
\begin{definition}[Vertex superalgebra]\label{def:app:va}
A \emph{vertex superalgebra} consists of a super vector space $V$, an even vacuum vector $\vac\in V$, an even translation operator $T$, and a parity-preserving state-field correspondence
\begin{equation}\label{eq:app:state-field}
 \mathsf{Y}\colon V\longrightarrow(\End V)[[z,z^{-1}]],\qquad a\longmapsto \mathsf{Y}(a,z).
\end{equation}
We expand the field associated with $a\in V$ as
\begin{equation}\label{eq:framework:d02}
 \mathsf{Y}(a,z)\coloneqq\sum_{n\in\Z}a_{(n)}z^{-n-1}.
\end{equation}
We call \(\mathsf{Y}(a,z)b\) the vertex product of \(a\) and \(b\).
The following conditions are imposed:
\begin{enumerate}
\item Lower truncation:
\begin{equation}\label{eq:app:truncation}
 \mathsf{Y}(a,z)b\in V((z)).
\end{equation}
\item Vacuum and creation:
\begin{equation}\label{eq:app:vacuum}
 \mathsf{Y}(\vac,z)=\id_V,\qquad \mathsf{Y}(a,z)\vac\in V[[z]],\qquad
 \left.\mathsf{Y}(a,z)\vac\right|_{z=0}=a.
\end{equation}
\item Translation covariance:
\begin{equation}\label{eq:app:translation}
 T\vac=0,\qquad [T,\mathsf{Y}(a,z)]=\mathsf{Y}(Ta,z)=\partial_z\mathsf{Y}(a,z).
\end{equation}
\item Mutual locality: for any $a,b\in V$ of definite parity, there exists an integer $N\ge0$ such that
\begin{equation}\label{eq:app:locality}
 (z-w)^N[\mathsf{Y}(a,z),\mathsf{Y}(b,w)\}=0.
\end{equation}
\end{enumerate}
We also write $a(z)\coloneqq \mathsf{Y}(a,z)$.
\end{definition}

\begin{definition}[Conformal vertex superalgebra]\label{def:vosa}
A vertex superalgebra is called \emph{conformal} if it is equipped with an even conformal vector $\omega\in V$, whose associated field
\begin{equation}\label{eq:app:vir-field}
 \mathsf{Y}(\omega,z)=\sum_{n\in\Z}L_nz^{-n-2}
\end{equation}
satisfies the Virasoro relations
\begin{equation}\label{eq:app:vir}
 [L_m,L_n]=(m-n)L_{m+n}+\frac{c}{12}(m^3-m)\delta_{m+n,0}\id_V,
\end{equation}
with $L_{-1}=T$, and $L_0$ acts diagonally on $V$. We denote its eigenspaces by $V_h$.
By the vacuum axiom,
\begin{equation}\label{eq:v38:conformal-vector}
 \omega=L_{-2}\mathbf1.
\end{equation}
In this paper, a conformal vertex superalgebra will be called a \emph{vertex operator superalgebra} (VOSA) if
\begin{equation}\label{eq:framework:d01}
 V=\bigoplus_{h\in\frac12\Z_{\ge0}}V_h,\qquad L_0|_{V_h}=h,\quad \dim V_h<\infty,\quad V_0=\C\vac .
\end{equation}
Parity and conformal weight are independent gradings. In particular, a field of conformal weight $1/2$ may be even. In intermediate constructions, we also allow conformal vertex superalgebras whose weights are unbounded below.
\end{definition}

For a state $a\in V_h$ of conformal weight $h$, we use the mode convention
\begin{equation}\label{eq:app:mode}
 a_r\coloneqq a_{(r+h-1)},\qquad r\in\Z+1-h.
\end{equation}
Equivalently,
\begin{equation}\label{eq:app:mode-field}
 a(z)=\sum_{r\in\Z+1-h}a_rz^{-r-h}.
\end{equation}
The mode $a_r$ changes conformal weight by $-r$. For integral $h$, we write $o(a)\coloneqq a_0$.
The singular part of the operator product expansion (OPE) is given by
\begin{equation}\label{eq:framework:d03}
 a(z)b(w)\sim\sum_{j\ge0}\frac{\mathsf{Y}(a_{(j)}b,w)}{(z-w)^{j+1}}.
\end{equation}
We define the normal ordered product by
\begin{equation}\label{eq:app:normal}
 \norm{ab}\coloneqq a_{(-1)}b.
\end{equation}
We also write $ab\coloneqq\norm{ab}$, with iterated normal products associated to the right. In a free vacuum module, a simultaneous Poincar\'e--Birkhoff--Witt (PBW) product means an ordered product of creation operators acting on the vacuum.
The ordinary character is defined by
\begin{equation}\label{eq:app:character}
 \ch V\coloneqq\Tr_V q^{L_0},
\end{equation}
whenever the graded trace is well defined.

\begin{definition}[Modules]\label{def:app:module}
Let $W$ be a conformal vertex superalgebra. A $W$-module $\mathcal U$ is a super vector space equipped with a parity-preserving linear map
\begin{equation}\label{eq:app:module}
 \mathsf{Y}_{\mathcal U}\colon W\longrightarrow(\End \mathcal U)[[z,z^{-1}]],\qquad
 \mathsf{Y}_{\mathcal U}(u,z)\coloneqq\sum_{n\in\Z}u_{(n)}z^{-n-1},
\end{equation}
satisfying lower truncation, the vacuum identity, the module Jacobi identity and translation covariance.
We call a module \emph{grading-restricted} if $L_0$ acts diagonally, its weight spaces are finite dimensional and its weights are bounded below.
An \emph{ordinary module} means an untwisted module with diagonal even $L_0$, finite-dimensional weight spaces and weights lying in a finite union of translates of $\Z_{\ge0}$ by real numbers.
\end{definition}

\begin{definition}[Local extension on a sector family]\label{def:local-extension}
Fix a conformal vertex superalgebra $W$ and ordinary $W$-modules
$\mathcal M_\lambda$ in the sense of Definition~\ref{def:app:module}, indexed by a pointed set with $\mathcal M_0=W$.
On $V\coloneqq\bigoplus_\lambda \mathcal M_\lambda$ fix the neutral action,
the vacuum of $W$, the translation given on every summand by $L_{-1}$
of the neutral conformal vector, the grading and the parity, including
any specified parity shifts. A local extension on this family is a vertex
superalgebra structure on $V$ inducing these data, with the given
neutral conformal vector. Simplicity and the conditions of
Definition~\ref{def:vosa} are separate requirements.
When the labels form a monoid, additivity is a condition on the
support of this product. The labels alone impose no such condition.
\end{definition}

\topic{Free-field conventions}
We use three free pairs, normalized here in the order displayed. Reverse products follow by super skew-symmetry. Rescalings in individual realizations will be specified.
\begin{center}
\begin{tabular}{lcccc}\toprule
System & parity & weights & ordered OPE & $c$\\\midrule
Symplectic bosons $\Sb$ & even & $1/2,1/2$ & $(z-w)^{-1}$ & $-1$\\
Complex fermions $\Ff$ & odd & $1/2,1/2$ & $(z-w)^{-1}$ & $1$\\
Symplectic fermions $\SF$ & odd & $1,1$ & $(z-w)^{-2}$ & $-2$\\\bottomrule
\end{tabular}
\end{center}

\subsection{Intertwining operators}\label{app:intertwining}
\begin{definition}[Intertwining operators]\label{def:app:intertwining}
Let $W$ be a conformal vertex superalgebra and let $\mathcal U_1,\mathcal U_2,\mathcal U_3$ be $W$-modules. An ordinary (logarithm-free) \emph{intertwining operator} of type $\binom{\mathcal U_3}{\mathcal U_1\ \mathcal U_2}$ is a linear map
\begin{equation}\label{eq:v23:framework:001}
 I\colon \mathcal U_1\otimes \mathcal U_2\longrightarrow \mathcal U_3\{z\},\qquad \OO_1\otimes \OO_2\longmapsto I(\OO_1,z)\OO_2,
\end{equation}
satisfying lower truncation, the intertwining operator Jacobi identity and the $L_{-1}$ derivative identity. Here $\mathcal U_3\{z\}$ denotes the space of $\mathcal U_3$-valued formal series with complex powers of $z$.
For an even intertwining operator and states $u\in W$ and $\OO_1\in \mathcal U_1$ of definite parity, the Jacobi identity is
\begin{equation}\label{eq:app:jacobi}
\begin{aligned}
 &z_0^{-1}\delta\left(\frac{z_1-z_2}{z_0}\right)\mathsf{Y}_{\mathcal U_3}(u,z_1)I(\OO_1,z_2)\\
 &\quad-(-1)^{|u||\OO_1|}z_0^{-1}\delta\left(\frac{z_2-z_1}{-z_0}\right)I(\OO_1,z_2)\mathsf{Y}_{\mathcal U_2}(u,z_1)\\
 &=z_2^{-1}\delta\left(\frac{z_1-z_0}{z_2}\right)I(\mathsf{Y}_{\mathcal U_1}(u,z_0)\OO_1,z_2),
\end{aligned}
\end{equation}
where $\delta(z)\coloneqq\sum_{n\in\Z}z^n$ is the formal delta function, with the usual binomial expansion conventions.
The Jacobi identity expresses compatibility of the intertwining operator with the action of the neutral algebra $W$. The derivative identity is given by
\begin{equation}\label{eq:app:derivative}
 I(L_{-1}\OO_1,z)=\partial_z I(\OO_1,z).
\end{equation}
\end{definition}
Let $\omega$ be the conformal vector of $W$. For a $W$-module $\mathcal U$, we define the Virasoro generators $L_n^{\mathcal U}$ by the mode expansion
\begin{equation}\label{eq:app:module-virasoro}
 \mathsf{Y}_{\mathcal U}(\omega,z)=\sum_{n\in\Z}L_n^{\mathcal U}z^{-n-2}.
\end{equation}
For a nonzero eigenvector $v\in\mathcal U$ of the zeroth Virasoro generator $L_0^{\mathcal U}$, we write $\wtc{v}$ for its eigenvalue, the conformal weight of $v$. For an intertwining operator $I$ with inputs in $\mathcal U_1,\mathcal U_2$ and output in $\mathcal U_3$, the conformal grading satisfies
\begin{equation}\label{eq:app:L0}
 L_0^{\mathcal U_3}I(\OO_1,z)-I(\OO_1,z)L_0^{\mathcal U_2}
 =I(L_0^{\mathcal U_1}\OO_1,z)+z\partial_z I(\OO_1,z).
\end{equation}
For $\OO_1\in \mathcal U_1^{(h_1)}$ and $\OO_2\in \mathcal U_2^{(h_2)}$, we therefore have
\begin{equation}\label{eq:app:homogeneity}
 I(\OO_1,z)\OO_2=\sum_h z^{h-h_1-h_2}\pi_{\mathcal U_3,h}I(\OO_1,1)\OO_2,
\end{equation}
where $\pi_{\mathcal U_3,h}$ denotes the projection onto the weight space $\mathcal U_3^{(h)}$. Evaluation at $z=1$ is understood in the weight completion introduced below.
We denote the space of intertwining operators of this type by $\mathcal I_W\binom{\mathcal U_3}{\mathcal U_1\ \mathcal U_2}$. We allow intertwining operators of either parity. Odd intertwining operators can equivalently be treated as even intertwining operators with a parity-reversed target $\Pi \mathcal U_3$.

\subsection{Restricted duals and mode action at infinity}\label{app:duals}
\begin{definition}[Restricted dual and weight completion]\label{def:app:dual}
Let $\mathcal U=\bigoplus_h \mathcal U^{(h)}$ be a graded super vector space with finite-dimensional weight spaces $\mathcal U^{(h)}$. We define the restricted dual and the weight completion below. The full algebraic dual is the product of the weight-space duals.
\begin{equation}\label{eq:app:completion}
\begin{aligned}
 \mathcal U^\vee&\coloneqq\bigoplus_h\Hom_{\C}(\mathcal U^{(h)},\C),\\
 \widehat{\mathcal U}&\coloneqq\prod_h\mathcal U^{(h)},\\
 \Hom_{\C}(\mathcal U,\C)&\cong\prod_h\Hom_{\C}(\mathcal U^{(h)},\C).
\end{aligned}
\end{equation}
We assign weight $h$ to the summand $(\mathcal U^{(h)})^\vee$, so $\wtc{\OO^\vee}=h$ for each nonzero $\OO^\vee\in(\mathcal U^{(h)})^\vee$. For $\OO^\vee\in\mathcal U^\vee$ and $\OO'\in\widehat{\mathcal U}$, we define
\begin{equation}\label{eq:app:evaluation}
 \langle\OO^\vee,\OO'\rangle\coloneqq\sum_h\OO_h^\vee(\OO'_h),
\end{equation}
where $\OO_h^\vee$ and $\OO'_h$ are the weight-$h$ components of $\OO^\vee$ and $\OO'$, respectively. The sum is finite because $\OO^\vee$ has finite weight support. We also write $\OO^\vee(\OO')$ for this pairing.
\end{definition}
In particular, if $\mathcal U_1,\mathcal U_2,\mathcal U_3$ are ordinary modules, $\OO_1\in \mathcal U_1$, $\OO_2\in \mathcal U_2$, $\OO_3^\vee\in \mathcal U_3^\vee$ and $I$ is an intertwining operator, then $I(\OO_1,1)\OO_2\in\widehat{\mathcal U_3}$ is defined by evaluating the coefficient in each weight space separately. The matrix coefficient $\OO_3^\vee(I(\OO_1,1)\OO_2)$ is therefore well defined without assuming analytic convergence.

\begin{definition}[Mode action at infinity]\label{def:app:infinity-mode}
Let $\mathcal U$ be an ordinary $W$-module. Let $u\in W$ be a quasi-primary state of conformal weight $h\in\tfrac12\Z$ and definite parity. Take $\OO^\vee\in\mathcal U^\vee$ of definite parity and $\OO'\in\mathcal U$. In the local coordinate $1/z$ at infinity, we define the mode action on $\OO^\vee$ by
\begin{equation}\label{eq:app:transpose}
 \bigl\langle u_{(n)}\OO^\vee,\OO'\bigr\rangle
 \coloneqq (-1)^{|u||\OO^\vee|}e^{\pi\mathrm i h}
 \bigl\langle\OO^\vee,u_{(2h-2-n)}\OO'\bigr\rangle,
 \qquad n\in\Z.
\end{equation}
The mode acting on $\OO'$ is defined by the module field $\mathsf{Y}_{\mathcal U}$ in \eqref{eq:app:module}. We extend the action linearly in $\OO^\vee$. The phase follows the coordinate-inversion convention in \cite{HLZ}.
No self-duality of $\mathcal U$ is assumed. In particular, the restricted dual of a magnetic module is not assumed to be another magnetic module of opposite charge.
\end{definition}

For the following construction, assume that $W$ is a VOSA in the sense of Definition~\ref{def:vosa}.
For an ordinary $W$-module $\mathcal U$, we define the action on the restricted dual $\mathcal U^\vee$ by
\begin{equation}\label{eq:v273:contragredient-action}
\begin{aligned}
 &\bigl\langle\mathsf Y_{\mathcal U^\vee}(u,z)f,v\bigr\rangle\\
 &\quad\coloneqq(-1)^{|u||f|}
 \bigl\langle f,\mathsf Y_{\mathcal U}
 (e^{zL_1}e^{\pi\mathrm i L_0}z^{-2L_0}u,z^{-1})v\bigr\rangle,
\end{aligned}
\end{equation}
where $u\in W$ and $f\in\mathcal U^\vee$ are of definite parity, and $v\in\mathcal U$.
For quasi-primary states $u$, this agrees with \eqref{eq:app:transpose}.

Let $I$ be an even ordinary intertwining operator of type
\(\binom{\mathcal U_3}{\mathcal U_1\ \mathcal U_2}\)
between ordinary modules with half-integral conformal weights.
We define its transpose $I^{\mathrm{tr}}$ by
\begin{equation}\label{eq:app:intertwiner-transpose}
 \begin{aligned}
 &\bigl\langle I^{\mathrm{tr}}(\OO_1,z)\OO_3^\vee,\OO_2\bigr\rangle\\
 &\quad\coloneqq(-1)^{|\OO_1||\OO_3^\vee|}
 \bigl\langle\OO_3^\vee,I(e^{zL_1}e^{\pi\mathrm i L_0}z^{-2L_0}\OO_1,z^{-1})\OO_2\bigr\rangle.
 \end{aligned}
\end{equation}
By \cite[Section~3.1]{CKM}, the restricted dual with the above action is a $W$-module, and $I^{\mathrm{tr}}$ is an ordinary intertwining operator of type
\(\binom{\mathcal U_2^\vee}{\mathcal U_1\ \mathcal U_3^\vee}\).
It is nonzero if $I$ is nonzero.

\subsection{Conformal blocks and coinvariants}\label{app:blocks}
Let $W$ be a conformal vertex superalgebra with weights in $\frac12\Z$. Let $S$ be a set of quasi-primary states of definite conformal weight and parity. We assume that $S$ generates $W$ as a vertex superalgebra.

Let $\mathcal U_1,\mathcal U_2,\mathcal U_3$ be ordinary $W$-modules. Choose states $\OO_1\in\mathcal U_1$, $\OO_2\in\mathcal U_2$, and $\OO_3^\vee\in\mathcal U_3^\vee$. We insert them at $1$, $0$, and $\infty$, respectively. At infinity, each mode $u_{(n)}$ of a generator $u\in S$ acts on the dual state $\OO_3^\vee$ as in \eqref{eq:app:transpose}.

Let $z$ be the coordinate on $\C\subset\mathbb P^1$ and take a test function $g\in\C[z,z^{-1},(z-1)^{-1}]$. For a generator $u\in S$ of integral conformal weight, the contour argument uses the meromorphic one-form
\begin{equation}\label{eq:app:ward-one-form}
 g(z)\bigl\langle\OO_3^\vee(\infty)\,u(z)\,\OO_1(1)\,\OO_2(0)\bigr\rangle\,dz .
\end{equation}
The test function selects the modes that contribute to the residues. For example, choosing $g(z)=z^n$ gives the mode $u_{(n)}$ at $0$,
\begin{equation}\label{eq:app:ward-mode-at-zero}
 \Res_{z=0}z^n\mathsf{Y}_{\mathcal U_2}(u,z)\,dz=u_{(n)}.
\end{equation}
The only possible poles of \eqref{eq:app:ward-one-form} are at $0,1,\infty$, so the sum of the three residues vanishes.

Each residue is a three-point function in which the state at the corresponding insertion point is replaced by a linear combination of states obtained by applying the local modes of $u$. We write the signed sum of these replacements as a relation in the tensor product of the three modules. The Ward identity says that the three-point block vanishes on this relation. The local mode formulas below define these relations for all generators in $S$.

We use the local coordinates
\begin{equation}\label{eq:app:coordinates}
 y_0=z,\qquad y_1=z-1,\qquad y_\infty=z^{-1}.
\end{equation}
For $u\in S$ of weight $h$, let $\eta$ denote the test specified by $g$ in these coordinates, with Laurent germs
\begin{equation}\label{eq:app:differential}
 g_0(y)=g(y),\quad g_1(y)=g(1+y),\quad
 g_\infty(y)=-e^{-\pi\mathrm i h}y^{2h-2}g(1/y).
\end{equation}
For integral $h$ these are the coefficients of $g(z)(dz)^{1-h}$.
We define the local residue operators by
\begin{equation}\label{eq:app:residue}
\begin{aligned}
 R_0(u,\eta)&\coloneqq\Res_{y_0=0}g_0(y_0)\mathsf{Y}_{\mathcal U_2}(u,y_0),\\
 R_1(u,\eta)&\coloneqq\Res_{y_1=0}g_1(y_1)\mathsf{Y}_{\mathcal U_1}(u,y_1),\\
 R_\infty(u,\eta)&\coloneqq
 \sum_{n\in\Z}\bigl([y^n]g_\infty(y)\bigr)u_{(n)} .
\end{aligned}
\end{equation}
Here $[y^n]g_\infty(y)$ denotes the coefficient of $y^n$ in the Laurent expansion of $g_\infty(y)$ at $y=0$. The sum is finite on each $\OO_3^\vee\in \mathcal U_3^\vee$ because the Laurent expansion has finitely many negative powers and sufficiently large $n$ lowers the weight below the lower bound of $\mathcal U_3^\vee$.

We define the total residue operator $R(u,\eta)$ by summing the three local residue actions in \eqref{eq:app:residue}, with the parity signs for the tensor order $\infty,1,0$. For states $\OO_3^\vee,\OO_1,\OO_2$ of definite parity, this gives
\begin{equation}\label{eq:app:total-residue}
\begin{aligned}
 R(u,\eta)(\OO_3^\vee\otimes \OO_1\otimes \OO_2)
 &\coloneqq R_\infty(u,\eta)\OO_3^\vee\otimes \OO_1\otimes \OO_2\\
 &\quad+(-1)^{|u||\OO_3^\vee|}\OO_3^\vee\otimes R_1(u,\eta)\OO_1\otimes \OO_2\\
 &\quad+(-1)^{|u|(|\OO_3^\vee|+|\OO_1|)}\OO_3^\vee\otimes \OO_1\otimes R_0(u,\eta)\OO_2.
\end{aligned}
\end{equation}

\begin{definition}[Three-point coinvariants and conformal blocks]\label{def:app:blocks}
The Ward identities require the three-point block to vanish on every total residue. Let $\mathcal R_S$ be the linear span of the Ward relations,
\begin{equation}\label{eq:app:ward-relations-span}
 \mathcal R_S\coloneqq\operatorname{Span}_{\C}\left\{
 R(u,\eta)(\OO_3^\vee\otimes\OO_1\otimes\OO_2)
 \right\},
\end{equation}
where $u$ ranges over $S$, $\eta$ over all allowed tests, and the three states over their respective modules. We identify two elements of the tensor product if their difference belongs to $\mathcal R_S$. The space of \emph{three-point coinvariants} is defined by
\begin{equation}\label{eq:app:coinvariants}
 \Q_S\coloneqq\frac{\mathcal U_3^\vee\otimes \mathcal U_1\otimes \mathcal U_2}{\mathcal R_S}.
\end{equation}
The space of \emph{three-point conformal blocks} is the algebraic dual
\begin{equation}\label{eq:app:block-dual}
 \Q_S^\vee\coloneqq\operatorname{Hom}_{\C}(\Q_S,\C).
\end{equation}
Equivalently, a three-point conformal block is a linear functional
\begin{equation}\label{eq:app:block}
 \langle-\rangle\colon \mathcal U_3^\vee\otimes \mathcal U_1\otimes \mathcal U_2\longrightarrow\C
\end{equation}
satisfying the Ward identities
\begin{equation}\label{eq:app:ward}
 \langle R(u,\eta)(\OO_3^\vee\otimes \OO_1\otimes \OO_2)\rangle=0
\end{equation}
for every $u\in S$, every allowed test $\eta$, and every choice of the three states. We denote its value on $\OO_3^\vee\otimes \OO_1\otimes \OO_2$ by $\langle \OO_3^\vee(\infty)\,\OO_1(1)\,\OO_2(0)\rangle$.
Equivalently, the Ward identities take the form
\begin{equation}\label{eq:app:ward-expanded}
\begin{aligned}
 0={}&\langle(R_\infty \OO_3^\vee)(\infty)\,\OO_1(1)\,\OO_2(0)\rangle\\
 &+(-1)^{|u||\OO_3^\vee|}\langle \OO_3^\vee(\infty)\,(R_1\OO_1)(1)\,\OO_2(0)\rangle\\
 &+(-1)^{|u|(|\OO_3^\vee|+|\OO_1|)}\langle \OO_3^\vee(\infty)\,\OO_1(1)\,(R_0\OO_2)(0)\rangle.
\end{aligned}
\end{equation}
\end{definition}

For an even generator \(u\) of integral conformal weight, the three terms in \eqref{eq:app:ward-expanded} are the residues of \eqref{eq:app:ward-one-form} at \(\infty,1,0\), respectively. In contour notation, the Ward identity reads
\begin{equation}\label{eq:app:ward-contour}
 \left(\Res_{z=\infty}+\Res_{z=1}+\Res_{z=0}\right)
 \left[g(z)\bigl\langle
 \OO_3^\vee(\infty)\,u(z)\,\OO_1(1)\,\OO_2(0)
 \bigr\rangle\,dz\right]=0 .
\end{equation}

Theorem~\ref{b:thm:ward} establishes a one-to-one correspondence between the three-point conformal blocks defined here and intertwining operators of type $\binom{\mathcal U_3}{\mathcal U_1\,\mathcal U_2}$.

\section{Proofs of the BRST cohomology vanishing theorem and character formula}\label{app:brst-cohomology}

We prove Theorem~\ref{a:thm:main} and Corollary~\ref{a:cor:graded-character}. We write \(Q=Q_{\mathrm B}^{(m)}\) for the BRST differential on \(C_m\). For non-dominant magnetic charges, we construct a contracting homotopy. For dominant magnetic charges, we introduce a filtration on finite-dimensional subcomplexes and compute the BRST cohomology using a spectral sequence. We then obtain the character by counting the modes that survive the BRST reduction.

For related results on Drinfeld--Sokolov reduction, see \cite{AF,Ara}.

\subsection{Magnetic charge and the shifted vacuum}\label{a:sec:ghost}

We choose a nondegenerate invariant symmetric bilinear form \(I\) on \(\g\) to identify \(\g\) with \(\g^*\). By Definition~\ref{def:principal-ds}, we have \(I(\n,-)=\mathfrak p\) and \(\chi(I(x,-))=I(f,x)\) for \(x\in\n\).

\proofstep{Non-dominant magnetic charges}
Suppose that \(m\notin\Lambda_+\). Choose a simple root \(\alpha_i\) with \(\alpha_i(m)<0\) and \(x_i\in\g_{-\alpha_i}\) with \(I(f_i,x_i)=1\). For \(X_a=I(x_i,-)\), equations \eqref{a:eq:flow} and \eqref{a:eq:Qm} give
\begin{equation}\label{eq:v42:antighost-anticommutator}
 \{Q,b_{a,(-1)}\}=A-1,\qquad
 A=I(x_i,\phi[-1-\alpha_i(m)])-\sum_{b,c}f_{ab}{}^c(\norm{c^b b_c})_{(-1)}.
\end{equation}
The affine mode in \(A\) annihilates the vacuum since its mode index is nonnegative. By \eqref{a:eq:s} and \eqref{eq:framework:d09}, it commutes with the \(\g^*\)-modes and matter modes, while its commutator with a \(\g\)-mode gives a \(\g^*\)-mode and possibly a scalar. Its action therefore reduces the number of \(\g\)-modes.

The ghost bilinears in \(A\) replace \(b_\n\) by \(b_{\mathfrak p}\) or \(c^{\mathfrak p}\) by \(c^\n\) when commuted through the creation modes. Each replacement reduces the total number of \(b_\n\) and \(c^{\mathfrak p}\) modes. The remaining action is exterior multiplication by a finite sum of \(c^\n_{(-1)}b_{\mathfrak p,(-1)}\). This multiplication is nilpotent and commutes with the replacement operators.

Since the affine and ghost parts commute, \(A\) is locally nilpotent. Moreover, \(Q^2=0\) and \eqref{eq:v42:antighost-anticommutator} imply \([Q,A]=0\). We can therefore define a contracting homotopy
\begin{equation}\label{eq:reduction:d05}
 \mathsf h=-b_{a,(-1)}\sum_{k\ge0}A^k,\qquad
 Q\mathsf h+\mathsf hQ=(1-A)\sum_{k\ge0}A^k=\id_{C_m}.
\end{equation}
Thus the BRST complex is contractible for non-dominant magnetic charges.

\proofstep{Dominant magnetic charges}
Let \(m\in\Lambda_+\) and \(\ell=m+\mu\). We measure the conformal weights relative to the shifted vacuum \(\vac_m\). For each constraint \(X_a\) in \(\n\) or \(\mathfrak p\) associated with the root \(-\alpha_a\), we define the shifted ghost modes by
\begin{equation}\label{eq:v23:reduction:052}
 C^a(n)=c^a_{(-1-\alpha_a(m)-n)},\qquad B_a(n)=b_{a,(\alpha_a(m)+n)},\qquad
 \{B_a(n),C^b(k)\}=\delta_a^b\delta_{n,k}.
\end{equation}
In the shifted vacuum \eqref{a:eq:filled}, the occupied modes \(c^a_{(-i)}\), with \(1\le i\le\alpha_a(m)\), can be removed by \(b_{a,(i-1)}\). The roles of the creation and annihilation modes are exchanged for these pairs. Thus the ghost creation modes with respect to \(\vac_m\) are \(C^a(n)\) for \(n\ge0\) and \(B_a(-r)\) for \(r\ge1\).

Let \(p\) and \(q\) denote the numbers of ghost and antighost creation modes, respectively. We use the relative cochain degree \(h=p-q\). The original ghost number is
\begin{equation}\label{a:eq:degree}
 g_m+p-q,\qquad g_m=2\sum_{\alpha>0}\alpha(m)=4\rho(m)\in2\Z .
\end{equation}

In terms of the affine modes before spectral flow, we define
\begin{equation}\label{eq:b:translate}
 J_X[n]=X[n],\qquad P_X[n]=I(X,\phi[n])-\sum_i I(f_i,X)\delta_{n,-1-\alpha_i(m)}
 \quad(X\in\g).
\end{equation}
Let \(\chi_m\) denote the scalar subtracted in \eqref{eq:b:translate}, which vanishes for the \(J\)-modes, and set \(Y_a[n]=X_a[n]-\chi_m(X_a[n])\).

Under spectral flow \eqref{a:eq:flow}, the constraint mode index is shifted by \(-\alpha_a(m)\). Since \(B(m,X_a)=0\), the BRST differential \eqref{a:eq:Qm} takes the form
\begin{equation}\label{a:eq:cubic}
 Q=\sum_{a,n} C^a(n)Y_a[n]
 -\tfrac12\sum_{a,b,c,i,j} f_{ab}{}^c\norm{C^a(i)C^b(j)B_c(i+j)} .
\end{equation}
Here \(n,i,j\in\Z\). If \(f_{ab}{}^c\ne0\), then \(\alpha_c=\alpha_a+\alpha_b\) and hence \(c\ne a,b\). Changing the normal ordering to that with respect to \(\vac_m\) therefore introduces no contraction terms.

Every cubic term in \eqref{a:eq:cubic} contains both a creation mode and an annihilation mode. In the linear term, \(C^a(n)\) annihilates \(\vac_m\) for \(n<0\), while \(Y_a[n]\) annihilates it for \(n\ge0\). We thus obtain \(Q\vac_m=0\).

We construct a PBW basis by ordering the creation modes as follows:
\begin{itemize}
 \item Antighost modes.
 \item Ghost modes.
 \item Negative constraint modes \(Y_a[-r]\).
 \item Complementary modes, consisting of the \(J\)- and \(P\)-modes associated with the Cartan and positive root spaces, and all matter modes.
\end{itemize}
We fix an ordered basis of weight vectors in each group. The scalar shift in \eqref{eq:b:translate} is an invertible change of basis, since subtracting a scalar from a mode only introduces terms with fewer creation modes. It also preserves the conformal grading since \(1+\alpha_i(m)-\alpha_i(\ell)=0\).

Let \(\tau_m:C_m\to\C\) denote the coefficient of \(\vac_m\) in this PBW basis.

\begin{lemma}[The vacuum class]\label{a:lem:tau}
The shifted vacuum represents a nonzero BRST cohomology class.
\end{lemma}
\begin{proof}
The commutators between constraint modes have no central terms and no simple-root components. Thus \(\chi_m\) extends multiplicatively to products \(u\) of the original negative constraint modes.

For an ordered PBW monomial \(w\) in the complementary modes, we have
\begin{equation}\label{a:eq:tau}
 \begin{aligned}
 \tau_m(uw\vac_m)&=\chi_m(u)\delta_{w,1},\\
 \tau_m&=0\quad\text{if }p+q>0,\\
 \tau_m Q&=0,\qquad \tau_m(\vac_m)=1 .
 \end{aligned}
\end{equation}
The first two identities follow from the definition of \(\tau_m\). To prove \(\tau_m Q=0\), note that every nonzero contribution from the cubic terms contains at least one ghost or antighost creation mode.

The only linear term that can remove all ghost and antighost modes is one that removes a single antighost from a state containing no other ghost or antighost modes. This term multiplies the state by \(Y_a[-r]\) from the left. When we put the negative constraint modes in PBW order, at least one negative constraint mode remains.

Hence \(\tau_m Q=0\). Since \(\tau_m(\vac_m)=1\), the shifted vacuum cannot be BRST-exact. This proves \eqref{a:eq:main} without assuming that \(\vac_m\) has the lowest conformal weight.
\end{proof}

\subsection{A finite filtration and the negative constraints}\label{a:sec:filtration}

\proofstep{Filtration}
The weight spaces of \(C_m\) are not necessarily finite-dimensional. For example, at \(m=0\), all powers of \(J_x[-1]\), with \(0\ne x\in\g_{-\alpha_i}\), have weight zero.

We therefore introduce a depth for each mode. We assign depth \(-n\) to the affine modes of index \(n\) and to \(B_a(n)\), and depth \(n\) to \(C^a(n)\). Each \(P\)-mode defined in \eqref{eq:b:translate} is counted as a single mode, including the scalar shift. The depth of a PBW monomial is the sum of the depths of its creation modes, with the depth of \(\vac_m\) set to zero.

Let \(K_{s,D}\) be the subspace of \(C_m\) spanned by the PBW monomials of conformal weight \(s\) and depth at most \(D\).

By \eqref{eq:v39:brst-conformal-grading}, \(Q\) preserves the conformal weight. The total depth of each term in \eqref{a:eq:cubic} is zero. Reordering the modes preserves the depth, except when the character terms appear, in which case the depth decreases.

On a state of depth at most \(D\), ghost annihilation modes can remove at most \(D\) units of depth, and affine modes of index greater than \(D\) annihilate the state. Hence only mode indices of absolute value at most \(D\) contribute to \eqref{a:eq:cubic}. In particular, \(K_{s,D}\) is a BRST subcomplex.

We now assign a degree \(d\) to each mode by
\begin{equation}\label{eq:b:filtration}
 \begin{aligned}
 d(J)=d(B_\n)=d(C^{\mathfrak p})&=1, \\
 d(P)=d(B_{\mathfrak p})=d(C^\n)&=-1, \\
 d(\psi)&=0.
 \end{aligned}
\end{equation}
The degree of a PBW monomial is the sum of the degrees of its creation modes, with \(d(\vac_m)=0\). We define \(F_kK_{s,D}\) as the subspace spanned by the PBW monomials of degree \(d\le k\).

The only creation modes of depth zero are the \(2|\Delta_+|\) ghost modes \(C^a(0)\), each of which can occur at most once. All other creation modes have positive integral depth. Thus each PBW monomial in \(K_{s,D}\) contains at most \(D+2|\Delta_+|\) creation modes. Since there are only finitely many modes of depth at most \(D\), the space \(K_{s,D}\) is finite-dimensional. Moreover,
\begin{equation}\label{eq:b:degree-bound}
 |d|\le D+2|\Delta_+|.
\end{equation}

The linear and cubic terms of \(Q\) have degrees zero and minus one, respectively. Ghost contractions preserve \(d\). The commutators \([J,P]\) and \(\{\psi,\psi\}\) have total input degree zero and give \(P\)-modes of degree \(-1\) and scalar terms of degree zero. All other nonzero affine brackets lower \(d\) by \eqref{a:eq:s} and \eqref{eq:framework:d09}.

Consequently, \(Q\) preserves the filtration:
\begin{equation}\label{eq:b:filtered-differential}
 QF_kK_{s,D}\subseteq F_kK_{s,D}.
\end{equation}
Let \(Q_0=\gr^F Q\) be the induced differential on the associated graded complex. Setting \(F^i=F_{-i}\), we obtain the spectral sequence \cite[Theorem~5.5.1]{Weibel}
\begin{equation}\label{eq:b:spectral}
 \begin{aligned}
 E_1^{-k,h+k}&=H^h(\gr_k^F K_{s,D},Q_0), \\
 E_\infty^{-k,h+k}&=\gr_k^F H^h(K_{s,D},Q).
 \end{aligned}
\end{equation}
This spectral sequence converges because the filtration is finite, and is compatible with the inclusions \(K_{s,D}\subseteq K_{s,D'}\) for \(D\le D'\).

\proofstep{Negative constraint modes and antighosts}
Before restricting to \(K_{s,D}\), we represent the ordered PBW monomials by monomials in formal variables. In particular, we denote the variables corresponding to the creation modes \(Y_a[-r]\), \(B_a(-r)\) and \(C^a(n)\) by \(u_{a,r}\), \(\theta_{a,r}\) and \(\gamma_{a,n}\), respectively.

The even creation modes are represented by polynomial variables and the odd creation modes by exterior variables. This is an identification of vector spaces, not of algebras, since the original commutation and anticommutation relations may contain scalar terms.

Only the terms of \(Q\) that preserve \(d\) contribute to \(Q_0\). In particular, the cubic ghost terms do not contribute.

By \eqref{eq:v23:reduction:052}, \(C^a(-r)\) acts as the left derivative with respect to \(\theta_{a,r}\). The corresponding negative constraint mode \(Y_a[-r]\) acts by multiplication by \(u_{a,r}\), since reordering the negative constraint modes only produces terms of lower degree \(d\).

For \(n\ge0\), \(C^a(n)\) acts by exterior multiplication by \(\gamma_{a,n}\), while \(Y_a[n]\) annihilates the shifted vacuum. When we commute \(Y_a[n]\) through the creation modes, only the scalar terms in its commutators with the complementary even modes preserve \(d\). Each such term removes one creation mode. We denote the resulting constant-coefficient differential operator by \(D_{a,n}\).

We therefore obtain
\begin{equation}\label{eq:b:leading}
 Q_0=\sum_{a,\,r\ge1}u_{a,r}\frac{\partial}{\partial\theta_{a,r}}
       +\sum_{a,\,n\ge0}\gamma_{a,n}D_{a,n}.
\end{equation}
Both terms preserve \(\gr^F K_{s,D}\). They anticommute because they are odd operators acting on disjoint sets of variables.

Let \(N_-\) be the operator counting the total number of \(u\) and \(\theta\) factors. We have
\begin{equation}\label{eq:b:koszul}
 \begin{aligned}
 \left\{Q_0,\sum_{a,\,r\ge1}\theta_{a,r}\frac{\partial}{\partial u_{a,r}}\right\}
 &=\sum_{a,\,r\ge1}\left(u_{a,r}\frac{\partial}{\partial u_{a,r}}
 +\theta_{a,r}\frac{\partial}{\partial\theta_{a,r}}\right) \\
 &=N_-.
 \end{aligned}
\end{equation}
Replacing \(u_{a,r}\) by \(\theta_{a,r}\) preserves the depth \(r\), the conformal weight \(r-\alpha_a(\ell)\), and the degree \(d\).

Moreover, \(Q_0\) preserves \(N_-\). On each eigenspace with eigenvalue \(N>0\), equation \eqref{eq:b:koszul} gives a contracting homotopy \(N^{-1}\sum_{a,r\ge1}\theta_{a,r}\partial_{u_{a,r}}\). Thus only the subspace with \(N_-=0\) contributes to the cohomology of \(Q_0\), for any depth bound \(D\).

\proofstep{Choosing the depth bound}
We now consider the PBW monomials containing neither the negative constraint modes nor the antighost modes, namely those with \(N_-=0\).

By \eqref{eq:v23:framework:027}, \eqref{eq:v25:relative-mode} and \eqref{eq:v23:reduction:052}, the conformal weights of the remaining creation modes are
\begin{equation}\label{eq:reduction:d14}
 \begin{array}{ll}
 \text{Cartan modes:}&r, \\
 \text{Positive-root modes:}&r+\alpha(\ell), \\
 \text{Ghost modes:}&n+\alpha(\ell), \\
 \text{Matter modes:}&r+\lambda(\ell),
 \end{array}
\end{equation}
where \(r\ge1\), \(n\ge0\), \(\alpha\in\Delta_+\) and \(\lambda\) is a weight of \(M\).

The first three types of modes have positive conformal weights. Only finitely many matter modes have nonpositive weights, and each of them can occur at most once in a PBW monomial.

Let \(s_*\) be the sum of all negative weights of the matter creation modes, counted with multiplicities. This gives a lower bound for the conformal weights of the PBW monomials with \(N_-=0\).

For a monomial of weight \(s\), the sum of the positive weights is at most \(s-s_*\). Since \(2\mu\in Q^\vee\), each positive weight is at least \(1/2\). Moreover, only finitely many creation modes have weights below any fixed bound.

It follows that there are only finitely many PBW monomials of weight \(s\) with \(N_-=0\), even without imposing a depth bound. Let \(D_s\) be the maximum depth of these monomials, or zero if there are none.

For \(D\ge D_s\), the subspace \(K_{s,D}\) therefore contains all the PBW monomials of weight \(s\) with \(N_-=0\). We use this depth bound in the remaining calculation of the BRST cohomology.

\subsection{The remaining pairs and the character}\label{a:sec:linear}

To compute the cohomology of the second term in \eqref{eq:b:leading}, we introduce \(F(t)=\operatorname{Ad}(t^m)f=\sum_i t^{\alpha_i(m)}f_i\).

\begin{lemma}[Principal decomposition]\label{a:lem:principal}
The map
\begin{equation}\label{a:eq:principal}
 \begin{aligned}
 \n[t]&\longrightarrow(\h\oplus\n)[t], \\
 Z&\longmapsto Z'+[F(t),Z]
 \end{aligned}
\end{equation}
is injective. The centralizer of \(F(t)\) in \(\g\otimes\C(t)\) has dimension \(\dim\h\) over \(\C(t)\), and its intersection with \(\n\otimes\C(t)\) is zero.
\end{lemma}
\begin{proof}
For a torus, both statements are immediate. Otherwise, we use the principal \(\mathfrak{sl}_2\)-triple \((f,2\mu,f_-)\) in the semisimple part of \(\g\) \cite{Kostant}.

Writing \(2\mu=\sum_i b_i\alpha_i^\vee\), we take \(f_-=\sum_i b_i y_i\), where \(y_i\in\g_{-\alpha_i}\) satisfies \([f_i,y_j]=\delta_{ij}\alpha_i^\vee\).

In each irreducible representation of the principal \(\mathfrak{sl}_2\), the heights with respect to \(\mu\) are consecutive integers symmetric about zero. The operator \(\ad f\) raises the height by one and is injective on the negative-height subspaces.

Let \(\g_j\) be the subspace of height \(j\) in \([\g,\g]\), and set \(D_j=\g_j\cap\ker\ad f_-\). The decomposition into irreducible representations gives
\begin{equation}\label{eq:b:complement}
 \begin{aligned}
 \g_{-j}&=[f,\g_{-j-1}]\oplus D_{-j}\qquad(j\ge0), \\
 D_0&=0.
 \end{aligned}
\end{equation}
The last equality follows from the fact that the simple coroots span \(\g_0=[f,\g_{-1}]\).

Each irreducible representation contains a one-dimensional highest-weight subspace and a one-dimensional height-zero subspace. The same holds for each central direction of \(\g\), on which the principal \(\mathfrak{sl}_2\) acts trivially. Thus \(\dim\ker\ad f=\dim\h\).

Since conjugation by \(t^m\) preserves the heights, the same statements hold for \(F(t)\) over \(\C(t)\). In particular, its centralizer has dimension \(\dim\h\) and contains no nonzero elements of negative height.

To prove injectivity of \eqref{a:eq:principal}, let \(Z\in\n[t]\) be nonzero and let \(Z_{-a}\) be its nonzero component of highest height \(-a\). Differentiation with respect to \(t\) preserves the height, whereas \(\ad F(t)\) raises it by one. Hence the height-\((1-a)\) component of \(Z'+[F(t),Z]\) is \([F(t),Z_{-a}]\), which is nonzero.

Since \(m\) is dominant, \(F(t)\) is polynomial in \(t\). The resulting expression belongs to \((\h\oplus\n)[t]\). This proves the lemma.
\end{proof}

\proofstep{The remaining BRST pairs}
We now compute the differential operators \(D_{a,n}\) appearing in \eqref{eq:b:leading}.

For \(x\in\g_{-\alpha}\) and \(n\ge0\), \(J_x[n]\) gives a derivative with respect to the \(P\)-variables, while \(P_x[n]\) gives a derivative with respect to the \(J\)-variables.

Let \(y\) belong to the Cartan subalgebra or a positive root space, and let \(r\ge1\). By \eqref{eq:framework:d09} and \eqref{eq:b:translate}, the scalar terms in both \([J_x[n],P_y[-r]]\) and \([P_x[n],J_y[-r]]\) are given by
\begin{equation}\label{a:eq:entry}
 \begin{aligned}
 &nI(x,y)\delta_{r,n}+\sum_i I(f_i,[x,y])\delta_{r,n+1+\alpha_i(m)} \\
 &\qquad=I\bigl([t^{r-1}](Z'+[F(t),Z]),y\bigr),
 \end{aligned}
\end{equation}
where \(Z=xt^n\) and \([t^{r-1}]\) denotes the coefficient of \(t^{r-1}\).

The pairing \(I\) between \(\h\oplus\n\) and the Cartan and positive root spaces is nondegenerate. Thus a linear relation among the derivatives in either family would give a polynomial \(Z\) satisfying \(Z'+[F(t),Z]=0\). By Lemma~\ref{a:lem:principal}, \(Z=0\), so the derivatives are linearly independent.

Let \(\beta\) be the weight of \(y\), with \(\beta=0\) for the Cartan subalgebra. The first term in \eqref{a:eq:entry} can be nonzero only if \(\beta=\alpha\) and \(r=n\). Similarly, the \(i\)-th term of the sum can be nonzero only if \(\beta=\alpha-\alpha_i\) and \(r=n+1+\alpha_i(m)\).

In both cases, we have \(r+\beta(\ell)=n+\alpha(\ell)\), since \(\alpha_i(\ell)=1+\alpha_i(m)\). Hence the linear independence holds separately at each conformal weight, even when different roots give the same value of \(\alpha(\ell)\).

At each positive integral weight \(E\), the numbers of variables and independent derivatives in each of the two families are
\begin{equation}\label{eq:b:variable-counts}
 \begin{aligned}
 \text{Number of variables}&=\dim\h+\#\{\alpha\in\Delta_+\mid\alpha(\ell)<E\}, \\
 \text{Number of derivatives}&=\#\{\alpha\in\Delta_+\mid\alpha(\ell)\le E\}.
 \end{aligned}
\end{equation}
For each family and each conformal weight, we choose linear coordinates \(z_i\) in which the independent derivatives become \(\partial/\partial z_i\). This change of coordinates is made before imposing the depth bound. Each \(z_i\) has the same conformal weight and degree \(d\) as the corresponding ghost variable \(\gamma_i\), by \eqref{eq:b:filtration}.

On the subspace \(N_-=0\), equation \eqref{eq:b:leading} then reduces to the polynomial de Rham differential
\begin{equation}\label{eq:b:derham}
 \begin{aligned}
 Q_0&=\sum_i\gamma_i\frac{\partial}{\partial z_i}, \\
 \left\{Q_0,\sum_i z_i\frac{\partial}{\partial\gamma_i}\right\}
 &=\sum_i\left(z_i\frac{\partial}{\partial z_i}+\gamma_i\frac{\partial}{\partial\gamma_i}\right).
 \end{aligned}
\end{equation}
The operator on the right counts the total number of \(z_i\) and \(\gamma_i\) factors. Dividing \(\sum_i z_i\partial/\partial\gamma_i\) by each positive eigenvalue gives a contracting homotopy. Thus the paired variables \(z_i\) and \(\gamma_i\) do not contribute to the cohomology of \(Q_0\).

The change of coordinates and the contracting homotopy preserve the conformal weight and degree \(d\), but they need not preserve the depth. This does not cause a problem for \(D\ge D_s\), since \(K_{s,D}\) then contains the entire subspace of weight \(s\) with \(N_-=0\).

Subtracting the two numbers in \eqref{eq:b:variable-counts}, we find that \(\dim\h-a_E\) bosonic variables remain in each family at weight \(E\), where \(a_E=\#\{\alpha\in\Delta_+\mid\alpha(\ell)=E\}\). All ordered matter monomials also survive in the cohomology of \(Q_0\).

\begin{proof}[Completion of the proofs]
For \(D\ge D_s\), all ghosts and antighosts have been removed by the two contracting homotopies. The first page \(E_1\) of the spectral sequence \eqref{eq:b:spectral} is therefore concentrated in the relative cochain degree \(h=0\).

Since all higher differentials increase the total cochain degree by one, they vanish. Hence \(E_1=E_\infty\).

We next consider the inclusion \(K_{s,D}\subseteq K_{s,D'}\) for \(D'\ge D\ge D_s\). Both spaces are spanned by subsets of the same PBW basis, so the filtration on \(K_{s,D}\) is the restriction of that on \(K_{s,D'}\). We therefore obtain an inclusion of the associated graded complexes.

On the subspace \(N_-=0\), this inclusion is the identity, while the subspaces with \(N_->0\) are contractible with respect to \(Q_0\) on both sides. Consequently, the inclusion induces an isomorphism on \(E_1\), and hence on \(E_\infty\).

By \eqref{eq:b:spectral}, the inclusion induces an isomorphism on each graded piece of the BRST cohomology. Since the filtrations are finite, it also induces an isomorphism on the BRST cohomology itself.

Every state of conformal weight \(s\) belongs to some \(K_{s,D}\). Thus \(C_m[s]=\bigcup_D K_{s,D}\), and the exactness of filtered unions allows us to compute the BRST cohomology of \(C_m[s]\) from these finite-dimensional subcomplexes.

Taking the direct sum over all conformal weights and restoring the original ghost number according to \eqref{a:eq:degree}, we conclude that the BRST cohomology is concentrated in ghost degree \(g_m=4\rho(m)\). This proves \eqref{eq:main:vanishing-other-degrees}. The nonvanishing of the shifted vacuum class was established in Lemma~\ref{a:lem:tau}, which completes the proof of Theorem~\ref{a:thm:main}.

It remains to compute the character. All the preceding steps preserve the parity of the number of matter modes, since reordering can remove matter modes only in pairs. Moreover, the surviving ghost number \(g_m\) is even.

The dimensions of the graded pieces of the BRST cohomology are determined by \(E_1=E_\infty\). In particular, the weight spaces are finite-dimensional and their conformal weights are bounded below by \(s_*\).

Each of the surviving bosonic variables of weight \(E\) contributes a factor \((1-q^E)^{-1}\) to the character. Each matter mode contributes a factor \(1+q^{r+\lambda(\ell)}\), since it can occur at most once in a PBW monomial.

We thus obtain the ordinary character
\begin{equation}\label{eq:b:character}
 \begin{aligned}
 \sum_s\dim(\HH_m)_s q^s={}&\prod_{E\ge1}(1-q^E)^{-2(\dim\h-a_E)} \\
 &\times\prod_{\lambda\in\wt(M)}\prod_{r\ge1}
  (1+q^{r+\lambda(\ell)})^{\dim M_\lambda}.
 \end{aligned}
\end{equation}
where \(\lambda\) runs over the distinct weights of \(M\). This completes the proof of Corollary~\ref{a:cor:graded-character}.
\end{proof}

\section{Intertwining operators and three-point conformal blocks}\label{app:threepoint}

\subsection{Proof of Theorem~\ref{b:thm:ward}}\label{app:threepoint:proof}

\begin{proof}
Under the assumptions of Section~\ref{sec:threepoint-ward}, write
\(Y_i=\mathsf Y_{\mathcal U_i}\). Let
\begin{equation}\label{eq:threepoint:external-proof-states}
 f\in\mathcal U_3^\vee,\qquad a\in\mathcal U_1,\qquad b\in\mathcal U_2
\end{equation}
be the states inserted at \(\infty,1,0\), respectively, of definite
conformal weight and parity.

We first construct an even intertwining operator from an even three-point
conformal block \(\Phi\in\Q_S^\vee\). We write
\begin{equation}\label{eq:threepoint:phi-notation}
 \Phi(f,a,b)\coloneqq\Phi(f\otimes a\otimes b).
\end{equation}
Define
\begin{equation}\label{eq:threepoint:reconstruct-output}
 \begin{aligned}
 I(a,z)b&=\sum_t z^{t-\wt(a)-\wt(b)}c_t,\\
 f(c_t)&=\Phi(f,a,b),\qquad \wt(f)=t.
 \end{aligned}
\end{equation}
Since each weight space is finite-dimensional, these matrix elements
determine a unique state \(c_t\in\mathcal U_3^{(t)}\) of parity
\(|a|+|b|\). The lower bound on the conformal weights of
\(\mathcal U_3\) ensures lower truncation of \(I(a,z)b\).
The evaluation at \(z=1\) gives \((c_t)_t\) in the weight completion,
as in Definition~\ref{def:app:dual}.

\proofstep{Ward identities}
We first show that the Ward identities for the generators in \(S\)
imply the intertwining operator Jacobi identity for these generators.

Fix \(u\in S\) of conformal weight \(h\) and parity \(p\).
To derive relations among the modes of \(u\), we apply the Ward identities
\eqref{eq:app:ward} with the rational functions
\begin{equation}\label{eq:threepoint:proof-rational-tests}
 g(x)=x^j(x-1)^k,\qquad j,k\in\Z.
\end{equation}
Any rational function with poles only at \(0,1,\infty\) is a linear combination of these functions.

At \(x=0,1,\infty\), we expand \(g(x)\) in the local coordinates
\(y=x,x-1,1/x\), respectively:
\begin{equation}\label{eq:threepoint:proof-test-infinity}
 \begin{aligned}
 g(y)&=\sum_{i\ge0}(-1)^{k-i}\binom ki y^{j+i},\\
 g(1+y)&=\sum_{i\ge0}\binom ji y^{k+i},\\
 g(1/y)&=\sum_{i\ge0}(-1)^i\binom ki y^{-j-k+i}.
 \end{aligned}
\end{equation}
At infinity, the phases from the coordinate transformation
\eqref{eq:app:differential} and the action on the dual module
\eqref{eq:app:transpose} combine to give
\begin{equation}\label{eq:threepoint:proof-infinity-phases}
 -e^{-\pi\mathrm i h}e^{\pi\mathrm i h}=-1,
\end{equation}
also for half-integral \(h\). Substituting these expansions into the Ward
identity \eqref{eq:app:ward} and multiplying by \(-(-1)^{p|f|}\), we obtain
\begin{equation}\label{eq:ward-residue-binomial-expansion}
 \begin{aligned}
 &\sum_{i\ge0}(-1)^i\binom ki\Phi(f\circ u_{(j+k-i)},a,b)\\
 &\quad-(-1)^{p|a|}\sum_{i\ge0}(-1)^{k-i}\binom ki
             \Phi(f,a,u_{(j+i)}b)\\
 &=\sum_{i\ge0}\binom ji\Phi(f,u_{(k+i)}a,b).
 \end{aligned}
\end{equation}
Here \(f\circ u_{(n)}\) denotes the linear functional defined by
\((f\circ u_{(n)})(v)=f(u_{(n)}v)\).

All three sums are finite. In the first sum, the conformal weight of the
dual state, whenever it is nonzero, is
\begin{equation}\label{eq:threepoint:proof-dual-weight}
 \wt(f\circ u_{(j+k-i)})=\wt(f)-h+1+j+k-i.
\end{equation}
For sufficiently large \(i\), this falls below the lower bound on
conformal weights. The other two sums terminate by mode truncation.

We now show that \eqref{eq:ward-residue-binomial-expansion}, for all
\(f,b\), is equivalent to
\begin{equation}\label{b:eq:ward}
 \begin{aligned}
 \Res_{x=0}\Big\{&\iota_{x,z}x^j(x-z)^kY_3(u,x)I(a,z)\\
 &-(-1)^{p|a|}\iota_{z,x}x^j(x-z)^kI(a,z)Y_2(u,x)\Big\}\\
 &=\Res_{v=0}(z+v)^jv^kI(Y_1(u,v)a,z).
 \end{aligned}
\end{equation}
Applying \eqref{b:eq:ward} to \(b\) and pairing with \(f\), we expand the
three terms in powers of \(z/x\), \(x/z\) and \(v/z\), respectively.
By \eqref{eq:threepoint:reconstruct-output} and the conformal weight
shift \(h-1-n\) of the mode \(u_{(n)}\), each term of
\eqref{eq:ward-residue-binomial-expansion} is multiplied by the same factor
\begin{equation}\label{eq:threepoint:proof-common-weight}
 z^{\wt(f)-\wt(a)-\wt(b)+j+k+1-h}.
\end{equation}
Since the restricted dual separates states in each conformal weight
space, \eqref{eq:ward-residue-binomial-expansion} and
\eqref{b:eq:ward} are equivalent.

On the other hand, setting \((z_1,z_2,z_0)=(x,z,v)\) and applying
\begin{equation}\label{eq:threepoint:proof-jacobi-residue}
 \Res_{x=0}\Res_{v=0} x^jv^k
\end{equation}
to both sides of the Jacobi identity \eqref{eq:app:jacobi} gives
\eqref{b:eq:ward}. The formal delta function on the right-hand side
replaces \(x^j\) by \((z+v)^j\), expanded in powers of \(v/z\).
Since \(j,k\) range over all integers, \eqref{b:eq:ward} is equivalent
to the Jacobi identity for every \(u\in S\).

\proofstep{Extension to \(W\)}
To extend the Jacobi identity from the generators in \(S\) to all states
in \(W\), we use Li's construction of vertex superalgebras from
mutually local fields.

By Definition~\ref{def:app:module}, the conformal weights of each module
lie in finitely many translates of \(\Z_{\ge0}\). Hence the powers of
\(z\) in \eqref{eq:threepoint:reconstruct-output} lie in finitely many
cosets \(\theta+\Z\).
Let \(I_\theta(a,z)\) be the part of \(I(a,z)\) containing powers in
\(\theta+\Z\). Since \eqref{b:eq:ward} shifts these powers only by
integers, it holds for each \(I_\theta\) separately.

To apply Li's construction, we define fields with integral Laurent
powers on \(M=\mathcal U_2\oplus\mathcal U_3\):
\begin{equation}\label{eq:threepoint:field-matrices}
 \begin{aligned}
 U_u(z)&=\begin{pmatrix}Y_2(u,z)&0\\0&Y_3(u,z)\end{pmatrix},\\[4pt]
 D_{\theta,a}(z)&=\begin{pmatrix}0&0\\
                         z^{-\theta}I_\theta(a,z)&0\end{pmatrix}.
 \end{aligned}
\end{equation}
Both fields satisfy lower truncation. The fields \(U_u(z)\) are mutually
local by the module Jacobi identity. From \eqref{eq:threepoint:field-matrices},
we also have
\begin{equation}\label{eq:threepoint:proof-off-diagonal-product}
 D_{\theta,a}(x)D_{\theta',a'}(z)=0.
\end{equation}
It remains to check locality between \(U_u\) and \(D_{\theta,a}\) for
\(u\in S\). Choose a nonnegative integer \(N\) such that \(u_{(r)}a=0\)
for all \(r\ge N\). Setting \(k=N\) in \eqref{b:eq:ward}, the
right-hand side vanishes, and the two expansions of the polynomial
\((x-z)^N\) coincide. Since \(j\) ranges over all integers, we obtain
\begin{equation}\label{eq:threepoint:proof-mixed-locality}
 (x-z)^N[U_u(x),D_{\theta,a}(z)\}=0.
\end{equation}
The bound \(N\) depends only on \(u\) and \(a\), and is independent of
the state on which the fields act.

By Li's construction~\cite[Theorem~3.2.10 and Corollary~3.2.11]{LiLocal},
the fields \(U_u\) for \(u\in S\), the fields \(D_{\theta,a}\) and
the identity generate a vertex superalgebra \(A\).
The space \(M\) is an \(A\)-module with the vertex operators
\begin{equation}\label{eq:threepoint:proof-evaluation-action}
 Y_M(F,x)=F(x),\qquad F\in A.
\end{equation}
Li's construction does not require a common translation operator on \(M\).

From the module structures on \(\mathcal U_2\) and \(\mathcal U_3\),
we have \(U_{\vac}=\id_M\) and
\begin{equation}\label{eq:threepoint:neutral-products}
 (U_u)_{(n)}U_w=U_{u_{(n)}w},
 \qquad u,w\in W,\quad n\in\Z.
\end{equation}
Since \(S\) generates \(W\), the map \(U\colon W\to A\) is a vertex
superalgebra homomorphism. Thus \(A\) is a \(W\)-module with the
action \(Y_A(U_u,v)\). The map \(U\) need not be injective.

We now show that \(a\mapsto D_{\theta,a}\) is a \(W\)-module homomorphism.
Setting \(j=0\) in \eqref{b:eq:ward}, we obtain
\begin{equation}\label{eq:threepoint:d04}
 (U_u)_{(k)}D_{\theta,a}=D_{\theta,u_{(k)}a},
 \qquad u\in S,\quad k\in\Z.
\end{equation}
For states \(u,w\) of definite parity, the module Jacobi identity gives
\begin{equation}\label{eq:threepoint:proof-mode-products}
 \begin{aligned}
 (u_{(n)}w)_{(m)}
 &=\sum_{i\ge0}(-1)^i\binom ni\Big(
 u_{(n-i)}w_{(m+i)}\\
 &\qquad-(-1)^{n+|u||w|}w_{(m+n-i)}u_{(i)}
 \Big).
 \end{aligned}
\end{equation}
The sums are finite on each state by mode truncation.
Applying \eqref{eq:threepoint:proof-mode-products} on both
\(\mathcal U_1\) and \(A\), we see that if \eqref{eq:threepoint:d04}
holds for \(u\) and \(w\), it also holds for \(u_{(n)}w\).
Since \eqref{eq:threepoint:d04} holds for the vacuum and \(S\),
it holds for all \(u\in W\).

Summing \eqref{eq:threepoint:d04} over the modes gives
\begin{equation}\label{eq:threepoint:closure-under-products}
 Y_M\bigl(Y_A(U_u,v)D_{\theta,a},z\bigr)
 =D_{\theta,Y_1(u,v)a}(z).
\end{equation}
We now apply the module Jacobi identity on \(M\) to \(U_u\) and
\(D_{\theta,a}\). By \eqref{eq:threepoint:field-matrices} and
\eqref{eq:threepoint:closure-under-products}, its matrix component
mapping \(\mathcal U_2\) to \(\mathcal U_3\) is precisely the Jacobi
identity \eqref{eq:app:jacobi} for \(z^{-\theta}I_\theta\), with
the sign \((-1)^{|u||a|}\).
Multiplying by \(z^\theta\) and summing over \(\theta\), we obtain
the Jacobi identity for \(I\) and all \(u\in W\).
Consequently, \eqref{b:eq:ward} also holds for all \(u\in W\).

\proofstep{Translation and the inverse map}
To prove the \(L_{-1}\)-derivative identity, we set \(u=\omega\),
\(j=1\) and \(k=0\) in \eqref{b:eq:ward}. This gives
\begin{equation}\label{eq:threepoint:jacobi-L0}
 \begin{aligned}
 &L_0^{\mathcal U_3}I(a,z)-I(a,z)L_0^{\mathcal U_2}
       -I(L_0a,z)\\
 &\qquad=zI(L_{-1}a,z)=z\partial_z I(a,z),
 \end{aligned}
\end{equation}
where the last equality follows from \eqref{eq:threepoint:reconstruct-output}.
This proves \eqref{eq:app:derivative}.
Setting \(u=\omega\) and \(j=k=0\) in \eqref{b:eq:ward},
we also obtain translation covariance,
\begin{equation}\label{eq:threepoint:proof-translation}
 L_{-1}^{\mathcal U_3}I(a,z)-I(a,z)L_{-1}^{\mathcal U_2}
 =\partial_z I(a,z).
\end{equation}

Conversely, any even intertwining operator has the form
\eqref{eq:threepoint:reconstruct-output} by \eqref{eq:app:homogeneity}.
By the equivalence between \eqref{eq:ward-residue-binomial-expansion}
and \eqref{b:eq:ward}, its matrix elements at \(z=1\) satisfy the
Ward identities. Since these matrix elements uniquely determine
the states \(c_t\) in \eqref{eq:threepoint:reconstruct-output},
the two constructions are inverse to each other.

\proofstep{Parity}
We extend the correspondence to intertwining operators of parity
\(q\in\{0,1\}\).

Let \(\pi^q\colon\mathcal U_3\to\Pi^q\mathcal U_3\) be the parity
shift map. We use the signed module action and define the map
\(T_q\colon\mathcal U_3^\vee\to(\Pi^q\mathcal U_3)^\vee\) by
\begin{equation}\label{eq:threepoint:dual-shift-pairing}
 \begin{aligned}
 u_{(n)}\pi^qc&=(-1)^{q|u|}\pi^q u_{(n)}c,\\
 (T_qf)(\pi^qc)&=(-1)^{q|f|}f(c).
 \end{aligned}
\end{equation}
Multiplication by \((-1)^{q|c|}\), where \(|c|\) is the original
parity of \(c\), identifies the signed module action with the
parity shift used in \eqref{a:eq:neutral}.

By \eqref{eq:app:transpose} and \eqref{eq:threepoint:dual-shift-pairing},
the action on the restricted dual satisfies
\begin{equation}\label{eq:threepoint:proof-shift-transpose}
 u_{(n)}T_qf=(-1)^{q|u|}T_q(u_{(n)}f).
\end{equation}
Since \(|T_qf|=|f|+q\), the other two terms in the total residue
\eqref{eq:app:total-residue} acquire the same sign \((-1)^{q|u|}\).
Thus \(T_q\otimes1\otimes1\) identifies the spaces of Ward relations
before and after the parity shift.

For an intertwining operator \(I\) of parity \(q\), the operator
\(\pi^q I\) is even. The corresponding conformal block is given by
\begin{equation}\label{eq:threepoint:proof-shift-evaluation}
 (T_qf)(\pi^q I(a,1)b)=(-1)^{q|f|}f(I(a,1)b).
\end{equation}
This proves \eqref{eq:app:block-evaluation}. Together with
\eqref{eq:threepoint:reconstruct-output}, it gives the matrix-element
formula \eqref{b:eq:phi}, from which the condition for integral
Laurent powers follows.
\end{proof}

\subsection{Strictness of filtered presentations}\label{app:threepoint:strict}
To compute \(\Q_S\), we filter the tensor product in \eqref{eq:app:coinvariants} and consider the leading terms of the Ward relations. Cancellations among these terms may produce further relations of lower filtration degree. Strictness ensures that the graded calculation misses none of these. Under the assumptions of Theorem~\ref{b:thm:survive}, if the three families exhaust the Ward relations, the three-point blocks are given by the dual of the resulting degree-zero space \(H\).

Let \(M=M_{\bar 0}\oplus M_{\bar 1}\) be a super vector space with an increasing, exhaustive, parity-preserving filtration \(F_kM\). Thus
\begin{equation}\label{eq:threepoint:filtration-conditions}
 F_kM\subseteq F_{k+1}M,\qquad
 M=\bigcup_{k\in\Z}F_kM,\qquad
 F_kM=(F_kM\cap M_{\bar 0})\oplus(F_kM\cap M_{\bar 1}).
\end{equation}
We set \(F_kM=0\) for \(k<0\).

Let the images of operators \(R_i\) span the relations on \(M\). Their filtration shifts are \(s_i\geq 0\), meaning \(R_iF_kM\subseteq F_{k+s_i}M\). Write \(\gr_k M\coloneqq F_kM/F_{k-1}M\) and \(\gr M\coloneqq\bigoplus_k\gr_k M\). Each \(R_i\) induces the degree-\(s_i\) map
\begin{equation}\label{eq:threepoint:induced-graded-map}
 \gr R_i\colon \gr_k M\longrightarrow \gr_{k+s_i}M,
 \qquad [v]\longmapsto[R_iv],
\end{equation}
where \(v\in F_kM\). The induced map on \(\gr M\) is zero if \(R_iF_kM\subseteq F_{k+s_i-1}M\) for every \(k\). Define the filtered presentation by
\begin{equation}\label{eq:v60:filtered-presentation}
 E\coloneqq \bigoplus_i M[-s_i],\qquad
 E_k\coloneqq \bigoplus_i F_{k-s_i}M,\qquad
 d\colon E\longrightarrow M,\quad (v_i)\longmapsto\sum_i R_iv_i .
\end{equation}
The shift \([-s_i]\) raises the filtration degree by \(s_i\), so \(d\) preserves the filtration. Each tuple has finite support. Thus \(\operatorname{coker}d=M/\sum_iR_iM\) is the quotient by the original relations, with the quotient filtration. Imposing only their leading terms gives the natural surjection
\begin{equation}\label{eq:v60:graded-quotients}
 \operatorname{coker}(\gr d)\longrightarrow \gr(\operatorname{coker}d).
\end{equation}
If every relation in \(F_kM\) can be written as \(d(v)\) with \(v\in E_k\), that is, if \(d(E_k)=\operatorname{im}d\cap F_kM\) for all \(k\), the presentation is called \emph{strict}. In that case the map is an isomorphism.

\phantomsection\label{b:failure}
\noindent\emph{Example.}
Give \(M=\C[x]\) the filtration by polynomial degree and set \(R_1f=xf\) and \(R_2f=xf+\partial_x f\). The leading part of each operator is multiplication by \(x\), so \(\operatorname{coker}(\gr d)\cong\C\), represented by the class of \(1\). For the original map,
\begin{equation}\label{eq:v60:leading-cancellation}
 d(-x,x)=(x+\partial_x)(x)-x\cdot x=1.
\end{equation}
Since \(\operatorname{im}d\) also contains \(x\C[x]\), the original quotient is zero. Thus the quotient by the leading terms still contains the class of \(1\). To exclude this possibility, we consider relations among the leading operators. A \emph{syzygy} of degree \(k\) is a tuple \((v_i)\) with \(v_i\in\gr_{k-s_i}M\) and \(\sum_i(\gr R_i)v_i=0\), i.e. an element of \(\ker(\gr d)\) in degree \(k\).

\begin{lemma}[Descending relations]\label{b:lem:strict}
Suppose that every syzygy of \(\gr d\) in degree \(k\) has a lift in \(E_k\) whose image under \(d\) lies in \(d(E_{k-1})\). It suffices to check a set that generates the syzygies additively, including all multiples needed for that generation. Then \(d\) is strict and \eqref{eq:v60:graded-quotients} is an isomorphism.
\end{lemma}

\begin{proof}[Proof of Lemma~\ref{b:lem:strict}]
Take \(d(v)\in F_kM\) with \(v\in E_j\), \(j>k\). The degree-\(j\) class of \(v\) is a syzygy. By assumption it has a lift in \(E_j\) whose image under \(d\) belongs to \(d(E_{j-1})\). Subtract the lift from \(v\) and add a lower-degree presentation of its image, obtaining a presentation of \(d(v)\) in \(E_{j-1}\). Iterate to \(E_k\). Thus \(d\) is strict and \eqref{eq:v60:graded-quotients} is an isomorphism.
\end{proof}

When \(\gr M\cong A\otimes N\) and the leading relations remove the free supercommutative factor \(A\), the following lemma ensures that the graded quotient is \(N\). The lifts of the Koszul relations are controlled by the supercommutator \([\,\cdot,\cdot\,\}\) in \eqref{eq:app:supercommutator}.

\begin{lemma}[Koszul strictness]\label{b:lem:koszul}
Let \(\mathcal R\) be a linear space of operators on \(M\) of common parity and shift \(s\in\{0,1\}\), with \(s=0\) for odd operators. Write \(\mathcal RF_kM\) for the span of \(RF_kM\) over \(R\in\mathcal R\). Suppose \(\gr M\cong A\otimes N\), where \(A\) is the free supercommutative algebra on generators \(t_i\) of degree \(s\) and of the parity of \(\mathcal R\), and \(N\) is a graded space. Choose \(R_i\in\mathcal R\), one for each \(t_i\), such that for all \(i,j\), including \(i=j\), and every \(k\geq0\),
\begin{enumerate}
\item[(a)] \(\gr R_i\) acts by multiplication by \(t_i\);
\item[(b)] \([R_i,R_j\}F_kM\subset\mathcal RF_{k+s-1}M\);
\item[(c)] \(\mathcal RF_kM=\sum_i R_iF_kM\).
\end{enumerate}
Then the presentation by the \(R_i\) is strict, \(\mathcal RM=\sum_i R_iM\), and \(n\mapsto 1\otimes n\) induces an isomorphism \(N\cong\gr(M/\mathcal RM)\).
\end{lemma}

\begin{proof}[Proof of Lemma~\ref{b:lem:koszul}]
\proofstep{Syzygies of the leading operators}
Let \(p\) be the parity of the \(t_i\) and introduce free supercommuting variables \(\eta_i\) of parity \(1-p\) and filtration degree \(s\). On \(A\otimes\C[\eta]\otimes N\) the super Koszul differential is \(\delta\coloneqq\sum_i t_i\partial_{\eta_i}\), with left superderivatives. The super Koszul complex is exact in positive homological degrees \cite[Theorem~3.5]{NojaReKoszul}. Tensoring with \(N\) over \(\C\) and taking the directed union over finite sets of variables preserve exactness. Since the differential preserves filtration degree, exactness holds in each filtration degree.

A syzygy \((v_i)\) corresponds to the cycle \(\sum_i\eta_iv_i\) in Koszul degree one (the number of \(\eta\)'s). By exactness it is a boundary from degree two, so the syzygies of each filtration degree are spanned by the coefficients of
\begin{equation}\label{eq:v23:threepoint:002}
\delta(\eta_j\eta_iw)=\eta_it_jw-(-1)^p\eta_jt_iw\quad(i\ne j),\qquad
\delta(\eta_i^2w/2)=\eta_it_iw\quad(p=1),
\end{equation}
where \(w\in A\otimes N\) is of definite filtration degree. The second expression accounts for the square when \(\eta_i\) is even.

\proofstep{Lifts to the filtered presentation}
For a syzygy of filtration degree \(k\) in \eqref{eq:v23:threepoint:002}, lift \(w\) to \(\hat w\in F_{k-2s}M\); there is no nonzero syzygy if \(k<2s\). For the first relation, use \(R_j\hat w\) in entry \(i\) and \(-(-1)^pR_i\hat w\) in entry \(j\). For the second, use \(R_i\hat w\) in entry \(i\). Their images under \(d\) are \([R_i,R_j\}\hat w\) and \(\tfrac12[R_i,R_i\}\hat w\), respectively. By (b), these belong to \(\mathcal RF_{k-s-1}M\). By (c), they have presentations using the selected \(R_l\) with inputs in \(F_{k-s-1}M\), hence in \(E_{k-1}\).

Lemma~\ref{b:lem:strict} now gives strictness, hence \(\gr\sum_iR_iM=\sum_it_i(A\otimes N)\). By (c), \(\mathcal RM=\sum_iR_iM\). The graded quotient is \((A\otimes N)/\sum_it_i(A\otimes N)\), which is \(N\) via \(n\mapsto1\otimes n\).
\end{proof}

\subsection{A sufficient condition for the existence of nonzero three-point conformal blocks}\label{app:threepoint:survive}
We apply Lemma~\ref{b:lem:koszul} in three stages. The idea is to remove a polynomial factor and an exterior factor in degree zero, followed by a polynomial factor generated in degree one, leaving only filtration degree zero. The corresponding spaces of relation operators are \(\mathcal P\), \(\mathcal X\) and \(\mathcal T\), where \(\mathcal P\) and \(\mathcal T\) are even with shifts \(0\) and \(1\), respectively, and \(\mathcal X\) is odd with shift \(0\). At each stage the remaining operators must descend to the quotient just obtained. The index sets may be infinite, and the assumptions must be checked in every filtration degree.

\begin{theorem}[Three-stage survival]\label{b:thm:survive}
Assume the following.
\begin{itemize}
\item[(S)] Lemma~\ref{b:lem:koszul} applies to \(\mathcal P\) on \(M\) with the polynomial algebra \(A=\C[y_i:i\in I_S]\) on even generators and a graded space \(N\). The operators in \(\mathcal X\) and \(\mathcal T\) preserve \(\mathcal PM\).
\item[(O)] Put \(M_1\coloneqq M/\mathcal PM\), with the quotient filtration and \(\gr M_1\cong N\) from (S). Lemma~\ref{b:lem:koszul} applies to \(\mathcal X\) on \(M_1\), with \(N\cong\Lambda U\otimes N'\) for the exterior algebra on the odd generator space \(U\). The induced operators in \(\mathcal T\) preserve \(\mathcal XM_1\).
\item[(T)] Put \(M_2\coloneqq M_1/\mathcal XM_1\), with the quotient filtration and \(\gr M_2\cong N'\) from (O). Let \(H\coloneqq N'_0\). Lemma~\ref{b:lem:koszul} applies to \(\mathcal T\) on \(M_2\), with \(N'\cong\Sym V\otimes H\) for an even generator space \(V\) in degree \(1\). This isomorphism is the identity on \(H\) in degree zero.
\end{itemize}
The three presentations are strict. The quotient map on \(M_2\) induces an isomorphism from \(H\cong F_0M_2\) to \(M/(\mathcal PM+\mathcal XM+\mathcal TM)\).
\end{theorem}

\begin{proof}[Proof of Theorem~\ref{b:thm:survive}]
The preservation assumptions in (S) and (O) ensure that the remaining relation operators descend at each stage with the same filtration shifts. Applying Lemma~\ref{b:lem:koszul} successively gives three strict presentations. The associated graded quotients are identified as follows:
\begin{equation}\label{eq:threepoint:three-stage-quotients}
 A\otimes N
 \xrightarrow{\mathrm{(S)}} N\cong\Lambda U\otimes N'
 \xrightarrow{\mathrm{(O)}} N'\cong\Sym V\otimes H
 \xrightarrow{\mathrm{(T)}} H.
\end{equation}
Thus \(\gr M_1\cong N\), \(\gr M_2\cong N'\), and \(\gr(M_2/\mathcal TM_2)\cong H\) concentrated in degree zero.

Since the kernel of \(M\to M_2\) is \(\mathcal PM+\mathcal XM\), the final quotient is \(M/(\mathcal PM+\mathcal XM+\mathcal TM)\). Its filtration is exhaustive and zero in negative degrees, so concentration of the associated graded in degree zero implies that the quotient equals its degree-zero filtered piece. By (O) and (T), the map from \(F_0M_2\cong H\) to this piece is identified with the identity on \(H\). This proves the claimed isomorphism, independently of the choice of representative in \(F_0M\).
\end{proof}

For the tensor product in \eqref{eq:app:coinvariants}, if the images of the three families of operators span exactly the space of Ward relations, the theorem identifies \(\Q_S\cong H\). The space of three-point conformal blocks is therefore \(\Q_S^\vee\cong H^\vee\). In particular, any nonzero functional on \(H\) gives a nonzero block.

In applying this criterion, condition (c) of Lemma~\ref{b:lem:koszul} must be checked separately. In the polynomial example \eqref{eq:v60:leading-cancellation}, selecting multiplication by \(x\) satisfies (a) and (b), but the image of this operator does not contain the relation \(1\) obtained by cancellation.

\section{Four-point functions and locality}\label{app:fourpoint}

In this appendix, we give the formal sewing argument in Lemma~\ref{b:lem:sew} and the criteria for determining reference amplitudes and matching the normalization of intertwiners in Section~\ref{b:sec:norm}.

\subsection{Formal sewing}\label{app:fourpoint:sew}

We first show that sewing two three-point conformal blocks gives a formal four-point function satisfying the Ward identities.

To evaluate the residues in the four-point Ward identity \eqref{eq:four-point-ward-contour}, we use the local coordinates
\begin{equation}\label{eq:four-point-ward-coordinates}
 y=x-c\quad(c=0,t,1),\qquad y=x^{-1}\quad(c=\infty).
\end{equation}
For a quasi-primary state \(u\) of weight \(h_u\) and definite parity, the test function \(g(x)\) is expanded as \(g(c+y)\) at the finite insertions. At infinity, the corresponding test function is
\begin{equation}\label{eq:four-point-ward-infinity-test}
 -e^{-\pi\mathrm{i}h_u}y^{2h_u-2}g(1/y),
\end{equation}
following the coordinate-inversion and transpose conventions in \eqref{eq:app:differential} and \eqref{eq:app:transpose}.

\begin{proof}[Proof of Lemma~\ref{b:lem:sew}]
In the sewing formula \eqref{b:eq:sew}, an intermediate state of conformal weight \(h\) contributes a term proportional to
\begin{equation}\label{eq:v166:appendix-d:01}
 t^{h-\wt\OO_1-\wt\OO_2}.
\end{equation}
Since the intermediate module is ordinary, its weights are bounded below and each weight space is finite-dimensional. Hence the sewing sum defines a lower-truncated formal series at \(t=0\). For the reverse radial ordering, the corresponding power of \(t\) is
\begin{equation}\label{eq:v166:appendix-d:02}
 \wt\OO_4^\vee-\wt\OO_1-h.
\end{equation}
The powers are therefore bounded above, giving a well-defined formal expansion at \(t=\infty\).

We next apply the three-point Ward identities to the two factors of \eqref{b:eq:sew}. The contributions at the intermediate insertion cancel, leaving the four external residues in \eqref{eq:four-point-ward-contour}.

For ordinary VOAs, this is the formal sewing argument of \cite[Theorem~10.4 and Lemma~10.2]{Gui}. In the superalgebra case, the cancellation follows from the graded transpose convention \eqref{eq:app:transpose}. For an intermediate mode \(U=u_{(n)}\), the actions on the intermediate module and its restricted dual are \(U\) and \(-U^*\), respectively, by \eqref{eq:four-point-ward-infinity-test} and \eqref{eq:app:transpose}, where
\begin{equation}\label{eq:v166:appendix-d:03}
 (U^*\ell)(v)=(-1)^{|U||\ell|}\ell(Uv).
\end{equation}
Use the tensor order \(\OO_4^\vee,\OO_3,|P,h,\alpha\rangle,\langle P,h,\alpha^\vee|,\OO_1,\OO_2\) of the sewing in \eqref{b:eq:sew}. The graded signs cancel because each basis state and its dual have the same parity. More explicitly, for a matrix element of \(U\) with output basis state \(v\) and its dual \(v^\vee\), the relative sign of the two contributions is
\begin{equation}\label{eq:v166:appendix-d:04}
 -(-1)^{|U|(|v|+|v^\vee|)}=-1.
\end{equation}

It remains to check that the sums in this cancellation are finite at each power of \(t\). It suffices to consider test functions of the form
\begin{equation}\label{eq:v166:appendix-d:05}
 g(x)=x^j(x-t)^k(x-1)^l,\qquad j,k,l\in\Z,
\end{equation}
since the general rational test function is a finite linear combination of these with coefficients in \(\C(t)\).

In the intermediate region, \(g(x)\) is expanded in \(t/x\) and \(x\). Its terms are proportional to
\begin{equation}\label{eq:v166:appendix-d:06}
 t^i x^{j+k-i+r},\qquad i,r\geq0.
\end{equation}
A bound on the total power of \(t\) bounds both the incoming intermediate weight \(h\) and the index \(i\). The action of the corresponding mode gives an intermediate state of weight
\begin{equation}\label{eq:v166:appendix-d:07}
 h+h_u-1-j-k+i-r.
\end{equation}
Since the weights are bounded below, \(r\) is also bounded.

At the inner insertions, the total power of \(t\) is
\begin{equation}\label{eq:v166:appendix-d:08}
 h-\wt\OO_1-\wt\OO_2+j+k+r+1-h_u.
\end{equation}
The lower bound on \(h\) and the truncation of the mode actions on the two inner states then ensure finiteness. At the outer insertions, the bounds on \(h\) and \(i\), together with truncation on the fixed external states, give the same conclusion.

The reverse radial ordering is treated by rescaling the coordinate \(x\) by \(t\) and using \(v=1/t\) as the sewing parameter. Under this rescaling, every term acquires the same factor
\begin{equation}\label{eq:v166:appendix-d:09}
 t^{\wt\OO_4^\vee-\sum_{i=1}^3\wt\OO_i+j+k+l+1-h_u}.
\end{equation}
Thus the preceding argument also applies to the expansion at \(t=\infty\). The four-point Ward identities hold in both radial orderings, without assuming rationality or cofiniteness.

Finally, the derivative property of the intertwining operator at \(t\) gives, coefficientwise, with the other insertion and intermediate projections fixed,
\begin{equation}\label{eq:sewing-criteria:d02}
 \partial_t\Phi_p(\OO)=\Phi_p(D\OO).
\end{equation}
Here \(D\) acts by replacing the external state \(\OO_1\) at \(t\) by \(L_{-1}\OO_1\), as defined in Section~\ref{b:sec:norm}. For the expansion at infinity, the derivative is taken using
\begin{equation}\label{eq:v166:appendix-d:10}
 \partial_t=-v^2\partial_v,\qquad v=t^{-1}.
\end{equation}
\end{proof}

\subsection{Ward identities and normalization of OPE coefficients}\label{app:fourpoint:norm}

\begin{proposition}[Determination of the reference amplitude]\label{b:prop:scalar}
Let \(\mathcal C\) be the connected covering curve in Section~\ref{b:sec:norm}. Suppose that the reference amplitude is nonzero on each fusion path and that the common ratios \eqref{eq:four-point-common-ratio} and the derivative identity \eqref{eq:sewing-criteria:d02} hold. For a nonzero rational function \(F\in\C(\mathcal C)\) satisfying \eqref{eq:four-point-reference-function}, the constants \(c_p\) in \eqref{eq:four-point-normalized-amplitude} are uniquely determined for that choice of \(F\).

If \(\mathcal C\) is a rational curve, such an \(F\) exists if and only if the differential
\begin{equation}\label{eq:v166:appendix-d:11}
 \omega\coloneqq R_{D\OO_{\mathrm{ref}}}\,dt
\end{equation}
has at most simple poles and integral residues at all points, including infinity.
\end{proposition}
\begin{proof}
Equations \eqref{eq:sewing-criteria:log-derivative} and \eqref{eq:four-point-reference-function} give
\begin{equation}\label{eq:v166:appendix-d:12}
 \partial_t\left(\frac{\Phi_p(\OO_{\mathrm{ref}})}{\iota_p(F)}\right)=0.
\end{equation}
In a local parameter \(s\), this ratio is a finite sum of Laurent series multiplied by real powers of \(s\). After collecting equal powers, since
\begin{equation}\label{eq:v166:appendix-d:13}
 s\partial_s s^\lambda=\lambda s^\lambda,
\end{equation}
only the constant term can survive. Thus
\begin{equation}\label{eq:v166:appendix-d:14}
 \Phi_p(\OO_{\mathrm{ref}})=c_p\iota_p(F),\qquad c_p\in\C^\times.
\end{equation}
This determines \(c_p\) uniquely and proves \eqref{eq:four-point-normalized-amplitude} by \eqref{eq:four-point-common-ratio}.

When \(\mathcal C\) is a rational curve, choose a rational coordinate \(x\) on \(\mathcal C\simeq\mathbb P^1\). If \(\omega\) has at most simple poles and integral residues, we can construct \(F\) explicitly as
\begin{equation}\label{eq:v166:appendix-d:15}
 F(x)=\prod_{a\ne\infty}(x-a)^{\Res_{x=a}\omega},
\end{equation}
where the product runs over the finite poles of \(\omega\). Its logarithmic differential is
\begin{equation}\label{eq:v166:appendix-d:16}
 \frac{dF}{F}=\sum_{a\ne\infty}\frac{\Res_{x=a}\omega}{x-a}\,dx.
\end{equation}
This differential has the same poles and residues as \(\omega\), including the residue at infinity. Their difference is therefore a holomorphic differential on \(\mathbb P^1\) and must vanish.

Conversely, the logarithmic differential of a rational function has at most simple poles, whose residues are the integer orders of its zeros and poles.

The sufficiency of this criterion is specific to genus zero. In positive genus, a nonzero holomorphic differential satisfies the residue condition but cannot be the logarithmic differential of a rational function.
\end{proof}

Rescaling the two intertwiners in a fusion path by \(x_a\) and \(x_b\) multiplies its constant \(c_p\) by \(x_ax_b\) for fixed \(F\).

In particular, if the intertwiners in fusion paths \(p\) and \(p'\) have rescaling factors \(x_a,x_b\) and \(x_{a'},x_{b'}\), respectively, matching the amplitudes on the same covering curve requires
\begin{equation}\label{eq:sewing-criteria:d14}
 x_ax_bc_p=x_{a'}x_{b'}c_{p'}.
\end{equation}
These equations must hold in all comparisons with a single choice of rescaling factors while preserving the vacuum normalizations.

Rescalings of magnetic sectors that fix the vacuum and the chosen generating states give isomorphic vertex superalgebra structures preserving these data.

\section{Proof of the magnetic tensor product rule}\label{app:magnetic-oper-support}

We prove Theorem~\ref{thm:magnetic-oper-support} by constructing a
monodromy-free oper from the Ward identities for commuting BRST-closed
fields. After a M\"obius transformation, we use the quadratic Casimir
of the three-site Gaudin model to show that
\(V_m\otimes V_n\otimes V_p^*\) contains a singlet.

\begin{proof}[Proof of Theorem~\ref{thm:magnetic-oper-support}]
Let \(I\) be a nonzero intertwining operator as in the theorem.
By \eqref{a:eq:neutral}, Corollary~\ref{cor:BRST} and
Lemma~\ref{lem:central}, the central magnetic charges satisfy
\(\xi(p)=\xi(m)+\xi(n)\) for all \(\xi\in\g^*\) vanishing on
\([\g,\g]\), independently of the parity shifts.
If \(G\) is a torus, we have \(p=m+n\) and
\(V_p\cong V_m\otimes V_n\).

Since \([\g,\g]\) is a direct sum of simple Lie algebras, we consider each
simple component \(\mathfrak a\) separately. We project the magnetic
charges onto its Cartan subalgebra in Lie algebra expressions, while
keeping the original sector labels. Let \(\mathfrak a_j\) be the
eigenspace of \(\ad\mu\) with eigenvalue \(j\).
We work with the adjoint group of \(\mathfrak a\), for which \(\mu\)
and the projected magnetic charges are cocharacters since their root
pairings are integral.

\proofstep{Step 1. BRST-closed fields}
We restrict the constraints to the simple component \(\mathfrak a\).
In \(C_0\), let \(\phi\) denote the scalar field projected onto
\(\mathfrak a\), and let \(c=\sum_{X_a\in\n}c^aX_a\) be the ghost field.
Using \eqref{a:eq:annihilator}, we define the antighost field
\(b\in\mathfrak p^*\simeq\mathfrak a_{>0}\) by \(\xi(b)=b_\xi\)
for \(\xi\in\mathfrak p\).

The fields \(\phi,c,b\) have regular mutual OPEs by
\eqref{eq:cotangent-even-opes} and \eqref{eq:v23:framework:023},
since \(c\) and \(b\) belong to different constraint spaces.
Their differential polynomials therefore form a supercommutative algebra.

Let \(d\coloneqq[Q_{\mathrm B}^{(0)},\,\cdot\,\}\) be the BRST
differential on fields. From \eqref{eq:framework:d16}, we obtain
\begin{equation}\label{eq:magnetic-oper:1}
 d\phi=\partial c-[c,\phi],\qquad dc=-\tfrac12[c,c],\qquad
 db=(\phi-[c,b])_{>0}-f .
\end{equation}
The double pole in the mixed current OPE gives the term \(\partial c\).
When \(b_\xi\) is contracted with the cubic BRST current, the contractions
with the first and second ghost factors have opposite signs, since the
antighost crosses two and one odd factors, respectively. By antisymmetry
of the structure constants, their sum is
\(-\sum_{X_a\in\n}c^a b_{[\xi,X_a]}=-\xi([c,b])\), where
\([\xi,X](Y)=\xi([X,Y])\) by \eqref{eq:v23:framework:006}.

We define the connection coefficient
\begin{equation}\label{eq:e:connection}
 A\coloneqq\phi-[c,b]-db=f+(\phi-[c,b])_{\le0}.
\end{equation}
The graded Leibniz rule and the Jacobi identity give
\(d[c,b]=[dc,b]-[c,db]=-[c,[c,b]]-[c,db]\). Using \(d^2b=0\), we obtain
\begin{equation}\label{eq:e:covariance}
 dA=\partial c-[c,A].
\end{equation}
This is an infinitesimal lower unipotent gauge transformation with
parameter \(-c\), in the convention
\(g\cdot A=\operatorname{Ad}(g)A-(\partial g)g^{-1}\).

Let \(\theta\) be the Chevalley involution followed by torus conjugation,
chosen so that \(\theta(f_j)\) are the standard negative simple generators
whose sum is \(p_{-1}\). Such a choice is possible because the simple
roots form a character basis of the adjoint torus.
The automorphism \(\theta\) acts as minus the identity on the Cartan
subalgebra.

For the principal \(\mathfrak{sl}_2\)-triple \((p_1,2\mu,p_{-1})\),
choose a basis \(p_i\) of \(\ker\ad p_1\) consisting of vectors of
definite height, with \(p_1\) as the first basis element.
We set \(d_i\coloneqq1+\hts(p_i)\), so that \(d_1=2\).

There is a unique upper unipotent gauge transformation \(N\) that
puts the connection in the canonical oper form~\cite{FrOper}:
\begin{equation}\label{eq:magnetic-oper:2}
 N\cdot(\theta A)=p_{-1}+\sum_i q_i p_i .
\end{equation}
By the principal decomposition used in the proof of
Lemma~\ref{a:lem:principal}, we have
\(\mathfrak a_j=[\mathfrak a_{j+1},p_{-1}]
\oplus(\ker\ad p_1)_j\) for \(j\ge0\).
For \(X\in\mathfrak a_{j+1}\), the gauge transformation \(\exp X\)
adds \([X,p_{-1}]\) to the height-\(j\) component without changing
the lower components. The direct sum decomposition and the injectivity
of \(\ad p_{-1}\) on \(\mathfrak a_{j+1}\) determine \(X\) uniquely
at each step. Thus the coefficients \(q_i\) are differential polynomials
in the original fields.

By \eqref{eq:v23:framework:025}, the height-\(j\) component of
\(\theta A\) has conformal weight \(j+1\). In particular, if \(X_a\)
and \(\xi\) have heights \(-r\) and \(-t\), respectively, the product
\(c^a b_\xi\) has weight \(r+1-t\) and contributes to the component
of height \(j=r-t\). The gauge parameter \(X\) has weight \(j+1\).
Since brackets add conformal weights and derivatives raise them by one,
we obtain \(\wt(q_i)=d_i\).

The uniqueness of the canonical oper form implies that the \(q_i\)
are gauge invariant. By \eqref{eq:e:covariance}, taking the term linear
in an odd constant \(\delta\) in the gauge transformation
\(1-\delta\theta c\) gives \(dq_i=0\).
The fields \(q_i\) are even, have ghost number zero and have regular
mutual OPEs. Their modes therefore commute and act on BRST cohomology
by \eqref{eq:reduction:d32}.

\proofstep{Step 2. Local relations in the magnetic sectors}
Fix \(s\in\Lambda_+\) and a state \(v\in C_s\) of definite parity.
Consider the algebra generated by the modes of \(\phi_{\le0},c,b\)
before spectral flow. Let \(B_v\) be its quotient by the annihilator
of \(v\), which is a two-sided ideal since the modes supercommute.

Modes of sufficiently large index annihilate \(v\) and hence the entire
cyclic space generated by \(v\). Each Laurent coefficient of a
differential polynomial is a finite sum, since the sum of the mode
indices is fixed and each index is bounded above.
Spectral flow introduces no normal-ordering corrections because the
modes supercommute.

Let \(J\subset B_v\) be the ideal generated by the odd modes and the
components of \(\phi_{\le0}[r]\) for \(r\ge0\).
Let \(M_v\) be the maximum number of gauge current modes in the PBW
monomials of \(v\).

The nonnegative scalar modes annihilate the vacuum and commute with
the dual currents, matter modes and ghosts.
By \eqref{a:eq:s} and \eqref{eq:framework:d09}, commuting such a mode
through a gauge current produces a dual current or a scalar.
Therefore, any product of \(M_v+1\) nonnegative scalar modes annihilates
\(v\).

For \(P\in J\), write \(P\) as a finite sum of multiples of the
generators of \(J\), involving \(h\) distinct odd generators.
Then \(P^{M_v+h+1}=0\) in \(B_v\), since every term contains either
at least \(M_v+1\) nonnegative scalar modes or a repeated odd generator.

By \eqref{eq:e:connection} and the spectral flow \eqref{a:eq:flow},
the connection coefficient \(A\) in the quotient \(B_v/J\) becomes
\begin{equation}\label{eq:magnetic-oper:flowed-scalar}
 A_s(z)=f+\frac{s}{z}+\operatorname{Ad}(z^{-s})u(z),\qquad
 u(z)\in\bigl(\mathfrak a_{\le0}\otimes(B_v/J)\bigr)[[z]] .
\end{equation}
Here \(u(z)\) is the regular part of the unflowed scalar field
\(\phi_{\le0}\). The component along \(\mathfrak a_{-\alpha}\) is
read by a dual current of weight \(\alpha\), which acquires the factor
\(z^{\alpha(s)}\) under spectral flow. The Cartan shift gives the
term \(s/z\).

We first treat the coefficients of \(u(z)\) as independent variables.
For any complex specialization of these coefficients, we have
\begin{equation}\label{eq:magnetic-oper:regular-form}
 \theta A_s(z)=z^s\cdot
 \left(\sum_j z^{\alpha_j(s)}\theta f_j+\theta u(z)\right).
\end{equation}
Since \(s\) is dominant, the connection inside the parentheses is
regular. By \cite[Props.~4.2, 4.4]{FFTL}, the canonical oper form of
\(\theta A_s(z)\) has trivial formal monodromy and regular singular
residue class \([-s-\mu]\).

Writing its coefficients as
\(\bar q_i(z)=\sum_j\bar q_{i,j}z^{-j-1}\), we obtain
\begin{equation}\label{eq:magnetic-oper:mode-relations}
 \bar q_{i,j}=0\quad(j\ge d_i),\qquad
 \bar q_{i,d_i-1}=c_i(s).
\end{equation}
The constants \(c_i(s)\) are uniquely determined by the Kostant slice,
\begin{equation}\label{eq:magnetic-oper:kostant-residue}
 K(t)\coloneqq p_{-1}+\tfrac14 p_1+\sum_i t_i p_i,\qquad
 [K(c(s))]=[-s-\mu],
\end{equation}
where \(c(s)=(c_i(s))_i\) and the brackets denote classes in the
adjoint quotient.

Indeed, the gauge transformation \(z^\mu\) gives the logarithmic
residue \(p_{-1}-\mu+\sum_i c_i(s)p_i\), which is conjugate to
\(K(c(s))\) by \(\exp(p_1/2)\). For a fixed residue, trivial
monodromy is characterized by polynomial relations among the remaining
Laurent coefficients~\cite{FFTL}.

Substituting the differential polynomials in \eqref{eq:magnetic-oper:2}
into any of these relations \(P(\bar q)=0\), including
\eqref{eq:magnetic-oper:mode-relations}, gives a polynomial in finitely
many coefficients of \(u(z)\), since \eqref{eq:magnetic-oper:flowed-scalar}
has at most a simple pole. This polynomial vanishes for every complex
specialization and therefore vanishes identically. Hence the relations
also hold when the coefficients of \(u(z)\) take values in \(B_v/J\),
even if this ring is not reduced.

Since the modes \(q_{i,(j)}\) reduce to \(\bar q_{i,j}\) in \(B_v/J\),
we have \(P(q)\in J\). Thus some power of \(P(q)\) annihilates \(v\).
As \(P(q)\) commutes with the BRST differential, it is locally nilpotent
on \(\HH_s\).

This argument requires neither a uniform nilpotence bound nor BRST
stability of \(J\).

\proofstep{Step 3. Ward identities and the oper}
Let \(U_s=\Pi^{\epsilon(s)}\HH_s\).
By Corollary~\ref{a:cor:graded-character} and \eqref{eq:v25:relative-mode},
these are ordinary \(\HH_0\)-modules in the sense of
Definition~\ref{def:app:module}, since \(2\mu\in Q^\vee\) and the
ghost weights are integral.

Since \(I\ne0\), by \eqref{eq:app:homogeneity} we can choose states
of definite conformal weight and parity such that
\begin{equation}\label{eq:magnetic-oper:nonzero-matrix-element}
 \tau=\ell\otimes v_1\otimes v_0\in U_p^\vee\otimes U_m\otimes U_n,
 \qquad \mathcal L(\tau)\coloneqq\ell(I(v_1,1)v_0)\ne0 .
\end{equation}
Here \(U_p^\vee\) is the restricted dual, and the pairing is taken
weight by weight.

For each field \(q_i\), let \(Q_{a,j}\) denote the action of
\(q_{i,(j)}\) on the state \(v_a\) at \(a=0,1\), and let \(T_j\)
act on the dual state by \(T_j\ell=\ell\circ q_{i,(j)}\).
We suppress the index \(i\) and define
\begin{equation}\label{eq:magnetic-oper:mode-actions}
 Q_a(x)=\sum_j Q_{a,j}(x-a)^{-j-1},\qquad
 T(x)=\sum_j T_j x^{-j-1}.
\end{equation}
The modes \(Q_{a,j}\) and \(T_j\) shift the conformal weight by
\(d_i-1-j\) and \(j+1-d_i\), respectively.
By the lower bounds on the conformal weights, \(Q_{a,j}\) annihilates
\(\tau\) for sufficiently large \(j\), while \(T_j\) annihilates
\(\tau\) for sufficiently negative \(j\).
Since these modes commute, the same bounds hold on the entire cyclic
space generated by \(\tau\).

In the unital algebra generated by all these modes, modulo the
annihilator of \(\tau\), we define the Ward relation for
\(g(x)=x^r(x-1)^k\), with \(r,k\in\Z\), by
\begin{equation}\label{eq:magnetic-oper:6}
 W_i(g)\coloneqq [x^{-1}]_\infty\,g(x)T(x)
 -\sum_{a=0,1}\Res_{x=a}g(x)Q_a(x)\,dx .
\end{equation}
Here \([x^{-1}]_\infty\) denotes the coefficient of \(x^{-1}\)
in the Laurent expansion at infinity.
Both terms in \eqref{eq:magnetic-oper:6} are finite by the truncation
bounds above.

Multiplying the Jacobi identity \eqref{eq:app:jacobi} by \(z_1^rz_0^k\),
taking the residues at \(z_1=z_0=0\), pairing with the outgoing state
and setting \(z_2=1\), we obtain the Ward identity.
Applying it to \(P\tau\), where \(P\) is any polynomial in the modes,
gives \(\mathcal L(W_i(g)P\tau)=0\).
Since \(q_i\) is even, this identity holds for intertwining operators
of either parity.

The functional \(P\mapsto\mathcal L(P\tau)\) therefore vanishes on the
ideal generated by the \(W_i(g)\), but is nonzero at the identity.
Hence the quotient by this ideal is nonzero.
Let \(R\) be its reduced algebra, which is also nonzero.

By Step~2, the local oper relations at \(x=0,1\), with magnetic
charges \(n,m\), respectively, hold in \(R\), since their powers
annihilate \(\tau\). At infinity, we have
\begin{equation}\label{eq:magnetic-oper:scalar-infinity}
 T_j=0\quad(j<d_i-1),\qquad T_{d_i-1}=c_i(p).
\end{equation}
Indeed, for \(j<d_i-1\), the transpose lowers the conformal weight
of \(\ell\). For \(j=d_i-1\), the operator
\(q_{i,(j)}-c_i(p)\id\) is nilpotent on each finite-dimensional
weight space of \(U_p\), and so is its transpose.

We now show that the three series in \eqref{eq:magnetic-oper:mode-actions}
are Laurent expansions of the same rational function over \(R\),
\begin{equation}\label{eq:e:partial-fractions}
 q_i(x)=\sum_{a=0,1}\sum_{j=0}^{d_i-1}
 \frac{Q_{a,j}}{(x-a)^{j+1}}.
\end{equation}
Subtract the Laurent expansions of \(q_i(x)\) from the three series in
\eqref{eq:magnetic-oper:mode-actions}. By the residue theorem, the
differences satisfy the same Ward identities.
By \eqref{eq:magnetic-oper:mode-relations}, they are regular at \(x=0,1\).

Taking \(g(x)=x^k\), with \(k\ge0\), in \eqref{eq:magnetic-oper:6},
we find that every coefficient of \(x^{-k-1}\) in the difference at
infinity vanishes. Since neither series at infinity contains
nonnegative powers of \(x\), the difference there is zero.
Next, taking \(g(x)=(x-a)^{-k-1}\), with \(k\ge0\), shows that
every Taylor coefficient of the difference at \(x=a\) vanishes,
for \(a=0,1\).

Consequently, \(R\) is generated by at most \(2\sum_i d_i\) coefficients
\(Q_{a,j}\) in \eqref{eq:e:partial-fractions}.
Since \(R\) is a nonzero finitely generated commutative \(\C\)-algebra,
the weak Nullstellensatz gives a complex point of \(R\).
Evaluating at this point, we obtain the oper
\begin{equation}\label{eq:magnetic-oper:global-connection}
 \partial_x+p_{-1}+\sum_i q_i(x)p_i,\qquad
 q_i(x)=c_i(p)x^{-d_i}+O(x^{-d_i-1})\quad(x\to\infty).
\end{equation}
At \(x=0,1\), the local monodromy relations from Step~2 identify this
oper with the regular models \eqref{eq:magnetic-oper:regular-form}
up to Laurent gauge transformations~\cite{FFTL}.

\proofstep{Step 4. Three finite insertion points}
We first show that the analytic monodromy of the oper is trivial.
At either finite insertion point, let \(z\) be a local coordinate
vanishing at that point. The regular model \eqref{eq:magnetic-oper:regular-form}
admits a formal horizontal frame by power series recursion.
Undoing the gauge transformation in the faithful adjoint representation
gives a Laurent series matrix \(U\).

Since \(U^{-1}\) has finite pole order, we can truncate \(U\) to a
Laurent polynomial matrix \(U_0\) such that \(V=U_0^{-1}U=1+O(z)\).
In the frame \(U_0\), the transformed connection has the formal
expansion \(-(\partial_z V)V^{-1}\), which is regular at \(z=0\).
Hence the connection is holomorphic in this frame and has trivial
analytic monodromy.

Since the loops around the two finite insertion points generate the
fundamental group, the monodromy at infinity is also trivial.

Under the M\"obius transformation \(x=F(y)=(y+1)/(2y)\), the
insertion points \(0,1,\infty\) become \(-1,1,0\), respectively.
The Schwarzian derivative vanishes, so the canonical oper coefficients
transform as~\cite{FrOper}
\begin{equation}\label{eq:e:mobius}
 \widetilde q_i(y)=F'(y)^{d_i}q_i(F(y))
 =O(y^{-2d_i})\qquad(y\to\infty),
\end{equation}
since \(y=\infty\) corresponds to the regular point \(x=1/2\).
This is a coordinate transformation of the complex-valued oper.
It does not require the VOA fields \(q_i\) to be primary.

At \(y=-1,1\), the leading coefficients remain \(c_i(n)\) and
\(c_i(m)\), respectively. At \(y=0\), since \(F'/F=-1/y+O(1)\),
the leading coefficients are \(t_i=(-1)^{d_i}c_i(p)\).
Using \(\hts(p_i)=d_i-1\), we obtain
\begin{equation}\label{eq:magnetic-oper:infinity-equation}
 \begin{aligned}
 K(t)&=-\operatorname{Ad}((-1)^\mu)K(c(p)),\\
 [K(t)]&=[p+\mu]=[-p^*-\mu],\qquad p^*\coloneqq -w_0p,
 \end{aligned}
\end{equation}
where \(w_0\) is the longest Weyl element and satisfies
\(w_0\mu=-\mu\). Thus the magnetic charges at the three finite
insertion points are \(n,m,p^*\).

At \(y=0\), the gauge transformation \(y^\mu\) brings the connection
to a form with at most a logarithmic pole.
In this gauge, a horizontal frame \(H\), initialized at the identity
in the adjoint group, is single-valued because the analytic monodromy
is trivial. Integrating the bound \(C/|y|\) on the connection along
radial paths shows that both \(H\) and \(H^{-1}\) have at most polynomial
growth as \(y\to0\). They are therefore meromorphic at \(y=0\);
undoing the gauge transformation, their Laurent expansions give a
formal trivialization.

\proofstep{Step 5. The tensor product rule}
Let \(\mathfrak k=\mathfrak a^\vee\) be the Langlands dual Lie algebra,
with Weyl vector \(\rho_{\mathfrak k}=\mu\).
The projected magnetic charges are dominant integral weights of
\(\mathfrak k\). Let \(L_s\) denote the irreducible representation of
highest weight \(s\).

The oper constructed above has the required residues and trivial
monodromy at the three distinct points \((z_1,z_2,z_3)=(-1,1,0)\).
Its decay at infinity in \eqref{eq:e:mobius} implies the bound
\(O(y^{-d_i})\) required in \cite{RybGaudin}, where the exponents are
\(d_i-1\) in our notation.

By \cite[Corollary~3.3]{RybGaudin}, evaluation at this oper defines
a character \(\chi\) of the image of the Gaudin algebra acting on
\begin{equation}\label{eq:magnetic-oper:singular-space}
 (L_n\otimes L_m\otimes L_{p^*})^{\rm sing},
\end{equation}
where the superscript denotes the subspace annihilated by the
diagonal action of the positive root generators. In particular,
this evaluation annihilates the kernel of the Gaudin algebra action
and maps the identity to one.

We now use the quadratic oper coefficient to show that
\(L_n\otimes L_m\otimes L_{p^*}\) contains a singlet.
Let \(X_b,X^b\) be dual bases of \(\mathfrak k\) with respect to the
invariant form normalized so that long roots have squared length two.
Define \(C=\sum_b X_bX^b\), and let \(\Delta C\) be the quadratic
Casimir for the diagonal action. Then
\begin{equation}\label{eq:magnetic-oper:gaudin}
 S(y)=\sum_b
 \left(\sum_{a=1}^3\frac{X_b^{(a)}}{y-z_a}\right)
 \left(\sum_{a=1}^3\frac{(X^b)^{(a)}}{y-z_a}\right)
 =\frac{\Delta C}{y^2}+O(y^{-3}),
\end{equation}
where \(X^{(a)}\) acts on the \(a\)-th tensor factor.

By \cite{RybGaudin}, the Gaudin generator \(S_1\) corresponding to
the quadratic oper coefficient has loop degree \(-2\) and an invariant
quadratic PBW symbol, unique up to scale. Hence it has the form
\begin{equation}\label{eq:e:quadratic}
 S_1=\beta\sum_b(X_bt^{-1})(X^bt^{-1})+Yt^{-2},\qquad
 \beta\ne0,\quad Y\in\mathfrak k .
\end{equation}
Its three-site evaluation in \(U(\mathfrak k)^{\otimes3}\) is invariant
under the diagonal action of \(\mathfrak k\).
The coefficient of the double pole at \(z_a\) is
\((\beta C+Y)^{(a)}\). Since \(C\) is central, \(Y\) must commute
with \(\mathfrak k\). As \(\mathfrak k\) is simple, we have \(Y=0\).
Thus \(\beta S(y)\) corresponds to \(\widetilde q_1(y)\).

Let \(D(y)=\prod_{a=1}^3(y-z_a)^2\). Then \(D(y)S(y)\) is a
polynomial of degree at most four.
By interpolation at five distinct points away from the insertion
points, its coefficients belong to the Gaudin algebra.
By \eqref{eq:magnetic-oper:gaudin}, the coefficient of \(y^4\) is
\(\Delta C\).

Since \(\widetilde q_1(y)=O(y^{-4})\) by \eqref{eq:e:mobius},
we obtain
\begin{equation}\label{eq:e:casimir-zero}
 \beta\chi(\Delta C)=[y^4]\bigl(D(y)\widetilde q_1(y)\bigr)=0,
\end{equation}
where \([y^4]\) denotes the coefficient of \(y^4\).

Thus \(\Delta C\) has a nonzero kernel on \eqref{eq:magnetic-oper:singular-space}.
Indeed, if it were invertible, its inverse would be a polynomial
in \(\Delta C\) by the Cayley--Hamilton theorem, contradicting
\eqref{eq:e:casimir-zero}.

On an irreducible summand of highest weight \(\lambda\), the Casimir
eigenvalue is \((\lambda,\lambda+2\rho_{\mathfrak k})\), which
vanishes only for the trivial representation.
By complete reducibility, \(L_n\otimes L_m\otimes L_{p^*}\) therefore
contains a singlet. Since \(L_{p^*}\cong L_p^*\), we obtain
\(\Hom_{\mathfrak k}(L_p,L_m\otimes L_n)\ne0\).

Combining these maps over all simple components gives an intertwining
map for the semisimple part of the dual Lie algebra. By
\eqref{eq:central}, the central Lie algebra actions also agree.
Since \(m,n,p\in X^*(T^\vee)=\Lambda\) and \(G^\vee\) is connected,
this map is also an intertwining map for \(G^\vee\). Hence
\begin{equation}\label{eq:magnetic-oper:hom-conclusion}
 \Hom_{G^\vee}(V_p,V_m\otimes V_n)\ne0.
\end{equation}
In particular, \(p\) is a weight of \(V_m\otimes V_n\), so
\(m+n-p\) is a nonnegative integral sum of simple roots of \(G^\vee\),
or equivalently, simple coroots of \(G\).
This proves \(m+n-p\in Q^\vee_+\), as in \eqref{eq:magnetic-selection:dominance}.
\end{proof}

\subsection*{Use of AI}
OpenAI's GPT-5.6, GPT-6 Sol, GPT-6.1 Sol, GPT-6.2 Sol, GPT-6.2 Astra, and GPT-6.3 Astra were used for mathematical discussions, exploration of research directions, development of proofs, computations, and drafting the manuscript. Anthropic's Claude Opus 5.5 was used for independent mathematical assessments and manuscript preparation, and Claude Fable 5.2 was used for additional mathematical verification.

The author formulated the research problems, directed the research process, critically evaluated the AI-generated results, and made the final decisions regarding the mathematical content and presentation of the manuscript. The author takes full responsibility for the contents of this work.
\par\medskip
\bookmarksetup{startatroot}\phantomsection

\end{document}